\documentclass[journal=jctcce,manuscript=article]{achemso}
\setkeys{acs}{articletitle=true}

\usepackage{amsmath}
\usepackage{amssymb}
\usepackage{bm}
\usepackage{graphicx}
\usepackage{booktabs}
\usepackage{longtable}
\usepackage{multirow}
\usepackage{siunitx}
\usepackage{microtype}
\usepackage{placeins}
\usepackage[hidelinks]{hyperref}

\makeatletter
\renewcommand*\acs@bib@name{acs-main27.bib}
\AtBeginDocument{%
  \renewcommand*\bibliography[1]{\acs@bibliography{acs-main27,#1}}%
}
\makeatother

\newcommand{\eV}{\mathrm{eV}}
\newcommand{\Ha}{\mathrm{Ha}}

\title{Numerically Precise All-Electron \texorpdfstring{$GW$}{GW} Quasiparticle Energies for Diatomic Molecules: A~Complex-Absorbing-Potential Sternheimer Approach}

\author{Hao Peng}
\email{penghao@iphy.ac.cn}
\affiliation{Institute of Physics, Chinese Academy of Sciences, Beijing 100190, China}

\alsoaffiliation{University of Chinese Academy of Sciences, Beijing 100049, China}

\author{Huanjing Gong}
\affiliation{Institute of Physics, Chinese Academy of Sciences, Beijing 100190, China}
\alsoaffiliation{University of Chinese Academy of Sciences, Beijing 100049, China}

\author{Minye Zhang}
\affiliation{Institute of Physics, Chinese Academy of Sciences, Beijing 100190, China}
\alsoaffiliation{The NOMAD Laboratory at BIFOLD Technical University of Berlin, Berlin 10587, Germany}

\author{Xinguo Ren}
\email{renxg@iphy.ac.cn}
\affiliation{Institute of Physics, Chinese Academy of Sciences, Beijing 100190, China}

\begin{document}

\begin{tocentry}
\centering
\includegraphics[width=3.25in,height=1.7in,keepaspectratio]{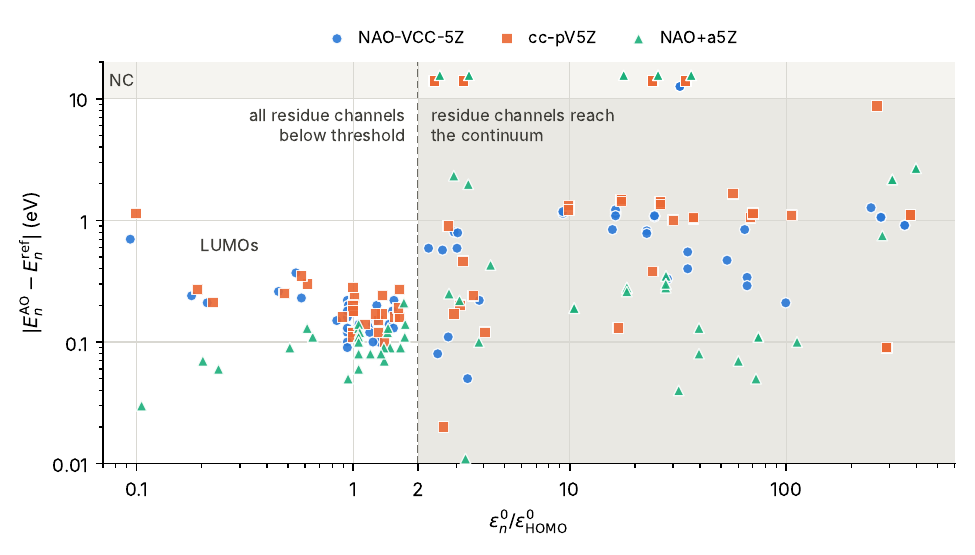}
\end{tocentry}

\begin{abstract}
Core-level and inner-valence quasiparticle (QP) energies from
all-electron $GW$ calculations are central to the interpretation of photoemission
spectra, yet obtaining them with controlled numerical precision
remains difficult for molecules. In contour-deformation $GW$, the
correlation self-energy separates into a real-axis residue and an
imaginary-axis integral. With finite atom-centered orbital (AO)
basis sets, the residue samples the screened interaction at
energies where the electronic continuum is represented only by
discrete, basis-dependent pseudostates. The resulting pseudopoles
can distort the self-energy near the QP solution, causing erratic
basis-set convergence, spurious multiple solutions, or failure of
the QP iteration, while the imaginary-axis integral suffers from
basis incompleteness. Here we present a real-space framework that
removes the dependence on the AO virtual space and controls both
errors. The real-axis response is obtained from Sternheimer
equations on a grid, with a complex absorbing potential (CAP)
imposing the outgoing boundary condition of the scattering states.
The imaginary-axis integral is evaluated as an operator trace that
combines a deterministic AO subspace with stochastic sampling of
its complement and converges systematically to the complete-space
limit. Implemented for diatomic molecules, the method yields
$G_{\Delta H}W_0@\mathrm{PBE}$ QP energies with a numerical uncertainty of
typically about $10~\mathrm{meV}$ (up to about $20~\mathrm{meV}$ for
the $1s$ levels of third-period elements) for the full occupied spectra and the lowest
unoccupied molecular orbitals (LUMOs) of seven molecules containing first- to third-period elements,
with binding energies up to about $3~\mathrm{keV}$. Used as
references, these results show that the largest AO basis sets
perform well for outer-valence and LUMO states  but can incur errors of several electronvolts,
or fail to converge, for core and inner-valence levels.
\end{abstract}

\maketitle

\section{Introduction}

The $GW$ approximation is a widely used first-principles approach to quasiparticle (QP) excitations in molecules and condensed-matter systems\cite{aryasetiawan1998gw,golze2019gwcompendium,vansetten2015gw100,reining2018gw,blase2011molecules}. In a QP calculation, the static exchange--correlation potential of density-functional theory (DFT) is replaced by a nonlocal, energy-dependent self-energy constructed from the one-particle Green function $G$ and the dynamically screened Coulomb interaction $W$\cite{hohenberg1964,kohn1965,hedin1965,hedin1969interactions}. The resulting framework describes electron-addition and electron-removal energies on a common theoretical footing and thereby provides direct access to the core-level binding energies measured by X-ray photoelectron spectroscopy (XPS)\cite{hybertsen1986,onida2002,golze2019gwcompendium,golze2018core}. Core levels are element specific, and their binding energies respond sensitively to the local chemical environment, including bonding, hybridization, and oxidation state. Core-level spectra therefore provide detailed information about elemental composition and local chemical structure, and accurate theoretical binding energies are essential for assigning and disentangling overlapping spectral features\cite{bagus2013xps,golze2018core,golze2020core}. Accurate core-level spectroscopy requires resolving small chemical shifts on a much larger absolute energy scale: core-level binding energies can reach hundreds or thousands of electronvolts, whereas shifts between chemically distinct environments can be as small as $0.1~\mathrm{eV}$.\cite{golze2018core,li2022core} A numerically stable $GW$ scheme with controllable errors is therefore essential.

Achieving this level of accuracy in $GW$ requires a precise evaluation of the self-energy. Its frequency-dependent correlation part is a convolution of $G$ and $W$. On the real-frequency axis, $G$ and $W$ have poles associated with charged and neutral excitations, respectively, giving the convolution integrand a complicated spectral structure and making direct real-axis integration numerically difficult.\cite{lebegue2003cd,golze2018core} A widely used alternative is therefore to evaluate the correlation self-energy on the imaginary axis, where it is smooth, and analytically continue a fitted representation to real frequencies\cite{godby1988selfenergy,onida2002,golze2019gwcompendium,golze2018core,rojas1995spacetime,rieger1999spacetime}. This procedure is often accurate for outer-valence states and the lowest unoccupied molecular orbital (LUMO) when the self-energy is sufficiently smooth near the QP solution.\cite{vansetten2015gw100,golze2018core} The situation is qualitatively different for deep core states: their real-axis self-energy contains many poles, some of which can occur in the same energy window in which the QP equation must be solved. A fitted analytic model constructed from smooth imaginary-axis values may then average over or misplace this detailed pole structure and cannot reliably recover the relevant QP root. Analytic continuation of the self-energy can consequently produce large errors in core-level binding energies, spurious or incorrectly selected QP solutions, and failure of the QP iteration to converge\cite{golze2018core,golze2020core,panades2023cdwac}.

An established alternative is contour-deformation $GW$ (CD-$GW$), which evaluates the correlation self-energy at real energies without analytic continuation. By deforming the frequency-integration contour, CD-$GW$ separates the correlation self-energy exactly into a smooth imaginary-axis integral, $I_n^c$, and an explicit real-axis residue, $R_n^c$, arising from the Green-function poles crossed by the contour.\cite{godby1988selfenergy,lebegue2003cd} Building on this framework, Golze and co-workers developed an efficient implementation in a localized basis for molecular core-level calculations.\cite{golze2018core,golze2020core} For deep core levels at a semilocal starting point, Li, Golze, and co-workers further introduced a state-specific Hedin-shifted Green function, $G_{\Delta H}W_0$, which approximates eigenvalue self-consistency in $G$ at much lower cost and separates the principal QP solution from the satellite structure.\cite{li2022core} In this work, we adopt the contour-deformation $G_{\Delta H}W_0$
formalism of these studies without modification, using the
Perdew--Burke--Ernzerhof (PBE) functional as the starting point.\cite{perdew1996pbe}
We focus on the numerical representation of the quantities that enter it.

Avoiding analytic continuation does not, however, make the numerical accuracy of CD-$GW$ systematically controllable. The first challenge is the real-axis residue $R_n^c$, which requires the screened Coulomb interaction $W_0^c$ at real frequencies determined by the trial QP energy and the intermediate one-particle states. When these energy transfers reach the ionization continuum, the polarizability underlying $W_0^c$ contains excitations from occupied states into continuum scattering states. A finite atom-centered orbital (AO) basis represents this continuum by a discrete set of pseudostates whose energies and spectral weights depend on the basis composition and size\cite{gao2019realspacegw100,jagau2017resonances,panades2023cdwac}. These pseudostates generate basis-dependent poles in the real-frequency screened interaction and hence in the self-energy. If such a pseudopole enters the QP region, it can distort the topology of the QP equation, produce irregular changes with basis size, create multiple competing roots, lead to the selection of an incorrect QP solution, or prevent the iteration from converging\cite{golze2018core,golze2020core,panades2023cdwac}. A separate difficulty remains for the imaginary-axis integral $I_n^c$. Although this contribution is smooth and free of real-axis resonances, a finite AO basis still provides only an incomplete unoccupied space, leading to a basis-incompleteness error for which no rigorously controlled AO sequence is available to reduce or assess it\cite{vansetten2015gw100,gao2019realspacegw100,peng2025rpa,maggio2017gw100}. A numerically stable CD-$GW$ scheme with controllable errors must therefore control both the scattering continuum entering the real-axis residue and the completeness of the imaginary-axis response.

In this work, we address the real-axis problem with a complex absorbing potential(CAP)-Sternheimer formulation in real space. Representing the response on a real-space grid removes the need to expand the scattering continuum in a finite AO virtual manifold, while a CAP suppresses reflection from the finite outer boundary and restores the outgoing character of the response\cite{riss1993cap,muga2004cap,santra2006cap,jagau2017resonances}. 
CAP has been used to calculate
molecular resonance positions and widths within equation-of-motion
coupled-cluster theory\cite{zuev2014cap} and the algebraic
diagrammatic construction for electron attachment.\cite{dempwolff2021cap}
More recently, Burth and co-workers used CAP-$GW$ to obtain complex
QP energies for shape resonances of temporary molecular
anions.\cite{burth2025capgw}

For the smooth imaginary-axis contribution, we reformulate the conventional sum-over-states expression as an operator trace and evaluate the required actions of $G$ and $W$ on the real-space grid without a complete diagonalization\cite{umari2010occupied,giustino2010sternheimer,reining1997empty,lambert2013sternheimer}. We combine a deterministic AO subspace with stochastic sampling of its orthogonal complement, so that the AO subspace reduces the statistical variance while increasing the number of random vectors provides a systematic route to completeness\cite{hutchinson1989,neuhauser2014stochasticgw,vlcek2017stochasticgw,altman2024mixed,peng2026deltasternheimer}.

Together, these developments define a systematically convergent
CAP-Sternheimer framework that treats the open-boundary response
and imaginary-axis completeness separately. The contributions of
this work are as follows. (i) We trace the irregular AO basis-set
convergence of core and inner-valence QP energies to the
representation of the continuum in the real-axis residue and derive
a simple criterion that identifies the states exposed to
basis-dependent pseudopoles. (ii) We evaluate the real-axis residue
with a CAP-Sternheimer formulation that imposes the outgoing
boundary condition on the real-frequency response. (iii) Following
the subspace--complement idea of our Delta-Sternheimer
approach,\cite{peng2026deltasternheimer} we evaluate the
imaginary-axis integral as an operator trace that combines a
deterministic AO subspace with stochastic sampling of its
complement. (iv) Building on our fully
numerical implementation for diatomic molecules in prolate
spheroidal coordinates,\cite{peng2025rpa} we provide $G_{\Delta H}W_0@\mathrm{PBE}$ reference QP energies for core, valence,
and electron-addition states and use these energies to assess AO basis sets.
The numerical uncertainty in the CAP-Sternheimer reference QP energies
is typically about $10~\mathrm{meV}$ but can reach about $20~\mathrm{meV}$
for the $1s$ states of third-period elements.

Section~\ref{sec:theory-methods} presents the theory and real-space
formulation, and Section~\ref{sec:computational-protocol} describes
the computational workflow and numerical settings.
Section~\ref{sec:results-discussion} examines the boundary condition, the
convergence of the self-energy and QP energies, and the molecular
QP energies. Section~\ref{sec:conclusions} summarizes the
conclusions and prospects for extending the framework.

\section{Theory and Methods}
\label{sec:theory-methods}
Sections~\ref{sec:cdgw-framework} and \ref{sec:hedin-shift}
summarize the established  CD-$GW$ formalism of
Golze and co-workers\cite{golze2018core} and the Hedin-shifted
$G_{\Delta H}W_0$ scheme of Li, Golze, and
co-workers,\cite{li2022core} which we adopt without modification
and which define the theoretical level of all calculations in this
work. Sections~\ref{sec:ao-pathologies}--\ref{sec:diatomic-implementation}
present the new analysis and methods developed here.
\subsection{\texorpdfstring{Contour-Deformation \ensuremath{GW} Framework}{Contour-Deformation GW Framework}}
\label{sec:cdgw-framework}
We follow the contour-deformation formulation of Golze and
co-workers.\cite{golze2018core,panades2023cdwac} We start from the
Kohn--Sham (KS) equation,
\begin{equation}
H^0\psi_n=\epsilon_n^0\psi_n.
\end{equation}
Here, $\psi_n$ and $\epsilon_n^0$ are a KS orbital and its eigenvalue, and $H^0$ is the KS Hamiltonian,
\begin{equation}
H^0=-\frac{1}{2}\nabla^2+v_{\text{ext}}+v_{\text{h}}+v_{\text{xc}}.
\end{equation}
Here, $v_{\text{ext}}$, $v_{\text{h}}$, and $v_{\text{xc}}$ are the
external, Hartree, and exchange--correlation potentials, respectively.
Within the $G_0W_0$ approximation, the QP energy of state $n$ satisfies
\begin{equation}
\begin{aligned}
E_n^{\mathrm{QP}}
={}&\epsilon_n^0+
\operatorname{Re}\langle\psi_n|
\Sigma_x+\Sigma_c(E_n^{\mathrm{QP}})\\
&-v_{\mathrm{xc}}|\psi_n\rangle ,
\end{aligned}
\label{eq:qp-equation}
\end{equation}
where $\Sigma_x$ and $\Sigma_c$ are the static exchange and
frequency-dependent correlation self-energies. Spin labels are
implicit in the orbital indices. The frequency dependence makes
Eq.~\eqref{eq:qp-equation} a nonlinear equation, solved iteratively.

The correlation self-energy is the frequency convolution of the
noninteracting Green function $G_0$ and the correlation part of the
screened Coulomb interaction, $W_0^c$,
\begin{equation}
\begin{split}
\Sigma_c(\mathbf r,\mathbf r';\omega)
={}&\frac{i}{2\pi}\int_{-\infty}^{\infty}d\omega'\,
G_0(\mathbf r,\mathbf r';\omega+\omega')\\
&\times W_0^c(\mathbf r,\mathbf r';\omega')
e^{i\omega'0^+}.
\end{split}
\label{eq:sigma-convolution}
\end{equation}
The Green function has the spectral representation\cite{ren2012ri}
\begin{equation}
\begin{aligned}
G_0(\mathbf r,\mathbf r';\omega)
={}&\sum_p\psi_p(\mathbf r)\psi_p^*(\mathbf r')\\
&\times\left[\omega-\epsilon_p^0
-i\eta\,\operatorname{sgn}(\epsilon_F-\epsilon_p^0)\right]^{-1},
\end{aligned}
\label{eq:g0-spectral}
\end{equation}
where $p$ runs over occupied and unoccupied KS states, $\epsilon_F$ is the Fermi energy, and $\eta>0$ specifies the pole prescription. The correlation interaction is
\begin{equation}
    W_0^c(\mathbf r,\mathbf r';\omega)=W_0(\mathbf r,\mathbf r';\omega)-v(\mathbf r,\mathbf r'),
\label{eq:w0-correlation}
\end{equation}
where $v$ is the bare Coulomb interaction and $W_0$ is the screened interaction. In terms of the independent-particle density response $\chi^0$,\cite{hedin1965,ren2012ri}
  \begin{equation}
      W_0(\omega)=[1-v\chi^0(\omega)]^{-1}v.
  \end{equation}
The independent-particle response is\cite{adler1962,wiser1963}
  \begin{equation}
\begin{aligned}
\chi^0(\mathbf r,\mathbf r';\omega)
=\sum_i^{\mathrm{occ}}\sum_a^{\mathrm{unocc}}
\bigg[
&\frac{\rho_{ia}(\mathbf r)\rho_{ia}^*(\mathbf r')}
{\omega-(\epsilon_a^0-\epsilon_i^0)+i\eta}\\
-&\frac{\rho_{ia}^*(\mathbf r)\rho_{ia}(\mathbf r')}
{\omega+(\epsilon_a^0-\epsilon_i^0)-i\eta}
\bigg],
\end{aligned}
\label{eq:p0-spectral}
\end{equation}
where $i$ and $a$ denote occupied and unoccupied states and
$\rho_{ia}(\mathbf r)=\psi_i^*(\mathbf r)\psi_a(\mathbf r)$.
The density-response sum includes both spin channels and spin-conserving
transitions.

Direct real-axis integration is difficult because poles of both $G_0$ and $W_0^c$ enter the integration path. Contour deformation rotates the path to the imaginary axis and adds the residues of the $G_0$ poles crossed by the deformation. This full-frequency treatment is especially important for core levels, for which analytic continuation can fail.\cite{golze2018core,golze2020core,panades2023cdwac}

We define the screened-interaction matrix element
\begin{equation}
\begin{split}
W_{np}^c(\omega)
={}&\int d\mathbf r\,d\mathbf r'\,
\psi_n^*(\mathbf r)\psi_p(\mathbf r)
W_0^c(\mathbf r,\mathbf r';\omega)\psi_p^*(\mathbf r')\psi_n(\mathbf r').
\end{split}
\label{eq:wnm}
\end{equation}
With the contour-deformation decomposition adopted here,\cite{golze2018core,panades2023cdwac} the diagonal self-energy matrix element for an arbitrary target state $n$ is
\begin{equation}
\Sigma_n^c(\omega)=R_n^c(\omega)-I_n^c(\omega),
\label{eq:cd-golze}
\end{equation}
where
\begin{equation}
\begin{split}
I_n^c(\omega)
={}&\frac{1}{2\pi}\sum_p
\int_{-\infty}^{\infty}d\omega'\,W_{np}^c(i\omega')\\
&\times\left[\omega+i\omega'-\epsilon_p^0
-i\eta\,\operatorname{sgn}(\epsilon_F-\epsilon_p^0)\right]^{-1}
\end{split}
\label{eq:cd-imaginary}
\end{equation}
is the imaginary-axis integral and
\begin{equation}
R_n^c(\omega)=\sum_p f_p(\omega)
W_{np}^c(|\epsilon_p^0-\omega|+i\eta)
\label{eq:cd-residue}
\end{equation}
is the real-axis residue, with
\begin{equation}
f_p(\omega)=
\begin{cases}
-1, & \omega<\epsilon_p^0<\epsilon_F,\\
+1, & \epsilon_F<\epsilon_p^0<\omega,\\
0, & \text{otherwise}.
\end{cases}
\label{eq:residue-factor}
\end{equation}

\subsection{The Hedin-Shift Approach }
\label{sec:hedin-shift}

  This section summarizes the Hedin-shifted $G_{\Delta H}W_0$
scheme introduced for molecular core levels by Li, Golze, and
co-workers,\cite{li2022core} which we adopt here.
The contour-deformation scheme in Section~\ref{sec:cdgw-framework}
addresses the frequency integration of the self-energy, avoiding
analytic continuation. For core levels, a separate difficulty arises
from the semilocal starting point used to construct $G_0$ and $W_0$.\cite{bruneval2013starting,marom2012azabenzenes}
With the spectral representation of
$W_0$, the poles of the correlation self-energy occur at
$\epsilon_i^0-\Omega_s$ and $\epsilon_a^0+\Omega_s$, where
$\Omega_s$ is a neutral excitation energy.\cite{golze2020core,li2022core}
Semilocal functionals
typically place occupied eigenvalues too high and underestimate
neutral excitation energies. Consequently, the poles
$\epsilon_i^0-\Omega_s$ can overlap with the expected deep-core QP
energy, transferring spectral weight from the principal QP peak to
satellite solutions and, in severe cases, obscuring the principal QP
root.\cite{golze2020core,li2022core}

Eigenvalue self-consistency in $G$ (ev$GW_0$) iteratively updates
the eigenvalues entering $G$ to QP energies while keeping $W_0$
fixed.\cite{li2022core} For semilocal starting points, this separates the principal
deep-core QP solution from nearby satellite structure and improves
core-level binding energies.\cite{golze2018core,golze2020core,li2022core}
However, repeated self-energy evaluations for all relevant states
make the procedure costly, particularly for deep core levels with
many residue contributions.\cite{li2022core,panades2023cdwac}

The Hedin shift provides a lower-cost approximation to the dominant
effect of eigenvalue self-consistency in $G$. The underlying idea of
adjusting the energy scale of $G$ dates back to Hedin's treatment of
the electron gas,\cite{hedin1965} and was subsequently discussed in terms
of aligning the chemical potentials of the reference and interacting
systems.\cite{pollehn1998gw} Here we use its state-specific extension
to molecular core levels.\cite{li2022core}
For a target state $n$, the state-specific $G_{\Delta H_n}W_0$
construction replaces the individual eigenvalue updates by a common
rigid shift $\Delta H_n$ applied to all poles of $G$, while $W_0$
remains fixed. The shift is evaluated once from the diagonal $GW$
correction at the reference energy,
\begin{equation}
\begin{aligned}
\Delta H_n
={}&\operatorname{Re}\langle\psi_n|
\Sigma_x+\Sigma_c(\epsilon_n^0)\\
&-v_{\mathrm{xc}}|\psi_n\rangle,
\end{aligned}
\label{eq:hedin-shift}
\end{equation}
and is held fixed during the subsequent QP iteration. Since
$G_{\Delta H_n}(\omega)=G_0(\omega-\Delta H_n)$, the corresponding QP equation
is
\begin{equation}
\begin{aligned}
E_n^{\mathrm{QP}}
={}&\epsilon_n^0+
\operatorname{Re}\langle\psi_n|
\Sigma_x+\Sigma_c(E_n^{\mathrm{QP}}-\Delta H_n)\\
&-v_{\mathrm{xc}}|\psi_n\rangle.
\end{aligned}
\label{eq:hedin-qp}
\end{equation}
Thus the self-energy is evaluated at the effective frequency
$E_n^{\mathrm{QP}}-\Delta H_n$, whereas all spectra and QP energies
reported below refer to the physical energy $E_n^{\mathrm{QP}}$.
With the ideal KS-point calibration in Eq.~\eqref{eq:hedin-shift},
the Hedin-shifted QP equation admits the fixed solution
\begin{equation}
    E_n^{\mathrm{QP}}=\epsilon_n^0+\Delta H_n .
\label{eq:hedin-fixed-solution}
\end{equation}

Numerical evaluation at this reference energy requires care
because the KS level lies at a Green-function pole in the
contour-deformation representation. Two related issues arise.
First, as the self-energy evaluation energy $\Omega$ approaches
a KS eigenvalue $\epsilon_s^0$, the corresponding denominator
in Eq.~\eqref{eq:cd-imaginary} varies rapidly near $\omega'=0$.
The low-frequency contribution narrows on the scale
$|\Omega-\epsilon_s^0|$ and can be underresolved by the
ordinary imaginary-frequency quadrature.
Second, the same KS energy is a boundary of the residue
selection in Eq.~\eqref{eq:residue-factor}. For an occupied
state $s$, its residue is included for $\Omega<\epsilon_s^0$
and excluded for $\Omega>\epsilon_s^0$. At $\Omega=\epsilon_s^0$, the
imaginary-axis integrand becomes singular at zero frequency as
$\eta\to0^+$. The integral and residue must be handled consistently
at this boundary to avoid an artificial jump in the total self-energy.

We address these issues with two complementary measures.
The contributions of states with nearly singular denominators
are evaluated using a dense, state-selective modified Gauss--Legendre
quadrature, including nearby partner states where necessary.
This resolves the narrow low-frequency structure without
refining every term. This state-selective refinement differs from the core-level CD-$GW$
implementation in FHI-aims. Golze et al.  useed a common 200-point modified Gauss--Legendre
grid for the imaginary-axis integral of all states.\cite{golze2018core}
In addition, following the FHI-aims implementation, we displace the
Hedin-shift calibration energy slightly from the target KS level:
\begin{equation}
\begin{aligned}
\Omega_{\mathrm{cal}}&=\epsilon_n^0+\delta,\qquad \delta\ne0,\\
\Delta H_n(\delta)
&=\operatorname{Re}\langle\psi_n|
\Sigma_x+\Sigma_c(\Omega_{\mathrm{cal}})\\
&\quad-v_{\mathrm{xc}}|\psi_n\rangle.
\end{aligned}
\label{eq:hedin-shift-displaced}
\end{equation}
The offset avoids calibrating exactly at a residue boundary,
whereas the refined quadrature remains necessary for nearby poles.
Details of the state-selective integration are given in
Section~S3 of the
Supporting Information.

A finite $\delta$ approximates the KS-point definition of the
shift, so Eq.~\eqref{eq:hedin-fixed-solution} is no longer an
exact identity for the calibrated value. We therefore retain
the notation $\Delta H_n$ for the chosen $\Delta H_n(\delta)$,
hold it fixed, and solve Eq.~\eqref{eq:hedin-qp} iteratively.

\subsection{\texorpdfstring{Continuum-Induced Real-Axis Pathologies in AO-Based CD-\ensuremath{GW}}{Continuum-Induced Real-Axis Pathologies in AO-Based CD-GW}}
\label{sec:ao-pathologies}

The ev$GW_0$ and Hedin-shift schemes discussed above address the
energetic misalignment of the poles of $G$. A separate numerical
issue concerns the representation of the molecular continuum in
$\chi^0$ and $W_0$ using a finite AO basis.

Sufficiently converged AO basis sets can accurately describe occupied
orbitals and low-lying bound virtual states\cite{blum2009aims,ren2012ri,vansetten2015gw100}, 
but a finite AO basis
localized around the atoms cannot reproduce the outgoing asymptotic
behavior and continuous energy spectrum of molecular scattering states.
Diagonalization in such a basis set therefore replaces the physical
continuum with a discrete spectrum of basis-dependent pseudostates.\cite{jagau2017resonances}
These pseudostates enter the transition spectrum of $\chi^0$ and $W_0$.
Their numerical effect
depends crucially on whether the response is evaluated on the imaginary
or real frequency axis.
On the imaginary axis, the frequency cannot resonate with a real
electronic excitation. The replacement of the continuum by discrete
pseudostates therefore normally produces a smooth finite-basis error in
 the response. 
 On the real axis, by contrast, the sampled frequency can
coincide with a transition from an occupied orbital to a basis-dependent
pseudostate.
These discrete transitions produce basis-dependent poles in $\chi^0$ and $W_0$, 
whose positions and spectral weights can change
 irregularly with the basis set.\cite{golze2020core} 
Within CD-$GW$, these pseudopoles of \(W_0\) enter the self-energy through \(R_n^c\).

 Once such a pseudopole enters the QP-energy window, it can severely distort the self-energy, leading to uncontrolled shifts in the QP energies, multiple roots, or failure of the fixed-point iteration to converge.

Deep-core targets can be particularly sensitive to these
pseudopoles because their residue contributions involve many
occupied intermediate states and sample $W_{np}^c$ over a
broad range of real frequencies,
$|\epsilon_p^0-\Omega|$. When these frequencies probe
excitations into the scattering continuum, the finite-AO
representation can introduce artificial resonances into the
self-energy. Their effect on the QP solution depends on the
positions and spectral weights of the resulting pseudopoles.

Such sensitivity has also been observed in previous
molecular core-level benchmarks.\cite{golze2020core,li2022core}
These studies show that, for several molecular core levels,
the calculated QP energies do not converge smoothly or
monotonically with increasing basis-set cardinal number.
As a result, the extrapolated energies become sensitive to
the specific basis-set points included in the fit.
Here we trace this behavior to the AO representation of the
continuum in the real-axis residue.
To investigate the numerical instabilities induced by AO
pseudopoles more systematically, we examine a series of diatomic
molecules containing elements from the first three periods using
three AO basis-set families: numeric atom-centered orbital (NAO)-valence-correlation
consistency(VCC)-$n$Z,\cite{zhang2013naovcc}
cc-pV$X$Z,\cite{dunning1989ccpv,woon1993ccpv,prascher2011basis}
and mixed basis sets NAO+a$X$Z, which combines FHI-aims tier4 functions with
aug-cc-pwCV$X$Z.\cite{blum2009aims,kendall1992aug,woon1995ccpcv,peterson2002pwcv} For elements without a tier4 basis set, we use all basis functions
from tiers 1 through 3. For elements without an aug-cc-pwCV$X$Z basis
set, we use aug-cc-pCV$X$Z or aug-cc-pV$X$Z instead. 

The computational settings and complete AO results are
provided in Section~S1 and
Table~S2 of the
Supporting Information.

The AO results exhibit strongly state-dependent basis
convergence. Many outer-valence QP energies and LUMO
electron-addition energies vary relatively smoothly with
the basis-set cardinal number, whereas core and
inner-valence energies can show pronounced nonmonotonic
changes and failures of the QP iteration.

For diatomic molecules containing only elements from the
first two periods, the $1s$-derived core QP energies remain
relatively stable, with basis-set-induced variations
typically on the order of $0.5~\mathrm{eV}$. Larger
variations occur for the $1s$-derived levels of molecules
containing third-period elements. For example, the QP
energies of Cl$_2$ $1\sigma_g$ obtained with the
NAO+aQZ and NAO+a5Z basis sets
differ by $6.77~\mathrm{eV}$. Failures of the QP iteration
to converge are denoted by ``NC'' in
Table~S2.
Substantial basis sensitivity also occurs for shallower
core states, such as Cl$_2$ $2\sigma_g$, and inner-valence
states, such as N$_2$ $2\sigma_g$, showing that severe
numerical difficulties are not restricted to the deepest
core levels.

To explain how the numerical stability of a QP energy depends on
 the molecular state, we derive a necessary condition
for a continuum-induced pseudopole to occur near the QP solution
of a target state $n$. Near the Hedin-shifted QP solution, residue
channel $p$ samples the screened interaction at the frequency
\begin{equation}
\omega_p(E)
=\left|E-\Delta H_n-\epsilon_p^0\right|
\simeq \left|\epsilon_n^0-\epsilon_p^0\right|.
\end{equation}
This frequency estimate yields a simple criterion for whether a
target state is exposed to the AO pseudocontinuum. At a real
frequency $\omega$, the resonant transitions in $\chi^0$
[Eq.~\eqref{eq:p0-spectral}] promote an electron from occupied
orbital $i$ to final states at energy $\epsilon_i^0+\omega$. These
final states lie in the scattering continuum when
$\epsilon_i^0+\omega>0$, so the lowest threshold is set by the highest occupied molecular orbital (HOMO),
$\omega>-\epsilon_{\mathrm{HOMO}}^0$. For an occupied
target, the residue channels satisfy
$\epsilon_n^0<\epsilon_p^0\leq\epsilon_{\mathrm{HOMO}}^0$, so the
largest sampled frequency is approximately
$\epsilon_{\mathrm{HOMO}}^0-\epsilon_n^0$. At least one residue
channel thus probes the continuum when
\begin{equation}
\epsilon_n^0<2\epsilon_{\mathrm{HOMO}}^0,
\qquad\text{i.e.,}\qquad
\epsilon_n^0/\epsilon_{\mathrm{HOMO}}^0>2 .
\label{eq:continuum-exposure}
\end{equation}
This criterion has a simple Auger-type interpretation: within the
independent-particle picture, a HOMO electron filling the hole in
orbital $n$ releases enough energy to eject a second HOMO electron.%
\cite{lunnemann2009ultrafast}

For an unoccupied target, the unoccupied residue channels below
the target satisfy
$\epsilon_{\mathrm{LUMO}}^0\leq\epsilon_p^0<\epsilon_n^0$.
The largest sampled frequency is then approximately
$\epsilon_n^0-\epsilon_{\mathrm{LUMO}}^0$. At least one residue channel thus
probes the continuum when
\begin{equation}
\epsilon_n^0>
\epsilon_{\mathrm{LUMO}}^0-\epsilon_{\mathrm{HOMO}}^0 .
\label{eq:continuum-exposure-unoccupied}
\end{equation}

Eq.~\eqref{eq:continuum-exposure} or
Eq.~\eqref{eq:continuum-exposure-unoccupied} is a necessary rather than
a sufficient condition for pseudopole contamination: whether an
exposed state is actually perturbed depends on the positions and
spectral weights of the pseudopoles near the QP solution.
The criterion is tested against the CAP-Sternheimer reference
energies in Section~\ref{sec:complete-molecular-qp-spectra}.

This criterion helps explain the irregular basis-set convergence of
AO QP energies. The smooth
convergence observed for outer-valence and LUMO states follows from
their energies lying outside the range in which the necessary
condition is satisfied.  For core states and those inner-valence states that
satisfy the criterion, the extent to which pseudopoles perturb the
QP energy depends on the particular AO basis. Enlarging the basis
introduces additional pseudostates and changes both the positions
and the spectral weights of the pseudopoles. Thus, even as basis
completeness improves, the QP energies need not converge smoothly.
QP energies are generally more unstable for molecules containing
third-period elements. Heavier elements have more occupied states
spanning a wider energy range. The resulting increase in the number
of residue channels and the wider range of sampled frequencies 
make it more likely that a pseudopole will perturb the self-energy
near the QP solution.

As an illustration, we use the $1\sigma_g$, $2\sigma_g$, and $5\sigma_g$
states of Cl$_2$ as examples of deep-core, shallower-core, and
outer-valence states, respectively. In
Section~S1.2 of the Supporting Information,
Figs.~S1--S4
show the intersections of the two sides of the QP equation for
all three states, together with the AO spectral functions for
$2\sigma_g$.

\subsection{\texorpdfstring{A Systematically Convergent CAP-Sternheimer-\ensuremath{GW} Framework}{A Systematically Convergent CAP-Sternheimer-GW Framework}}
\label{sec:sternheimer-framework}

We use real-space grids for both the real- and imaginary-axis
calculations. Sternheimer equations and Green-function linear solves
evaluate the required operator actions without constructing the
complete unoccupied eigenspectrum, while grid refinement allows
systematic control of spatial discretization errors. On the real
axis, open scattering channels additionally require an outgoing
boundary condition, which we implement using a CAP to suppress
reflections from the finite simulation boundary. For the
imaginary-axis contribution, we evaluate the operator trace using
a deterministic AO subspace and stochastic sampling of its
orthogonal complement in the real-space grid representation. Together, these ingredients yield a $GW$ framework that represents the continuum accurately while allowing systematic control of numerical errors.

\subsubsection{Stable Evaluation of $R_n^c$ with Open Boundary Conditions Implemented by a CAP}
\label{sec:cap-real-axis-residue}

Evaluating the residue in Eq.~\eqref{eq:cd-residue} requires the
screened-interaction matrix element $W_{np}^c$ for each selected
intermediate state $p$.

In the Hedin-shifted calculation, the internal energy argument is
$\Omega=E-\Delta H_n$ for a physical trial energy $E$.
The contour factor in Eq.~\eqref{eq:residue-factor} selects the
intermediate states $p$. Below, $z$ denotes the complex screening
frequency $z=|\epsilon_p^0-\Omega|+i\eta$.

For each selected intermediate state, the transition density serves as the source
\begin{equation}
\rho_{pn}(\mathbf r)=\psi_p^*(\mathbf r)\psi_n(\mathbf r).
\label{eq:main-transition-density}
\end{equation}
The corresponding bare and screened potentials are defined by
\begin{equation}
\begin{aligned}
V_{pn}^{h}&=v\rho_{pn},\\
V_{pn}^{\mathrm{scr}}(z)&=W_0(z)\rho_{pn}.
\end{aligned}
\label{eq:screened-potentials}
\end{equation}
The correlation potential is obtained from the operator action
\begin{equation}
V_{pn}^c(\mathbf r;z)
=\int d^3r'\,
W_0^c(\mathbf r,\mathbf r';z)\rho_{pn}(\mathbf r').
\end{equation}
Using $W_0^c=W_0-v$ [Eq.~\eqref{eq:w0-correlation}], we obtain
\begin{equation}
V_{pn}^{c}(z)=V_{pn}^{\mathrm{scr}}(z)-V_{pn}^{h}.
\end{equation}
Its contraction with the transition density gives the matrix element
entering $R_n^c$,
\begin{equation}
W_{np}^c(z)
=\int d^3r\,\rho_{pn}^*(\mathbf r)
V_{pn}^c(\mathbf r;z).
\label{eq:rn-general-action}
\end{equation}

The screened interaction satisfies the Dyson equation
\begin{equation}
W_0(z)=v+v\chi^0(z)W_0(z).
\label{eq:screening-dyson}
\end{equation}
Applying this equation to $\rho_{pn}$ and rearranging gives the
working equation for the screened potential,
\begin{equation}
[1-v\chi^0(z)]V_{pn}^{\mathrm{scr}}(z)=V_{pn}^{h}.
\label{eq:V-SCR-EQ}
\end{equation}

Equation~\eqref{eq:V-SCR-EQ} is solved iteratively using the actions
of $\chi^0$ and $v$ on a trial screened potential; no explicit
screened-interaction matrix is formed.

The real-space representations of $v$ and $\chi^0$ have been discussed in detail in
our previous work.\cite{peng2025rpa} In particular, the action of $v$ is obtained by solving the
corresponding Poisson equation,
\begin{equation}
\nabla^2V_{pn}^h=-4\pi \rho_{pn}.
\label{eq:poisson-equ}
\end{equation}

To apply $\chi^0(z)$ to a trial potential $V^{(1)}(z)$, we solve
the Sternheimer equations for the occupied orbitals,\cite{sternheimer1954response,baroni2001dfpt}
\begin{equation}
\left[ H^0-\epsilon_i^0\pm z\right]
|\Delta\psi_i^{\pm}(z)\rangle
=-\mathcal Q_{\mathrm{occ}}
 V^{(1)}(z)|\psi_i\rangle .
\label{eq:general-sternheimer-response}
\end{equation}
Here, $\mathcal Q_{\mathrm{occ}}=I-\sum_i^{\mathrm{occ}}
|\psi_i\rangle\langle\psi_i|$ removes the occupied subspace of the
appropriate spin channel, and $V^{(1)}$ is the trial
$V_{pn}^{\mathrm{scr}}$ in the screening solve.
Summing the two frequency branches over the occupied space gives
\begin{equation}
\begin{aligned}
\delta n(\mathbf r;z)
=\sum_i^{\mathrm{occ}}\bigg[
&\psi_i^*(\mathbf r)
\Delta\psi_i^{+}(\mathbf r,z)\\
&+\psi_i(\mathbf r)
\Delta(\psi_i^*)^-(\mathbf r,z)
\bigg]
\equiv\left[ \chi^0(z)V^{(1)}(z)\right](\mathbf r).
\end{aligned}
\label{eq:1-st-density}
\end{equation}
Here, $\Delta(\psi_i^*)^-$ denotes the minus-branch response driven
by the conjugate-orbital source $V^{(1)}(z)\psi_i^*$ at the same
frequency $z$.
A Poisson solve with source $\delta n$ completes the action
$v\chi^0V^{(1)}$. Repeated applications of this map provide the
matrix-free solution of Eq.~\eqref{eq:V-SCR-EQ}.

For $\operatorname{Re}z>0$, the plus branch probes energies below the
occupied reference level, and projecting out the occupied space removes
its occupied-state poles. The minus branch instead probes
$\epsilon_i^0+\operatorname{Re}z$ and becomes an outgoing scattering
response above the vacuum level. As discussed in
Section~\ref{sec:ao-pathologies}, a finite AO basis represents this
continuum by discrete pseudostates. A finite real-space box with a
reflecting boundary suffers from an analogous problem: reflected
outgoing waves form box-dependent standing waves. A grid representation
therefore requires an explicit open-boundary treatment.

We implement the outgoing boundary condition by adding
a CAP to the minus-branch Hamiltonian,
following established absorbing-potential
methods.\cite{riss1993cap,muga2004cap,santra2006cap}
\begin{equation}
\left[ H^0-iW_{\mathrm{CAP}}-\epsilon_i^0- z\right]
|\Delta\psi_i^{-}(z)\rangle
=-\mathcal Q_{\mathrm{occ}}
 V^{(1)}(z)|\psi_i\rangle .
\label{eq:CAP-minus-sternheimer-response}
\end{equation}
We use the cubic profile
\begin{equation}
\begin{aligned}
W_{\mathrm{CAP}}(\mathbf r)
&=\eta_{\mathrm{CAP}}f_{\mathrm{CAP}}(r),\\
f_{\mathrm{CAP}}(r)
&=
\begin{cases}
0, & r\leq R_{\mathrm{cut}},\\[3pt]
\left(
\dfrac{r-R_{\mathrm{cut}}}
{R_{\max}-R_{\mathrm{cut}}}
\right)^3,
&R_{\mathrm{cut}}<r\leq R_{\max}.
\end{cases}
\end{aligned}
\label{eq:cap-profile}
\end{equation}
Here, $r$ denotes the distance from the CAP center, which is  chosen as the molecular midpoint in this work; $\eta_{\mathrm{CAP}}$ sets the CAP strength, $R_{\mathrm{cut}}$ defines the onset of the absorbing region, and $R_{\max}$ is the finite numerical boundary used to approximate spatial infinity.

The CAP damps the outgoing response in an exterior layer before it
reaches the numerical boundary. Its onset must lie outside the
region of appreciable occupied-orbital density.
A suitable convergence criterion is the existence of a plateau in
the CAP strength, within which outgoing waves are absorbed before
reaching the numerical boundary while reflections caused by an
excessively strong absorber remain negligible.\cite{muga2004cap,manolopoulos2002absorber}
Within this interval,
physical quantities of interest, such as $W_{np}^c$, remain
numerically stable. Section~\ref{sec:open-boundary-sternheimer}
examines this behavior and its dependence on the spatial parameters.

\subsubsection{Systematically Convergent Hybrid Stochastic Trace Method}
\label{sec:imaginary-axis-hybrid}
To avoid complete diagonalization of the real-space Hamiltonian
and an explicit sum over all of its eigenstates, we rewrite the
integrand in Eq.~\eqref{eq:cd-imaginary} as an operator trace and
evaluate it through operator actions. Define
\begin{equation}
\mathcal A_n(\Omega,i\omega')
=G_0(\Omega+i\omega')\psi_nW_0^c(i\omega')\psi_n^*,
\label{eq:in-trace-form}
\end{equation}
where $\psi_n$ and $\psi_n^*$ denote multiplication operators,
acting from right to left, and $\Omega=E-\Delta H_n$ is the
internal energy argument introduced above.

Using the reciprocity relation
$W_0^c(\mathbf r,\mathbf r';i\omega')
=W_0^c(\mathbf r',\mathbf r;i\omega')$ and interchanging the
spatial integration variables, we identify the contraction
$\langle\psi_p|\psi_nW_0^c(i\omega')\psi_n^*|\psi_p\rangle$
with $W_{np}^c(i\omega')$ in Eq.~\eqref{eq:wnm}.
The diagonal matrix element in a KS eigenstate is therefore
\begin{equation}
\langle\psi_p|\mathcal A_n(\Omega,i\omega')|\psi_p\rangle
=\frac{W_{np}^c(i\omega')}{\Omega+i\omega'-\epsilon_p^0}.
\label{eq:trace-spectral-diagonal}
\end{equation}
Summing these diagonal elements reproduces the spectral sum in
Eq.~\eqref{eq:cd-imaginary}, giving
\begin{equation}
I_n^c(\Omega)
=\frac{1}{2\pi}\int_{-\infty}^{\infty}d\omega'\,
\operatorname{Tr}\mathcal A_n(\Omega,i\omega').
\label{eq:In-Tr}
\end{equation}

The $W_0^c(i\omega')$ action follows the same
Poisson--Sternheimer procedure as on the real axis, now evaluated
at imaginary frequency. The response carries no outgoing flux
and requires no CAP. The Green function at $z=\Omega+i\omega'$
satisfies
\begin{equation}
[z-H^0(\mathbf r)]G_0(\mathbf r,\mathbf r';z)
=\delta(\mathbf r-\mathbf r').
\label{eq:green-defining-equation}
\end{equation}
For an input $|\phi\rangle$, define its Green-function response by
\begin{equation}
\varphi(\mathbf r)
=\int d^3r'\,G_0(\mathbf r,\mathbf r';z)\phi(\mathbf r').
\end{equation}
Applying $z-H^0$ and using
Eq.~\eqref{eq:green-defining-equation} yields the working equation
\begin{equation}
[z-H^0]|\varphi\rangle=|\phi\rangle,
\qquad |\varphi\rangle=G_0(z)|\phi\rangle.
\label{eq:G-act}
\end{equation}
Thus the Green-function action is obtained by solving a linear
equation, without constructing its kernel or the complete KS
eigenspectrum.

To evaluate the trace, we introduce independent random vectors
$|\xi_s\rangle$ satisfying
\begin{equation}
\mathbb E[|\xi_s\rangle\langle\xi_s|]=I,
\end{equation}
where $\mathbb E$ denotes the ensemble expectation and $I$ is the
identity operator. The finite-sample trace estimator is\cite{bekas2007diagonal,avron2011trace}
\begin{equation}
T_n^{\mathrm{rand}}
=\frac{1}{N_s}\sum_{s=1}^{N_s}
\langle\xi_s|\mathcal A_n|\xi_s\rangle,
\qquad
\mathbb E[T_n^{\mathrm{rand}}]=\operatorname{Tr}\mathcal A_n.
\label{eq:pure-stochastic-trace}
\end{equation}
It is unbiased: its ensemble average equals the full trace,
although a finite sample retains statistical uncertainty.\cite{hutchinson1989}

Purely stochastic estimation can require many samples. To reduce
the sampling variance, we extend the subspace--complement strategy
of our Delta-Sternheimer method\cite{peng2026deltasternheimer} to
the imaginary-axis integral of $GW$.
An AO-basis DFT calculation provides a set of KS orbitals spanning
the finite AO space, which we use as the deterministic subspace.
Denoting these orthonormal AO--KS orbitals by
$|\psi_p^{\mathrm{AO}}\rangle$, define
\begin{equation}
\begin{aligned}
P_{\mathrm{AO}}&=\sum_{p=1}^{N_{\mathrm{AO}}}
|\psi_p^{\mathrm{AO}}\rangle\langle\psi_p^{\mathrm{AO}}|,\\
Q&=I-P_{\mathrm{AO}}.
\end{aligned}
\label{eq:q-projector}
\end{equation}
For $|\xi_s^Q\rangle=Q|\xi_s\rangle$, the hybrid estimator is
\begin{equation}
\begin{split}
T_n^{\mathrm{hyb}}
={}&\sum_{p=1}^{N_{\mathrm{AO}}}
\langle\psi_p^{\mathrm{AO}}|\mathcal A_n|\psi_p^{\mathrm{AO}}\rangle\\
&+\frac{1}{N_s}\sum_{s=1}^{N_s}
\langle\xi_s^Q|\mathcal A_n|\xi_s^Q\rangle.
\end{split}
\label{eq:stochastic-trace}
\end{equation}
The first term is the deterministic AO contribution; the second
samples its orthogonal complement. Since the projected probes
satisfy $\mathbb E[|\xi_s^Q\rangle\langle\xi_s^Q|]=Q$, the two
terms together recover the full trace in expectation.

Let $X_s$ denote the frequency-integrated
contribution of the $s$th projected random vector to $I_n^c$.
Writing the deterministic AO contribution as $I_{n,\mathrm{AO}}^c$,
the integral estimate is
\begin{equation}
\widehat I_n^c=I_{n,\mathrm{AO}}^c+\bar X,
\qquad \bar X=\frac{1}{N_s}\sum_{s=1}^{N_s}X_s.
\end{equation}
Here, $\widehat I_n^c$ denotes the finite-sample estimate
of $I_n^c$, with the hat distinguishing the estimate
from its infinite-sample limit at fixed numerical settings.
For $N_s>1$, its estimated sampling standard error(SE) is
\begin{equation}
\mathrm{SE}(\widehat I_n^c)
=\left[\frac{1}{N_s(N_s-1)}
\sum_{s=1}^{N_s}(X_s-\bar X)^2\right]^{1/2}.
\label{eq:in-sampling-se}
\end{equation}
The deterministic term introduces no sampling uncertainty.
For independent, identically distributed samples with
finite variance, the sampling standard error scales as
$N_s^{-1/2}$. For sufficiently large $N_s$, the central
limit theorem motivates approximate normal confidence
intervals: $\widehat I_n^c\pm\mathrm{SE}$ and
$\widehat I_n^c\pm1.96\,\mathrm{SE}$ correspond to
approximately 68\% and 95\% confidence levels,
respectively, for the infinite-sample
integral.\cite{robert2004montecarlo}
The SE therefore provides an estimate of the stochastic
sampling error in $I_n^c$.

\subsection{Diatomic Implementation in Prolate Spheroidal Coordinates}
\label{sec:diatomic-implementation}

We now apply the systematically convergent $GW$ scheme introduced in Section~\ref{sec:sternheimer-framework} to diatomic molecules. The two atoms, separated by a distance $R$, are placed on the $z$ axis symmetrically with respect to the origin. Taking the two nuclear positions as the foci, we introduce
prolate spheroidal coordinates $(\mu,\nu,\theta)$,
which have been used extensively in fully numerical
electronic-structure calculations for diatomic
molecules.\cite{becke1982diatomic,lehtola2019diatomic} For an arbitrary point in space, let $r_A$ and $r_B$ denote its distances from atoms $A$ and $B$, respectively. The coordinates are then defined through
\begin{equation}
\cosh\mu=\frac{r_A+r_B}{R},
\qquad
\cos\nu=\frac{r_A-r_B}{R}.
\end{equation}

Owing to the axial symmetry of the diatomic system, the dependence on the azimuthal coordinate $\theta$ can be separated analytically, so that the subsequent calculations are two-dimensional.

For convenience, in the following we use the index $q$ to denote the coordinate pair $(\mu,\nu)$. In prolate spheroidal coordinates, the KS orbital of a diatomic molecule can be separated as
\begin{equation}
\psi_p(\mathbf r)
=
f_p(q)e^{im_p\theta},
\end{equation}
where $m_p$ denotes the magnetic quantum number of the $p$th orbital. By contrast, the electron density and the effective potential are independent of $\theta$,
\begin{equation}
n(\mathbf r)=n(q),
\qquad
V_{\mathrm{eff}}(\mathbf r)=V_{\mathrm{eff}}(q).
\end{equation}
Accordingly, the KS equation can also be separated as
\begin{equation}
H_{m_p} f_p(q)
=
\epsilon_p^0 f_p(q),
\end{equation}
where
\begin{equation}
H_{m_p}
=
-\frac{1}{2}\nabla_{m_p}^{2}
+
V_{\mathrm{eff}}(q).
\end{equation}
Here, $H_m$ denotes the restriction of the KS Hamiltonian $H^0$ to the magnetic quantum-number channel $m$, and $\nabla_m^2$ is the corresponding two-dimensional Laplacian. The explicit expression for $\nabla_m^2$ is given in Section~S2 of the Supporting Information.

The two-dimensional Poisson--Sternheimer construction
follows our earlier random-phase approximation (RPA) formulation.\cite{peng2025rpa}
We first describe the evaluation of the $R_n^c$ term.
The transition density separates as
\begin{equation}
    \rho_{pn}(\mathbf{r})=\rho_{pn}(q)e^{iM\theta}
\end{equation}
with $\rho_{pn}(q)=f_p^*(q)f_n(q)$ and $M=m_n-m_p$.
The potential has the same azimuthal dependence,
$V_{pn}^h(\mathbf r)=V_{pn}^h(q)e^{iM\theta}$, so the Poisson equation becomes
\begin{equation}
    \nabla_{M}^2 V_{pn}^h(q)=-4\pi \rho_{pn}(q).
    \label{eq:Poisson-2D}
\end{equation}

For a perturbation $V^{(1)}(q;z)e^{iM\theta}$, multiplication by
$\psi_i=f_i(q)e^{im_i\theta}$ produces a source in channel
$m_i+M$. Writing $\Delta\psi_i^\pm=\Delta f_i^\pm
e^{i(m_i+M)\theta}$ gives
\begin{equation}
\begin{split}
&[H_{m_i+M}-\epsilon_i^0\pm z]\,
\Delta f_{i}^{\pm}(q;z)\\
&\qquad=-\mathcal Q_{\mathrm{occ},m_i+M}
\big[V^{(1)}(q;z)f_i(q)\big].
\end{split}
\label{eq:main-prolate-sternheimer}
\end{equation}
The projector removes the occupied states in that response channel.
The conjugate-orbital source $V^{(1)}f_i^*$ instead belongs to
$M-m_i$ and obeys
\[
\begin{split}
&[H_{M-m_i}-\epsilon_i^0-z]\Delta(f_i^*)^-\\
&\qquad=-\mathcal Q_{\mathrm{occ},M-m_i}
\big[V^{(1)}f_i^*\big].
\end{split}
\]
Both orbital-density products return to channel $M$, giving
 \begin{equation}
\begin{aligned}
\delta n(\mathbf r;z)
=\sum_i^{\mathrm{occ}}\bigg[
&f_i^*(q)e^{-im_i\theta}
\Delta f_i^{+}( q,z)e^{i(M+m_i)\theta}\\
&+f_i(q)e^{im_i\theta}
\Delta (f_i^*)^{-}( q,z)e^{i(M-m_i)\theta}
\bigg]=\delta n(q;z) e^{iM\theta}.
\end{aligned}
\label{eq:1-st-density-2D}
\end{equation}

Each outgoing minus-branch equation uses the CAP in its own
response channel: $H_{m_i+M}-iW_{\mathrm{CAP}}$ for $\Delta f_i^-$
and $H_{M-m_i}-iW_{\mathrm{CAP}}$ for $\Delta(f_i^*)^-$.
No CAP is used on the imaginary axis. Combining the Poisson and
Sternheimer actions yields $V_{pn}^{\mathrm{scr}}$ from
Eq.~\eqref{eq:V-SCR-EQ}; subtracting $V_{pn}^h$ gives $V_{pn}^c$.
The final contraction is
\begin{equation}
W_{np}^c(z)
=\int d\Gamma(q)\,\rho_{pn}^*(q)
V_{pn}^c(q;z).
\label{eq:rn-diatomic-action}
\end{equation}
Here, $d\Gamma(q)=2\pi J(q)d\mu\,d\nu$ includes the azimuthal
integral; $J$ is given in Section~S2 of the
Supporting Information.

We next describe the evaluation of the imaginary-axis contribution
$I_n^c$ for diatomic molecules. The hybrid estimator introduced in
Section~\ref{sec:imaginary-axis-hybrid} requires the action of
$\mathcal A_n$ on each AO--KS function and each projected random
vector. We evaluate these actions separately in each azimuthal
 channel $m$. 
For an input $\phi(\mathbf r)=F_m(q)e^{im\theta}$,
multiplication by $\psi_n^*$ gives
$\psi_n^*(\mathbf r)\phi(\mathbf r)
=f_n^*(q)F_m(q)e^{i(m-m_n)\theta}$.
The source therefore lies in the azimuthal channel
$M=m-m_n$. 
Owing to the axial symmetry, the correlation potential
generated by this source has the same angular dependence:
\begin{equation}
\begin{split}
&V^c(q;i\omega')e^{iM\theta}\\
&\quad=
\int d^3r'\,
W_0^c(\mathbf r,\mathbf r';i\omega')
\psi_n^*(\mathbf r')\phi(\mathbf r').
\end{split}
\label{eq:main-diatomic-action-chain}
\end{equation}
Its two-dimensional amplitude $V^c(q;i\omega')$ is evaluated
using the same Poisson--Sternheimer procedure described above:
the bare potential is generated from the source amplitude
$f_n^*F_m$, the screened-potential equation is solved at
$z=i\omega'$ in channel $M$, and the bare potential is
subtracted from the screened potential.  
Multiplication of $V^c$ by $f_n$ returns the result to one-particle
channel $m$. The remaining Green-function action is obtained by
solving
\begin{equation}
\left[\Omega+i\omega'-H_m\right]
\varphi_m(q;\Omega,i\omega')
=
f_n(q)V^c(q;i\omega').
\label{eq:main-diatomic-green-action}
\end{equation}
The solution $\varphi_m e^{im\theta}$ is the output
$\mathcal A_n\phi$. No occupied-space projector is applied in this
step, because $G_0$ includes both occupied and unoccupied states.
The scalar required for the trace estimator is then
\begin{equation}
\begin{split}
\langle\phi|\mathcal A_n(\Omega,i\omega')|\phi\rangle
={}&
\int d\Gamma(q)\,F_m^*(q)\\
&\times\varphi_m(q;\Omega,i\omega').
\end{split}
\label{eq:main-diatomic-trace-element}
\end{equation}

The same sequence is repeated for every deterministic AO--KS input
and every projected random input. 
The projector $Q$ of Eq.~\eqref{eq:q-projector}
removes the AO subspace before each random input is used.
Within each $m$ channel, the AO contributions are summed and the
projected-random contributions are averaged over $N_s$ samples.
Summing the two terms over all retained signed channels gives
$T_n^{\mathrm{hyb}}(\Omega,i\omega')$ in
Eq.~\eqref{eq:stochastic-trace}. The imaginary-axis integral is
therefore evaluated as
\begin{equation}
I_n^c(\Omega)
\simeq
\frac{1}{2\pi}
\int_{-\infty}^{\infty}d\omega'\,
T_n^{\mathrm{hyb}}(\Omega,i\omega').
\label{eq:main-diatomic-in-trace}
\end{equation}

\section{Computational Workflow and Numerical Protocol}
\label{sec:computational-protocol}

All calculations in this work use a nonrelativistic, all-electron
PBE reference.\cite{perdew1996pbe} For a target state $n$, the QP energy is obtained
 through the following procedure.
\begin{enumerate}

\item
An all-electron PBE calculation is performed using
FHI-aims under the NAO+a$X$Z basis set.\cite{blum2009aims,kendall1992aug,peterson2002pwcv,prascher2011basis,woon1995ccpcv,dunning1989ccpv,woon1993ccpv}
This calculation provides the data required to reconstruct
the effective potential on the real-space grid and the AO--KS
eigenfunctions used to construct the trace-evaluation subspace.
FHI-aims also provides the static matrix elements
$\langle\psi_n|v_{\mathrm{xc}}|\psi_n\rangle$ and
$\langle\psi_n|\Sigma_x|\psi_n\rangle$. 
In Section~S4 of the Supporting Information,
we use Cl$_2$ to examine the convergence of the KS eigenvalues and
the static matrix elements  along the
NAO+a$X$Z basis-set sequence. For the states tested,
both the KS eigenvalues and the static matrix elements are converged
to meV precision with the NAO+a$5$Z basis set.
\item
Separate two-dimensional prolate spheroidal grids are used
for the imaginary-axis integral and the real-axis residue.
The effective potential on each grid is obtained using
the interpolation and reconstruction procedure described
in our previous work on all-electron RPA calculations
for diatomic molecules.\cite{peng2025rpa}
The coordinate operators and integration conventions are
given in Section~S2 of the Supporting Information.

\item
The hybrid trace space for $I_n^c$ is constructed in
one-particle channels $|m|\leq m_{\max}$.
Within each channel, the AO--KS functions are represented
on the grid to form the deterministic subspace.
A channel-dependent number $N_s$ of random vectors samples
the orthogonal complement defined by Eq.~\eqref{eq:q-projector}.
The imaginary-axis correlation potentials in
Eq.~\eqref{eq:main-diatomic-action-chain} are independent
of the trial QP energy and can therefore be precomputed
and reused during the QP iteration.

\item
The displaced calibration introduced in
Section~\ref{sec:hedin-shift} is evaluated at
$\Omega_{\mathrm{cal}}=\epsilon_n^0+50~\mathrm{meV}$,
corresponding to $\delta=+50~\mathrm{meV}$ and consistent
with the default offset in the FHI-aims CD-$GW$ implementation.
At $\Omega_{\mathrm{cal}}$, we scan the CAP strength and
evaluate $R_n^c$ using a value within its stable plateau.
The integral $I_n^c$ is evaluated at the same energy.
Together with the static matrix elements, the resulting
correlation self-energy determines the Hedin shift
$\Delta H_n$.
The sensitivity to $\delta$ is tested for three representative
Cl$_2$ states using positive offsets from 10 to $50~\mathrm{meV}$
(Section~S6 and
Table~S12 of the Supporting Information).
The resulting QP energies differ by only a few meV,
with a maximum deviation of $5.2~\mathrm{meV}$ from the
$\delta=50~\mathrm{meV}$ reference.

\item
The QP iteration starts from
$E_n^{(0)}=\epsilon_n^0+\Delta H_n+0.05~\eV$.
At iteration $k$, both $I_n^c$ and $R_n^c$ are evaluated
at the internal frequency
$\Omega^{(k)}=E_n^{(k)}-\Delta H_n$.
The correlation self-energy is inserted into
Eq.~\eqref{eq:hedin-qp} to obtain the unmixed update
$E_{n,\mathrm{new}}^{(k)}$.
Linear mixing gives
$E_n^{(k+1)}=\tfrac12 E_n^{(k)}+\tfrac12 E_{n,\mathrm{new}}^{(k)}$,
and the iteration stops when the unmixed residual satisfies
\begin{equation}
\left|E_{n,\mathrm{new}}^{(k)}-E_n^{(k)}\right|
<1.5\times10^{-5}\,\mathrm{Ha}
\quad (0.408~\mathrm{meV}).
\label{eq:protocol-qp-convergence}
\end{equation}

\end{enumerate}
\section{Results and Discussion}
\label{sec:results-discussion}

\subsection{Open-Boundary Stabilization of a Real-Frequency Sternheimer Response}
\label{sec:open-boundary-sternheimer}

Section~\ref{sec:cap-real-axis-residue} identifies the outgoing boundary condition of the minus Sternheimer branch as an essential requirement for evaluating $W_0^c$ on the real axis. We first test this elementary response in isolation, with both the perturbing potential and the occupied orbital held fixed.
We test whether the CAP suppresses finite-boundary reflections and yields results that remain stable as the CAP parameters are varied and the uniform broadening is reduced. The corresponding test of the complete residue $R_n^c$ follows in Section~\ref{sec:cap-converged-rn}.

The test system is N$_2$ at an internuclear distance of
$2.07~\mathrm{bohr}$. We select its first occupied orbital,
$1\sigma_g$. Throughout this work, subscripts on quantities associated with molecular states follow the energy ordering of the orbitals; the $1\sigma_g$ orbital of N$_2$ is therefore labeled by the subscript \(1\).

The fixed perturbing potential is
\begin{equation}
V^{(1)}=v\rho_{11}.
\label{eq:n2-state1-vrho11}
\end{equation}
Here, $\rho_{11}(\mathbf r)=|\psi_1(\mathbf r)|^2$.
The minus branch of Eq.~\eqref{eq:general-sternheimer-response}
is evaluated at the effective one-electron energy
$\epsilon_1^0+\operatorname{Re}z$.
We denote this energy by $E_{\mathrm{scatt}}$.
Without a CAP, the equation solved in this test is
\begin{equation}
\left[H^0-E_{\mathrm{scatt}}-i\eta\right]
|\Delta\psi_1^-\rangle
=-\mathcal Q_{\mathrm{occ}}V^{(1)}|\psi_1\rangle.
\label{eq:n2-state1-capfree-minus}
\end{equation}
Here, $\eta=\operatorname{Im}z>0$ is the uniform real-axis broadening.
We choose
\begin{equation}
E_{\mathrm{scatt}}=50~\eV.
\label{eq:n2-state1-scattering-energy}
\end{equation}
The effective energy therefore lies in the scattering continuum,
and the response requires an outgoing boundary condition.

Two diagnostics characterize the response. First, we examine
$r_N\Delta\psi_1^-$ along a near-axis path moving outward from one
of the N nuclei. Here, $r_N$ denotes the distance from the selected
N nucleus and is used both as the horizontal coordinate and as the
radial prefactor in the response profiles.
Second, we evaluate the complex source projection
\begin{equation}
\mathcal P_1^-
=\langle V^{(1)}\psi_1|\Delta\psi_1^-\rangle,
\label{eq:n2-state1-projection}
\end{equation}
which is the $1\sigma_g$ minus-branch contribution to the
potential-contracted independent-particle response
$\langle V^{(1)}|\chi^0(z)|V^{(1)}\rangle$.

The CAP onset should lie outside the region of appreciable
occupied-electron density. Its purpose is to impose the outgoing
boundary condition on the scattering response while leaving
the bound-electron region free of artificial absorption.

\begin{figure}[htbp]
\centering
\includegraphics[width=0.96\linewidth]{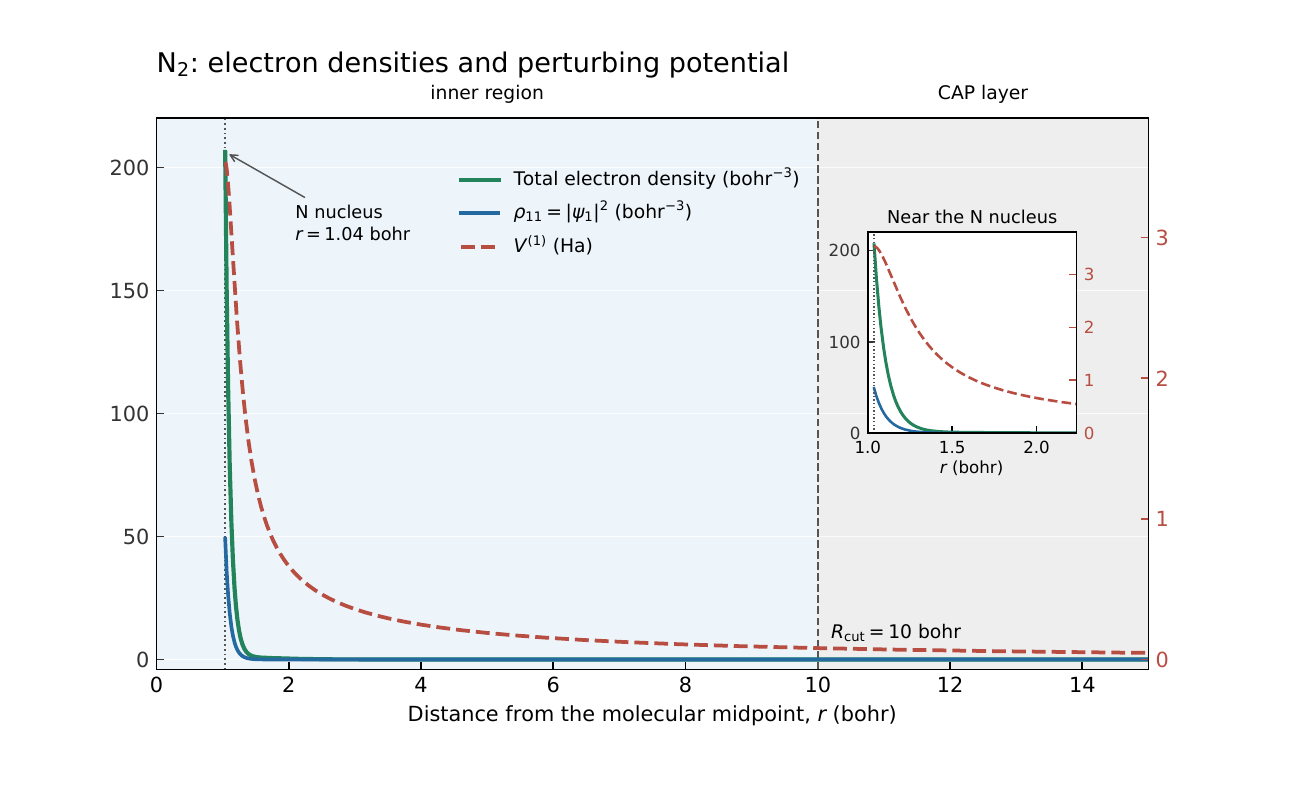}
\caption{Spatial profiles of the total PBE electron density
(green), the orbital density
$\rho_{11}$ (blue), and the perturbing potential
$V^{(1)}$ (red dashed) for N$_2$.
The densities use the left linear axis and the potential uses
the right linear axis; the density unit is bohr$^{-3}$ and
the potential unit is Ha.
The profiles are sampled along the near-axis path $\nu=\pi/300$.
Here, $r$ denotes the distance from the molecular midpoint; the
selected N nucleus is at $r=1.04~\mathrm{bohr}$. The response profiles
in Figs.~\ref{fig:n2-state1-cap0-eta-diagnostics},
\ref{fig:n2-state1-cap0-rmax-diagnostics}, and
\ref{fig:n2-state1-cap-plateau-fields} instead use $r_N$, the distance
from the selected N nucleus, and display $r_N\Delta\psi_1^-$ as a
function of $r_N$.
The dashed vertical line marks $R_{\mathrm{cut}}=10~\mathrm{bohr}$;
the blue and gray backgrounds indicate the unabsorbed inner
region and the CAP layer. The inset resolves the near-atomic profiles.}
\label{fig:n2-density-cap-region}
\end{figure}

Figure~\ref{fig:n2-density-cap-region} shows the
total PBE electron density, $\rho_{11}$, and $v\rho_{11}$ along
the same near-axis path as the response profiles. On this basis,
we place the absorption onset at $R_{\mathrm{cut}}=10~\mathrm{bohr}$
and refer to the region inside this onset as the inner region.

The final contractions show why the response in this inner
region is the main convergence target. The projection
$\mathcal P_1^-$ in Eq.~\eqref{eq:n2-state1-projection} weights
$\Delta\psi_1^-$ with $V^{(1)}\psi_1$, which is localized by the
bound orbital even though $V^{(1)}$ has a long-range Coulomb tail.
Likewise, the induced density contains products of the responses
with occupied orbitals [Eq.~\eqref{eq:1-st-density}], and the
screened potential is ultimately contracted with the transition
density $\rho_{pn}=\psi_p^*\psi_n$ to obtain $W_{np}^c$
[Eq.~\eqref{eq:rn-general-action}]. 
We therefore focus on recovering the correct physical response in the
inner region by using the CAP to suppress reflections from the finite boundary.

\begin{figure}[htbp]
\centering
\includegraphics[width=0.99\linewidth]{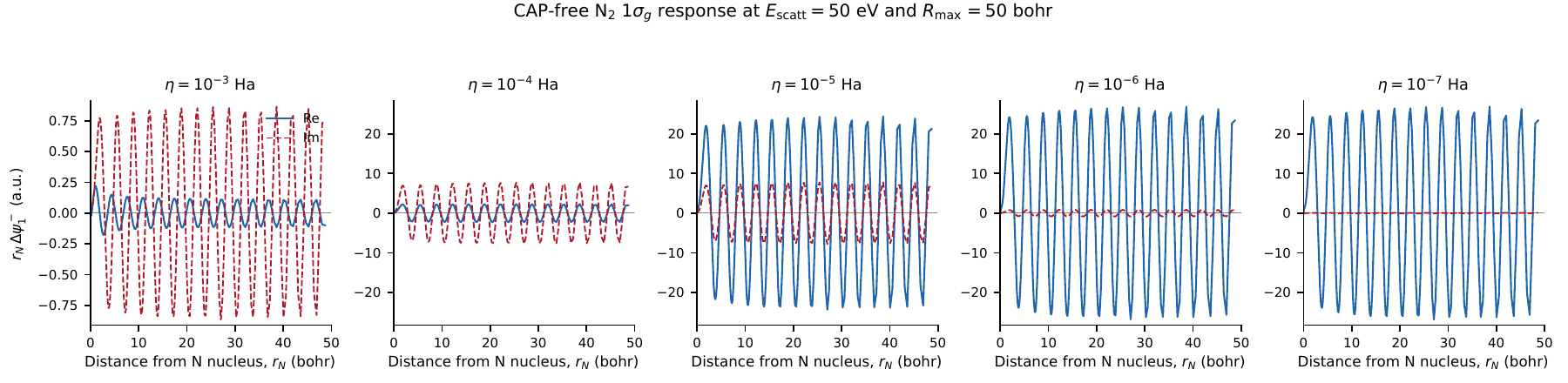}
\caption{Real and imaginary parts of $r_N\Delta\psi_1^-$ as functions of $r_N$ for the CAP-free N$_2$ $1\sigma_g$ minus-branch Sternheimer response at different values of $\eta$.
}
\label{fig:n2-state1-cap0-eta-diagnostics}
\end{figure}

We first set the CAP to zero on a $384\times150$ grid with $R_{\max}=50~\mathrm{bohr}$ and reduce $\eta$ from $10^{-3}$ to $10^{-7}~\Ha$.
Figure~\ref{fig:n2-state1-cap0-eta-diagnostics} shows the spatial
profiles of the response wavefunction for different values of $\eta$.
Table~\ref{tab:n2-state1-cap0-eta-projection} reports the
corresponding values of $\mathcal P_1^-$. 
Without a CAP, the response wavefunction exhibits a clear
standing-wave character. As $\eta$ is progressively reduced,
the real part of the response converges to a
well-defined standing-wave solution, whereas the imaginary
part nearly vanishes in the small-$\eta$ limit.

\begin{table}[htbp]
\centering
\caption{CAP-free source projection $\mathcal P_1^-$ for different values of $\eta$ ($R_{\max}=50~\mathrm{bohr}$).}
\label{tab:n2-state1-cap0-eta-projection}
\begin{tabular}{r r r }
\hline
$\eta$ (Ha) & $\operatorname{Re}\mathcal P_1^-$ (eV) & $\operatorname{Im}\mathcal P_1^-$ (eV)\\
\hline
$10^{-3}$ & $4.160$ & $-4.062$ \\
$10^{-4}$ & $-4.185$ & $-27.466$ \\
$10^{-5}$ & $-82.337$ & $-27.575$ \\
$10^{-6}$ & $-90.997$ & $-3.033$ \\
$10^{-7}$ & $-91.092$ & $-0.304$ \\
\hline
\end{tabular}
\end{table}

\begin{figure}[htbp]
\centering
\includegraphics[width=0.92\linewidth]{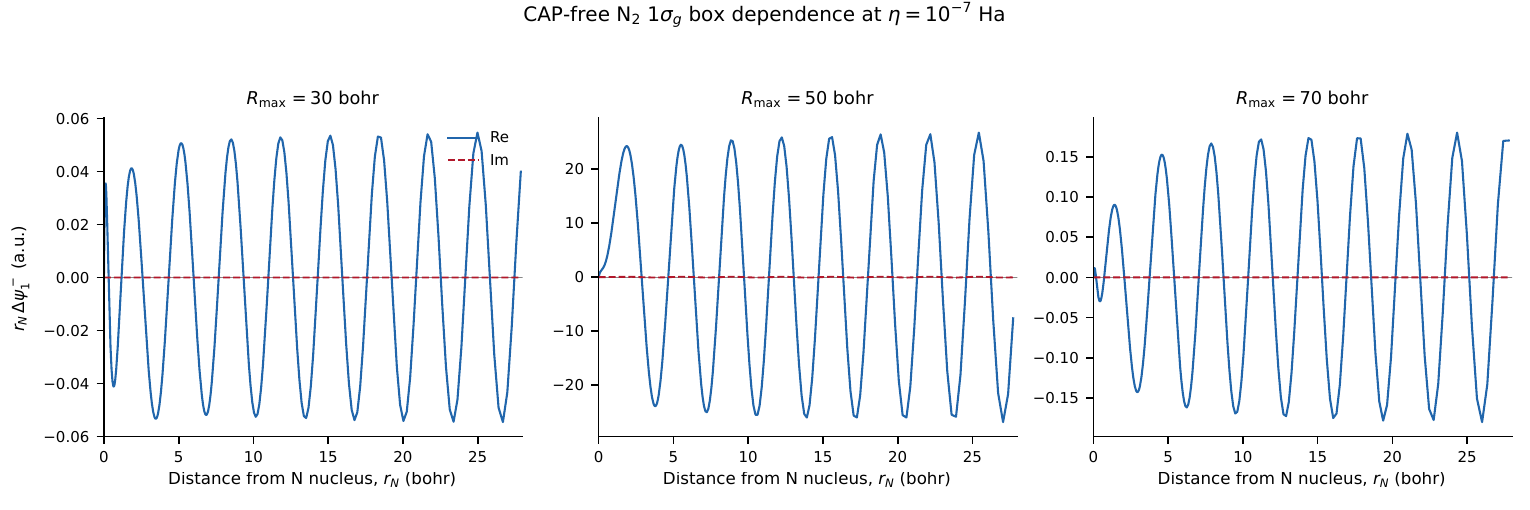}
\caption{CAP-free N$_2$ $1\sigma_g$ response at $\eta=10^{-7}~\Ha$ for $R_{\max}=30$, 50, and $70~\mathrm{bohr}$.
The panels show $r_N\Delta\psi_1^-$ as a function of $r_N$ over the same axial interval. Independent vertical scales are used because the box-dependent amplitudes differ by orders of magnitude.
}
\label{fig:n2-state1-cap0-rmax-diagnostics}
\end{figure}

Next, at $\eta=10^{-7}~\Ha$, we compare $R_{\max}=30$, 50, and $70~\mathrm{bohr}$. As shown in Fig.~\ref{fig:n2-state1-cap0-rmax-diagnostics} and Table~\ref{tab:n2-state1-cap0-rmax-projection}, the response amplitudes and the real parts of the source projection change strongly and nonmonotonically with the box size, showing that the CAP-free response does not converge over the tested range.

\begin{table}[htbp]
\centering
\caption{Box-size dependence of the CAP-free response at $\eta=10^{-7}~\Ha$.}
\label{tab:n2-state1-cap0-rmax-projection}
\begin{tabular}{r r r}
\hline
$R_{\max}$ (bohr) & $\operatorname{Re}\mathcal P_1^-$ (eV) & $\operatorname{Im}\mathcal P_1^-$ (eV)\\
\hline
$30$ & $-3.946$ & $-2.232\times10^{-5}$\\
$50$ & $-91.092$ & $-0.304$\\
$70$ & $-1.489$ & $-2.914\times10^{-5}$\\
\hline
\end{tabular}
\end{table}
We next apply the CAP defined in Eq.~\eqref{eq:cap-profile},
centered at the molecular midpoint and acting in the region
outside $R_{\mathrm{cut}}=10~\mathrm{bohr}$.
The resulting Sternheimer equation becomes
\begin{equation}
\left[
H^0-E_{\mathrm{scatt}}
-i\eta_{\mathrm{CAP}}f_{\mathrm{CAP}}
-i\eta
\right]
|\Delta\psi_1^-\rangle
=
-\mathcal Q_{\mathrm{occ}}V^{(1)}|\psi_1\rangle.
\label{eq:n2-state1-cap-minus}
\end{equation}

\begin{figure}[htbp]
\centering
\includegraphics[width=0.86\linewidth]{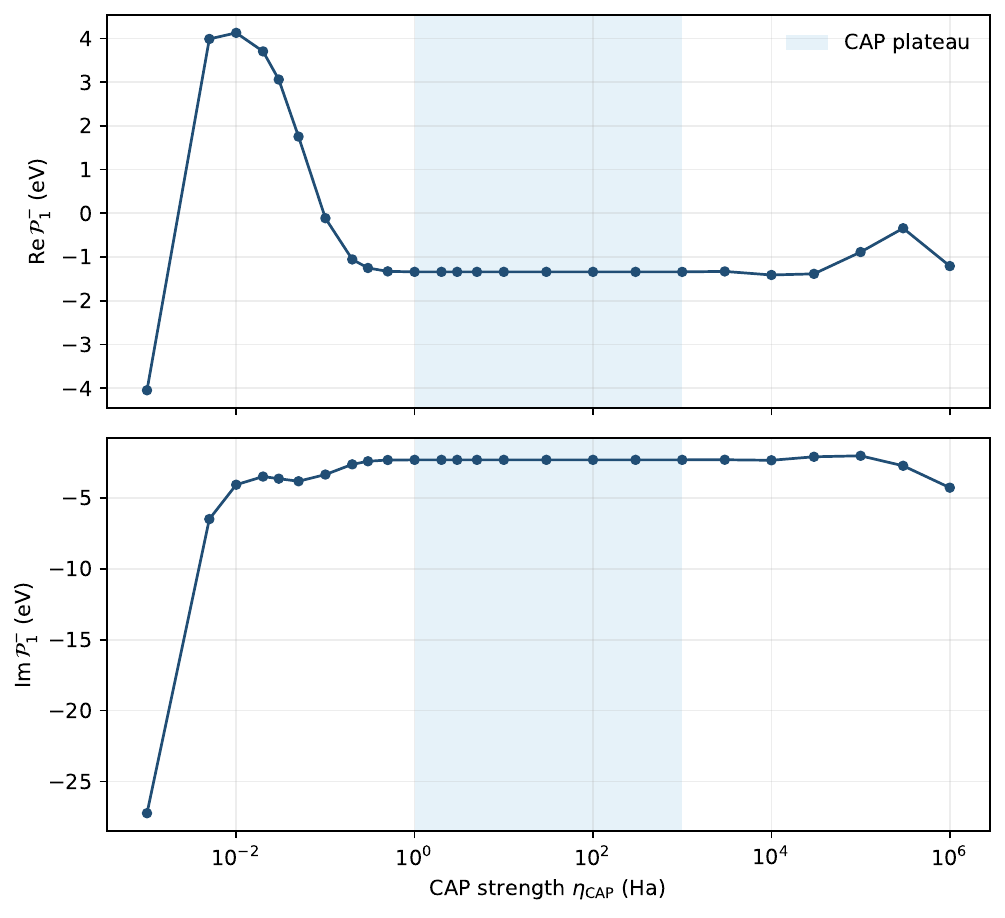}
\caption{CAP-strength scan of the source projection for the N$_2$ $1\sigma_g$ minus-branch response at $\eta=10^{-7}~\Ha$. The shaded region marks the sampled stability interval, $\eta_{\mathrm{CAP}}=1$--$1000~\Ha$.}
\label{fig:n2-state1-cap-projection-scan}
\end{figure}

Keeping $\eta=10^{-7}~\Ha$ fixed, we scan
$\eta_{\mathrm{CAP}}$ over a broad range of values and
monitor the resulting source projection $\mathcal P_1^-$.
The results are shown in
Fig.~\ref{fig:n2-state1-cap-projection-scan}.

Figure~\ref{fig:n2-state1-cap-projection-scan} reveals the three regimes anticipated in Section~\ref{sec:cap-real-axis-residue}. For strengths below $1~\Ha$, insufficient absorption leaves the projection sensitive to the CAP. Over the intermediate range of 1--$1000~\Ha$, both
components remain nearly CAP-independent, with deviations
below $1~\mathrm{meV}$ from
$\mathcal P_1^-\simeq(-1.339-2.310i)~\eV$, whereas still larger strengths change the response again. We refer to this intermediate stable region as the CAP plateau. 

\begin{figure}[htbp]
\centering
\includegraphics[width=0.99\linewidth]{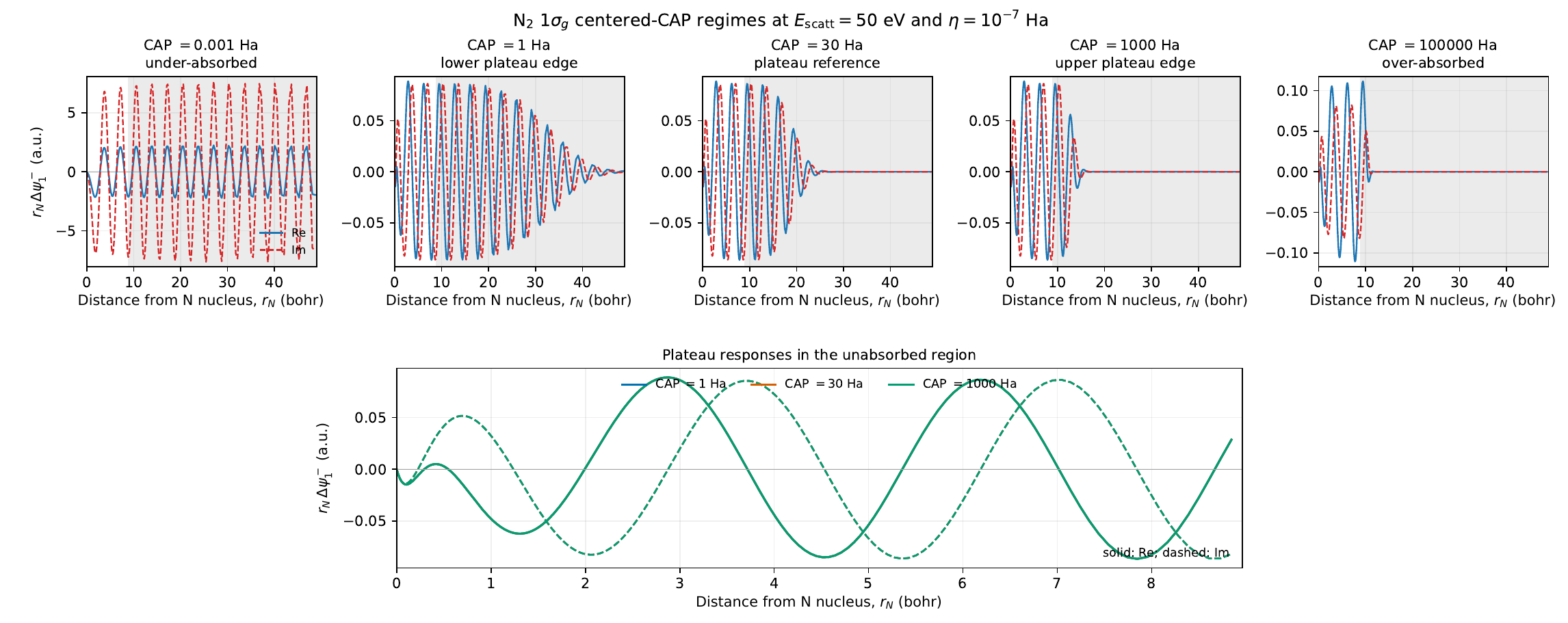}
\caption{N$_2$ $1\sigma_g$ response with different CAP strengths at $E_{\mathrm{scatt}}=50~\eV$ and $\eta=10^{-7}~\Ha$, from the under-absorbing through the over-absorbing regimes. 
The upper row shows $r_N\Delta\psi_1^-$ as a function of $r_N$.
Gray shading marks the absorbing layer, which begins 10 bohr from the molecular midpoint.
The lower panel overlays the three plateau calculations on common scales in the inner region. For each response component, the three curves overlap so closely that they appear as a single line.}
\label{fig:n2-state1-cap-plateau-fields}
\end{figure}

We next examine the spatial response wavefunction at
different CAP strengths
(Fig.~\ref{fig:n2-state1-cap-plateau-fields}).
For $\eta_{\mathrm{CAP}}=10^{-3}~\Ha$,
the absorption is insufficient, and the response wavefunction
retains a pronounced standing-wave character.
For $\eta_{\mathrm{CAP}}=1$, 30, and $1000~\Ha$, the
outgoing response is effectively absorbed before reaching
the outer boundary, although the attenuation rates differ
among the three cases. Most importantly, the response
wavefunctions coincide in the unabsorbed inner region,
as shown in the lower panel of
Fig.~\ref{fig:n2-state1-cap-plateau-fields}.
When $\eta_{\mathrm{CAP}}=10^5~\Ha$, the absorption is
excessively strong, and reflections induced by the CAP
itself contaminate the response in the inner region.

The plateau response also remains stable when the uniform broadening is removed. For the three plateau CAPs, the response converges smoothly as $\eta$ decreases to zero (Table~S6 of the Supporting Information). 
The plateau stability is therefore independent of the uniform broadening.

Next, we test the effect of spatial resolution by refining the radial and angular grids separately (Table~S7 of the Supporting Information). 
We find that the three grids,
\[
384\times150,\qquad
512\times150,\qquad
384\times200,
\]
yield identical sampled stability intervals and plateau
projection values, indicating that both the plateau
location and the plateau projection are insensitive to
these grid refinements.

We then vary the box radius $R_{\max}$ and the CAP onset
$R_{\mathrm{cut}}$ separately to examine their effects
(Tables~S8 and
S9 of the Supporting
Information). Both parameters change the absorbing-layer
thickness,
\[
R_{\max}-R_{\mathrm{cut}},
\]
thereby affecting the location and width of the stability
interval. Nevertheless, the plateau projection values
remain unchanged.

Scans at scattering energies of 5, 50, and $500~\eV$ also show that the stability interval shifts toward stronger CAPs and spans a wider range of strengths as the scattering energy increases (Table~S10 of the Supporting Information). 

Finally, as a closed-channel control, we test the plus branch at the same perturbation frequency. Its effective one-electron energy is $\epsilon_1^0-\operatorname{Re}z$, below the vacuum level.
We scan $\eta_{\mathrm{CAP}}$ over a broad range of
values and find that the CAP-induced change in the
projection
\[
\mathcal P_1^+
=
\langle V^{(1)}\psi_1|\Delta\psi_1^+\rangle
\]
remains below $0.1~\mathrm{meV}$ relative to the
CAP-free result (Table~S11 of the Supporting Information).
This test confirms that the CAP sensitivity arises
exclusively from the open scattering channel of the
minus branch.

These tests establish a stable CAP approximation to the outgoing response for this channel: the inner response and the source projection agree across a finite plateau and remain stable under variations of the grid resolution, box radius, and CAP onset, as well as upon removal of the uniform broadening.

\subsection{CAP-Converged Real-Axis Residue Contribution}
\label{sec:cap-converged-rn}

Section~\ref{sec:open-boundary-sternheimer} demonstrated
that the CAP restores the outgoing scattering boundary
condition for the minus Sternheimer equation. For each
fixed scattering energy $E_{\mathrm{scatt}}$, there exists
a range of CAP strengths over which the response is stable.
However, the complete residue $R_n^c$ contains multiple
contributions associated with different intermediate
states $p$. Each residue contribution is evaluated at a
different energy transfer,
$|\epsilon_p^0-\Omega|$, and requires solving the minus-branch Sternheimer equations
for all occupied orbitals. Therefore, when evaluating
$R_n^c$, we need to examine whether the stability intervals
of the individual residue channels overlap, allowing the
entire calculation to use a common CAP strength.

The target is the N$_2$ $1\sigma_g$ orbital, as in
Section~\ref{sec:open-boundary-sternheimer}.
The QP energy used to center this numerical test and the fixed
Hedin shift are
\begin{equation}
E_1^{\mathrm{QP}}=-410.20~\eV,
\qquad
\Delta H_1=-26.99~\eV.
\label{eq:n2-state1-rn-frequency-window}
\end{equation}
We sample the physical trial energy $E$ at 25 points over
$E_1^{\mathrm{QP}}\pm3~\eV$.
The self-energy argument is $\Omega=E-\Delta H_1$.
All calculations use the molecular-midpoint-centered cubic CAP,
a $384\times150$ grid, $R_{\max}=50~\mathrm{bohr}$,
$R_{\mathrm{cut}}=10~\mathrm{bohr}$, and $\eta=10^{-7}~\Ha$.
We compare the CAP-free result with
$\eta_{\mathrm{CAP}}=10$, 100, and $1000~\Ha$.

For the channel analysis, we write each signed term in
Eq.~\eqref{eq:cd-residue} as
\begin{equation}
\begin{aligned}
R_{1p}^c(\Omega)
&=f_p(\Omega)
W_{1p}^c(|\epsilon_p^0-\Omega|+i\eta),\\
R_1^c(\Omega)&=\sum_p R_{1p}^c(\Omega).
\end{aligned}
\label{eq:n2-residue-channel-contribution}
\end{equation}

\begin{figure}[htbp]
\centering
\includegraphics[width=0.99\linewidth]{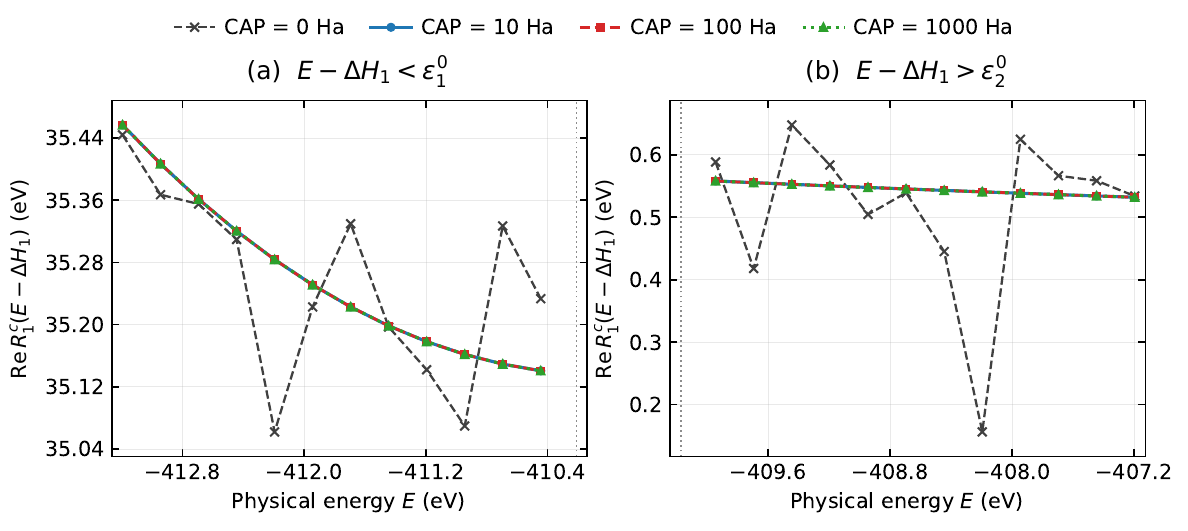}
\caption{CAP dependence of $\operatorname{Re}R_1^c(E-\Delta H_1)$
for the N$_2$ $1\sigma_g$ orbital over $E_1^{\mathrm{QP}}\pm3~\eV$.
Each panel contains 12 sampled energies, with $\Omega<\epsilon_1^0$
in the left panel and $\Omega>\epsilon_2^0$ in the right panel.
Table~\ref{tab:n2-state1-rn-channel-resolved} gives the result at the
central QP point, where $\epsilon_1^0<\Omega<\epsilon_2^0$.
}
\label{fig:n2-state1-rn-cap-frequency-split}
\end{figure}

The $1\sigma_g$ and $1\sigma_u$ orbitals of N$_2$ have KS energies
$\epsilon_1^0=-383.22~\eV$ and $\epsilon_2^0=-383.18~\eV$,
respectively, with a splitting of about $36~\mathrm{meV}$.
The contour factor $f_p$ selects channels $p=1$--7 below both KS energies,
$p=2$--7 between them, and $p=3$--7 above both.
Of the two energy ranges shown in Fig.~\ref{fig:n2-state1-rn-cap-frequency-split},
only the lower one includes the two large residue contributions
$R_{11}^c$ and $R_{12}^c$, which explains the different vertical scales.

The three finite-CAP curves agree throughout the sampled window,
with a maximum pointwise spread of less than $0.1~\mathrm{meV}$.
The CAP-free result instead oscillates irregularly and differs
from the $100~\Ha$ result by up to about $0.38~\eV$.

Table~\ref{tab:n2-state1-rn-channel-resolved} resolves the QP-point
result into the six selected channels.
The $R_{12}^c$ term
dominates the total residue and is insensitive to the CAP.
This channel probes $W_0^c$ at an energy transfer of only about
$21~\mathrm{meV}$, too small to excite any occupied electron above
the vacuum level.
The remaining channels sample much higher frequencies, so their
screening calculations involve open scattering channels and,
without a CAP, are sensitive to finite-box reflection. In the
CAP-free calculation, these channels introduce an error of $0.31~\mathrm{eV}$.

\begin{table}[htbp]
\centering
\small
\setlength{\tabcolsep}{4.2pt}
\caption{Channel-resolved real parts of the N$_2$ $1\sigma_g$
residue at $E=E_1^{\mathrm{QP}}$.
Entries are in eV and CAP strengths are in Ha.
}
\label{tab:n2-state1-rn-channel-resolved}
\begin{tabular}{lrrrr}
\toprule
Contribution & $\eta_{CAP}$${}=0$ & $\eta_{CAP}$${}=10$ & $\eta_{CAP}$${}=100$ & $\eta_{CAP}$${}=1000$\\
\midrule
$R_{12}^c$ & $17.3761$ & $17.3761$ & $17.3761$ & $17.3761$\\
$R_{13}^c$ & $ 0.0836$ & $ 0.1663$ & $ 0.1663$ & $ 0.1663$\\
$R_{14}^c$ & $ 0.1300$ & $ 0.1578$ & $ 0.1578$ & $ 0.1578$\\
$R_{15}^c$ & $ 0.0822$ & $ 0.0784$ & $ 0.0784$ & $ 0.0784$\\
$R_{16}^c$ & $ 0.0822$ & $ 0.0784$ & $ 0.0784$ & $ 0.0784$\\
$R_{17}^c$ & $-0.1276$ & $ 0.0798$ & $ 0.0798$ & $ 0.0798$\\
\midrule
$\displaystyle\sum_{p=3}^{7}R_{1p}^c$
& $0.2504$ & $0.5607$ & $0.5607$ & $0.5607$\\
$R_1^c$ & $17.6265$ & $17.9368$ & $17.9368$ & $17.9368$\\
\bottomrule
\end{tabular}
\end{table}

More importantly, the CAP stability intervals of these
channels overlap. This is because
$\Omega$ lies far below the outer-shell orbital
energies, so the energy transfers associated with these
channels are closely clustered. This is not accidental,
but reflects the characteristic energy-level structure
of isolated molecules: compared with the much lower
energies of deep-core states, the outer-shell levels
are concentrated within a relatively narrow energy
range. Consequently, it is not necessary to use
different CAP strengths for different residue channels
in practical calculations; a single common CAP strength
can be used for the entire $R_n^c$ evaluation.

\subsection{Systematic Convergence of the Imaginary-Axis Contribution}
\label{sec:imaginary-axis-convergence}

In this subsection, we examine the high-precision evaluation of $I_n^c$.
We show that the numerical error can be systematically reduced by increasing
the number of random vectors $N_s$ and the maximum magnetic quantum number
$m_{\max}$, and that the deterministic AO subspace substantially reduces
the number of random vectors required to reach a given precision.

We first examine $I_1^c(E-\Delta H_1)$ for the N$_2$ $1\sigma_g$
orbital at the same 12 energy points on either side of the QP solution
as in Fig.~\ref{fig:n2-state1-rn-cap-frequency-split}.
The Hedin shift is fixed at the value in
Eq.~\eqref{eq:n2-state1-rn-frequency-window}.
These tests use a $192\times100$ grid with $|m|\leq6$ and no CAP.
The deterministic subspace is spanned by all 525 KS orbitals from the
NAO+a$5$Z calculation, represented on the real-space grid.
Here $N_s$ denotes the number of random
vectors per magnetic channel.

\begin{figure}[htbp]
\centering
\includegraphics[width=0.99\linewidth]{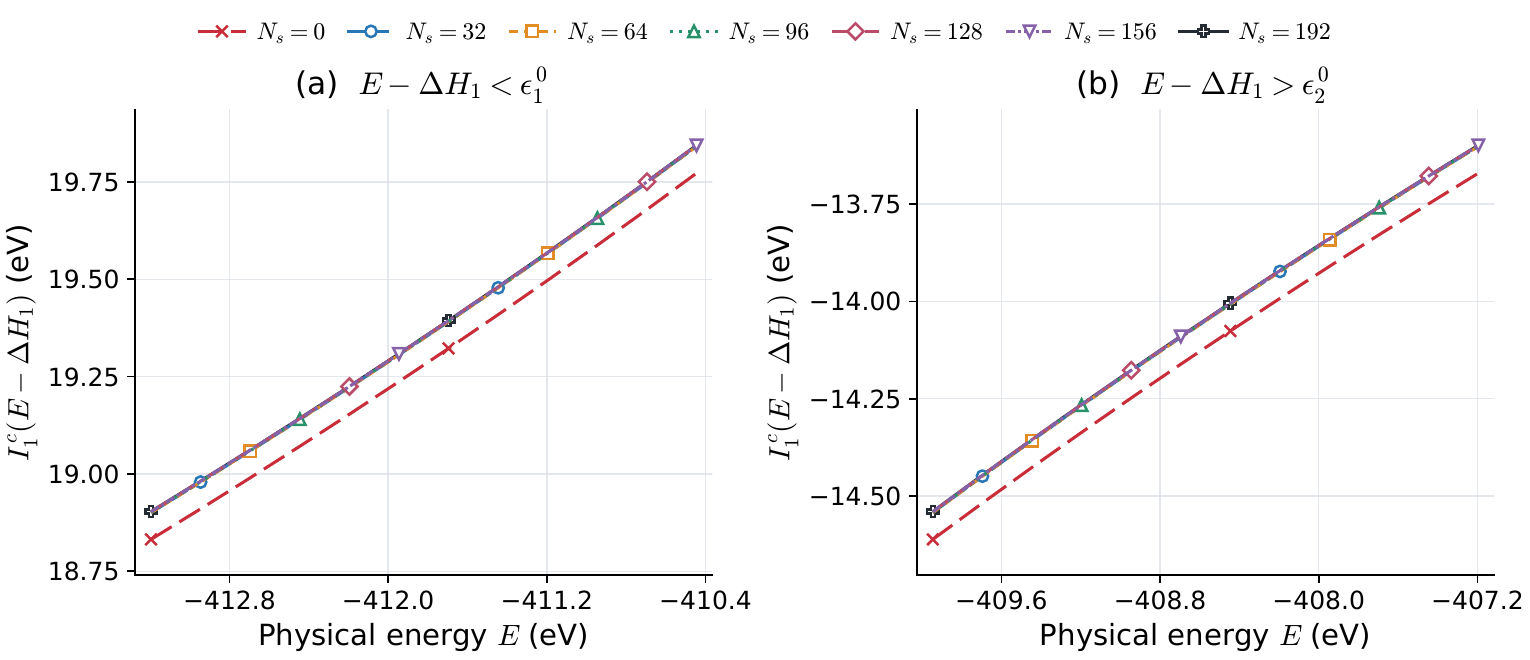}
\caption{Convergence of $I_1^c(E-\Delta H_1)$ with the number of random vectors for the
N$_2$ $1\sigma_g$ orbital. The two panels use the same energy points
as the corresponding panels of
Fig.~\ref{fig:n2-state1-rn-cap-frequency-split}:
(a) $E-\Delta H_1<\epsilon_1^0$ and
(b) $E-\Delta H_1>\epsilon_2^0$.
The $N_s=0$ curves contain only the trace over the full finite AO subspace.
}
\label{fig:n2-state1-in-convergence}
\end{figure}

Figure~\ref{fig:n2-state1-in-convergence} shows that the full AO
subspace already captures most of the trace: the $N_s=0$ results
differ from the $N_s=192$ results by about $72~\mathrm{meV}$
throughout the sampled window.
With the stochastic complement included, the curves nearly
coincide. At every sampled energy, the spread from $N_s=32$ to 192
is at most about $3~\mathrm{meV}$.
Thus, the remaining contribution outside the finite AO subspace
can be recovered with modest stochastic sampling.

To examine how the deterministic subspace accelerates stochastic convergence,
we take the sampled point
$E=E_1^{\mathrm{QP}}-0.25~\eV\simeq-410.45~\eV$ as an example.
We compare three choices: the full AO subspace (525 KS orbitals,
including 7 occupied and 518 unoccupied orbitals), the occupied
AO subspace (7 orbitals), and an empty deterministic subspace
(a purely stochastic trace).
Table~\ref{tab:n2-state1-in-convergence} lists the resulting
$N_s$ sequences, their estimated standard errors, and the
deterministic-only values at $N_s=0$.

\begin{table}[htbp]
\caption{Convergence of $I_1^c$ and its sampling SE with $N_s$ for the
N$_2$ $1\sigma_g$ orbital at $E=-410.45~\eV$.}
\label{tab:n2-state1-in-convergence}
\centering
\small
\setlength{\tabcolsep}{5pt}
\begin{tabular}{rrrrrrr}
\toprule
& \multicolumn{2}{c}{Full AO + random}
& \multicolumn{2}{c}{Occupied AO + random}
& \multicolumn{2}{c}{Pure random}\\
\cmidrule(lr){2-3}\cmidrule(lr){4-5}\cmidrule(lr){6-7}
$N_s$ & $I_1^c$ (eV) & SE (meV)
& $I_1^c$ (eV) & SE (meV) & $I_1^c$ (eV) & SE (meV)\\
\midrule
0 & $19.7725$ & --- & $17.3037$ & --- & --- & ---\\
32 & $19.8413$ & $2.68$ & $19.8369$ & $291.35$ & $19.2961$ & $3383.00$\\
64 & $19.8411$ & $1.80$ & $19.8259$ & $183.28$ & $20.1151$ & $2395.80$\\
96 & $19.8421$ & $1.43$ & $19.7656$ & $151.35$ & $20.5001$ & $2050.36$\\
128 & $19.8437$ & $1.25$ & $19.8821$ & $128.47$ & $21.4351$ & $1820.77$\\
160 & $19.8437$ & $1.13$ & $19.8950$ & $117.20$ & $21.5583$ & $1615.67$\\
192 & $19.8441$ & $1.04$ & $19.9208$ & $101.46$ & $21.1284$ & $1391.29$\\
256 & $19.8440$ & $0.91$ & $19.8964$ & $84.78$ & $20.4087$ & $1142.08$\\
512 & $19.8441$ & $0.65$ & $19.8692$ & $58.71$ & $20.9654$ & $837.69$\\
768 & $19.8437$ & $0.53$ & $19.8516$ & $46.54$ & $20.7851$ & $671.40$\\
1024 & $19.8441$ & $0.46$ & $19.8522$ & $40.80$ & $20.3120$ & $572.30$\\
1536 & $19.8439$ & $0.38$ & $19.8370$ & $33.88$ & $20.3198$ & $473.50$\\
2048 & $19.8441$ & $0.33$ & $19.8454$ & $29.36$ & $20.3874$ & $408.01$\\
\bottomrule
\end{tabular}
\end{table}

The full-AO results remain stable as $N_s$ is increased to 2048;
the change from $N_s=192$ to 2048 is below $0.1~\mathrm{meV}$.
The occupied-only deterministic subspace and the purely stochastic
estimator show substantially larger fluctuations.
At $N_s=2048$, their estimated standard errors are approximately
$0.33$, $29$, and $408~\mathrm{meV}$ for the full-AO,
occupied-only, and purely stochastic estimators, respectively.
These results demonstrate that the full AO subspace
greatly reduces the variance of the remaining stochastic trace.

We next examine convergence with respect to the magnetic-channel
cutoff at the same representative energy, 
$E=E_1^{\mathrm{QP}}-0.25~\eV$.
We test $m_{\max}=3$, 6, 9, and 12 with the full AO subspace. The resulting convergence of $I_1^c$ with respect to $m_{\max}$ is shown in
Table~\ref{tab:n2-state1-in-mmax-convergence}.

\begin{table}[htbp]
\caption{
Convergence of $I_1^c$ with the magnetic-channel cutoff for the N$_2$
$1\sigma_g$ orbital at $E=-410.45~\eV$. All magnetic channels use
$N_s=192$ random vectors. The last column gives
$I_1^c(m_{\max})-I_1^c(12)$.
}
\label{tab:n2-state1-in-mmax-convergence}
\centering
\small
\setlength{\tabcolsep}{8pt}
\begin{tabular}{rrr}
\toprule
$m_{\max}$ & $I_1^c$ (eV) & Difference (meV)\\
\midrule
3 & $19.8272$ & $-19.8$\\
6 & $19.8441$ & $-2.9$\\
9 & $19.8464$ & $-0.6$\\
12 & $19.8470$ & $0.0$\\
\bottomrule
\end{tabular}
\end{table}

Increasing $m_{\max}$ from 9 to 12 changes $I_1^c$ by less than
$1~\mathrm{meV}$.
Table~\ref{tab:n2-state1-in-channel-decomposition} further
resolves $I_1^c$ and its sampling standard error into
contributions from the individual magnetic channels.
The low-$|m|$ channels account for most of both the
integral and its sampling uncertainty. In practical
calculations, more random vectors can therefore be
allocated to the low-$|m|$ channels and fewer to the
higher-$|m|$ channels.

\begin{table}[htbp]
\caption{Contributions to $I_1^c$ by magnetic channel for the N$_2$ $1\sigma_g$
orbital at $m_{\max}=12$. Each row with $|m|>0$ includes both signs of $m$.}
\label{tab:n2-state1-in-channel-decomposition}
\centering
\small
\setlength{\tabcolsep}{5pt}
\begin{tabular}{rrrrr}
\toprule
$|m|$ & \shortstack{Deterministic AO\\(eV)}
& \shortstack{Stochastic\\(eV)}
& \shortstack{Total\\(eV)} & SE (meV)\\
\midrule
0 & $18.5380$ & $0.0091$ & $18.5471$ & $0.2$\\
1 & $1.1060$ & $0.0176$ & $1.1235$ & $0.4$\\
2 & $0.1114$ & $0.0157$ & $0.1272$ & $0.4$\\
3 & $0.0158$ & $0.0137$ & $0.0295$ & $0.4$\\
4 & $0.0013$ & $0.0091$ & $0.0104$ & $0.2$\\
5 & $0.0000$ & $0.0044$ & $0.0044$ & $<0.1$\\
6 & $0.0000$ & $0.0021$ & $0.0021$ & $<0.1$\\
7 & $0.0000$ & $0.0012$ & $0.0012$ & $<0.1$\\
8 & $0.0000$ & $0.0007$ & $0.0007$ & $<0.1$\\
9 & $0.0000$ & $0.0004$ & $0.0004$ & $<0.1$\\
10 & $0.0000$ & $0.0003$ & $0.0003$ & $<0.1$\\
11 & $0.0000$ & $0.0002$ & $0.0002$ & $<0.1$\\
12 & $0.0000$ & $0.0001$ & $0.0001$ & $<0.1$\\
\midrule
Total & $19.7725$ & $0.0745$ & $19.8470$ & $1.1$\\
\bottomrule
\end{tabular}
\end{table}

The stochastic sampling and the magnetic-channel cutoff therefore
provide separate controls on the trace evaluation.
\subsection{Convergence of Quasiparticle Energies}
\label{sec:complete-self-energy-qp-solutions}

We now examine the convergence of the QP energies obtained from Eq.~\eqref{eq:hedin-qp}. For the diatomic molecules containing elements from the
first three periods studied in
Section~\ref{sec:complete-molecular-qp-spectra}, we adopt
a common set of numerical settings aimed at controlling
the different sources of numerical error at the
$10~\mathrm{meV}$ level.

For $I_n^c$, we use a $192\times100$ grid with
$R_{\max}=30$ bohr. These grid parameters were shown in our previous
work to yield accurate solutions of the imaginary-frequency
Sternheimer equations for diatomic molecules containing
elements from the first three periods.\cite{peng2025rpa}
We set $m_{\max}=9$
and test the magnetic-channel cutoff separately by comparing
the QP energies at $m_{\max}=6$, 9, and 12 in
Table~\ref{tab:representative-cap-qp}.
All ordinary deterministic AO and stochastic terms use a segmented
48-point quadrature (SG48).
The selected near-pole deterministic AO contributions use a
500-point Gauss--Legendre quadrature.\cite{golub1969quadrature,gautschi2004orthogonal} Convergence tests for both quadrature schemes are presented
in Section~S3
of the Supporting Information.
The finite AO subspace leaves a larger complementary-space
contribution for third-period $1s$ targets, motivating more
extensive stochastic sampling than for the lighter core states.
We use $N_s=768$ for $|m|=0$--3 and 192 for $|m|=4$--9
for these targets; the corresponding allocations for other
states are 192 and 64. Based on the relation in
Eq.~\eqref{eq:hedin-fixed-solution}, we use the sampling
standard error (SE) of $I_n^c$ at the Hedin-shift calibration
point to estimate the stochastic uncertainty in the QP energy.

For $R_n^c$, we use a $512\times150$ grid with
$R_{\max}=75$ bohr, a cubic CAP starting at
$R_{\mathrm{cut}}=10$ bohr, and $\eta=10^{-7}~\Ha$.
To test their effect on the QP energies, we vary the
residue grid to $384\times150$, $R_{\max}$ to 50 or
100 bohr, and $R_{\mathrm{cut}}$ to 20 bohr, one at a
time, as reported in Table~\ref{tab:representative-cap-qp}.
CAP strengths are selected using the procedure in
Section~\ref{sec:computational-protocol}. The residue test in
Section~\ref{sec:cap-converged-rn} gives a CAP-dependent
spread below $0.1~\mathrm{meV}$ within its validated plateau,
which is negligible relative to the $10~\mathrm{meV}$ target.

We test these settings for ten representative states in three molecules.
The N$_2$ targets are $1\sigma_g$, $2\sigma_g$, and $1\pi_u$.
For MgO we examine $1\sigma$, $3\sigma$, and $1\pi$, and for Cl$_2$
we examine $1\sigma_g$, $2\sigma_g$, $5\sigma_g$, and the $5\sigma_u$ LUMO.
These targets span core, valence, and electron-addition states.

Table~\ref{tab:representative-cap-qp} reports the KS eigenvalues,
reference QP energies, and changes in the converged QP
energies under these parameter variations. It also lists
the total $I_n^c$ SE at $\Omega_{\mathrm{cal}}$ for the
reference settings.

\begin{table}[htbp]
\caption{QP convergence for ten representative states in three molecules.
The
parameter-test entries give QP differences in meV.
Each $\pi$ column represents one component of a degenerate pair.
A zero CAP entry denotes a state for which the CAP scan supports use of the
CAP-free result. Superscript L marks the LUMO.
Only SEs for the reference settings are listed. They quantify the
total $I_n^c$ sampling uncertainty at the Hedin-shift calibration
point $\Omega_{\mathrm{cal}}=\epsilon_n^0+0.05~\eV$, in meV.
}
\label{tab:representative-cap-qp}
\centering
\small
\setlength{\tabcolsep}{3pt}
\renewcommand{\arraystretch}{1.08}
\newsavebox{\RepresentativeQPTableBox}
\sbox{\RepresentativeQPTableBox}{%
\begin{tabular}{@{}l*{10}{r}@{}}
\toprule
& \multicolumn{3}{c}{N$_2$} & \multicolumn{3}{c}{MgO}
& \multicolumn{4}{c}{Cl$_2$}\\
\cmidrule(lr){2-4}\cmidrule(lr){5-7}\cmidrule(l){8-11}
Setting & $1\sigma_g$ & $2\sigma_g$ & $1\pi_u$
& $1\sigma$ & $3\sigma$ & $1\pi$
& $1\sigma_g$ & $2\sigma_g$ & $5\sigma_g$ & $5\sigma_u^{\mathrm L}$\\
\midrule
KS eigenvalue (eV) & $-383.2209$ & $-28.2470$ & $-11.6382$ & $-1257.9425$ & $-80.4162$ & $-47.5212$ & $-2740.5936$ & $-251.0944$ & $-12.0008$ & $-4.2319$\\
Reference QP (eV) & $-410.2003$ & $-35.5862$ & $-17.3678$ & $-1309.5619$ & $-96.3604$ & $-59.2697$ & $-2820.7044$ & $-276.3862$ & $-16.4310$ & $-0.8691$\\
CAP (Ha) & $1000$ & $0.3$ & $0$ & $2000$ & $2$ & $1$ & $2000$ & $2$ & $0$ & $0$\\
Sampling SE (meV) & $1.2$ & $1.6$ & $1.4$ & $8.8$ & $2.9$ & $3.7$ & $5.4$ & $2.9$ & $1.7$ & $1.6$\\
$m_{\max}=6$ & $+2.4$ & $+6.6$ & $+9.0$ & $+2.7$ & $+10.5$ & $+13.6$ & $+3.3$ & $+10.9$ & $+6.5$ & $+6.2$\\
$m_{\max}=12$ & $-0.6$ & $-1.8$ & $-2.3$ & $-0.7$ & $-2.8$ & $-3.4$ & $-0.8$ & $-2.9$ & $-1.7$ & $-1.7$\\
$R_{\max}=50$ bohr & $-0.1$ & $+0.2$ & $0.0$ & $+0.1$ & $0.0$ & $0.0$ & $+0.2$ & $+0.1$ & $+0.1$ & $0.0$\\
$R_{\max}=100$ bohr & $+0.1$ & $-0.2$ & $0.0$ & $+0.1$ & $0.0$ & $0.0$ & $+0.2$ & $+0.1$ & $+0.1$ & $0.0$\\
$R_n^c$ grid: $384\times150$ & $+0.1$ & $0.0$ & $0.0$ & $+0.1$ & $0.0$ & $0.0$ & $+0.2$ & $+0.1$ & $+0.1$ & $0.0$\\
$R_{\mathrm{cut}}=20$ bohr & $+0.2$ & $+0.1$ & $0.0$& $+0.1$ & $0.0$ & $0.0$ &  $+0.2$& $+0.1$ & $+0.1$ & $0.0$\\
\bottomrule
\end{tabular}%
}
\ifdim\wd\RepresentativeQPTableBox>\linewidth
\resizebox{\linewidth}{!}{\usebox{\RepresentativeQPTableBox}}
\else
\usebox{\RepresentativeQPTableBox}
\fi
\end{table}

As shown in Table~\ref{tab:representative-cap-qp}, all ten
QP energies obtained with $m_{\max}=9$ agree with the
$m_{\max}=12$ results to within $10~\mathrm{meV}$.
At $m_{\max}=6$, the deviations exceed $10~\mathrm{meV}$ for MgO
$3\sigma$ and $1\pi$ and for Cl$_2$ $2\sigma_g$.
All ten calibration sampling SEs satisfy
$\mathrm{SE}<10~\mathrm{meV}$. Compared with the
more weakly bound states, the third-period $1s$ states
have larger SEs despite the larger numbers of random vectors.

By comparison, the QP energies are much less sensitive to
the real-axis spatial parameters. Changing $R_{\max}$ from
75 to 50 or 100 bohr, or reducing the grid from
$512\times150$ to $384\times150$, changes the QP energies of all ten states by at most
$0.2~\mathrm{meV}$ at the precision shown in the table. These results indicate that QP energies obtained
from the CAP-plateau response remain stable over the tested
parameter ranges.

Considering the numerical errors associated with both
$R_n^c$ and $I_n^c$, together with the additional
uncertainty arising from the Hedin-shift calibration
point discussed in Section~S6 of the Supporting Information,
the numerical precision of the QP energies is controlled
at the $10~\mathrm{meV}$ level. The only exception is
the $1s$ states of third-period elements, for which
the uncertainty may reach approximately $20~\mathrm{meV}$.

\subsection{CAP-Sternheimer Reference Energies and AO Basis-Set Errors
in Diatomic Molecules}
\label{sec:complete-molecular-qp-spectra}
\begin{figure}[htbp]
\centering
\includegraphics[width=0.99\linewidth]{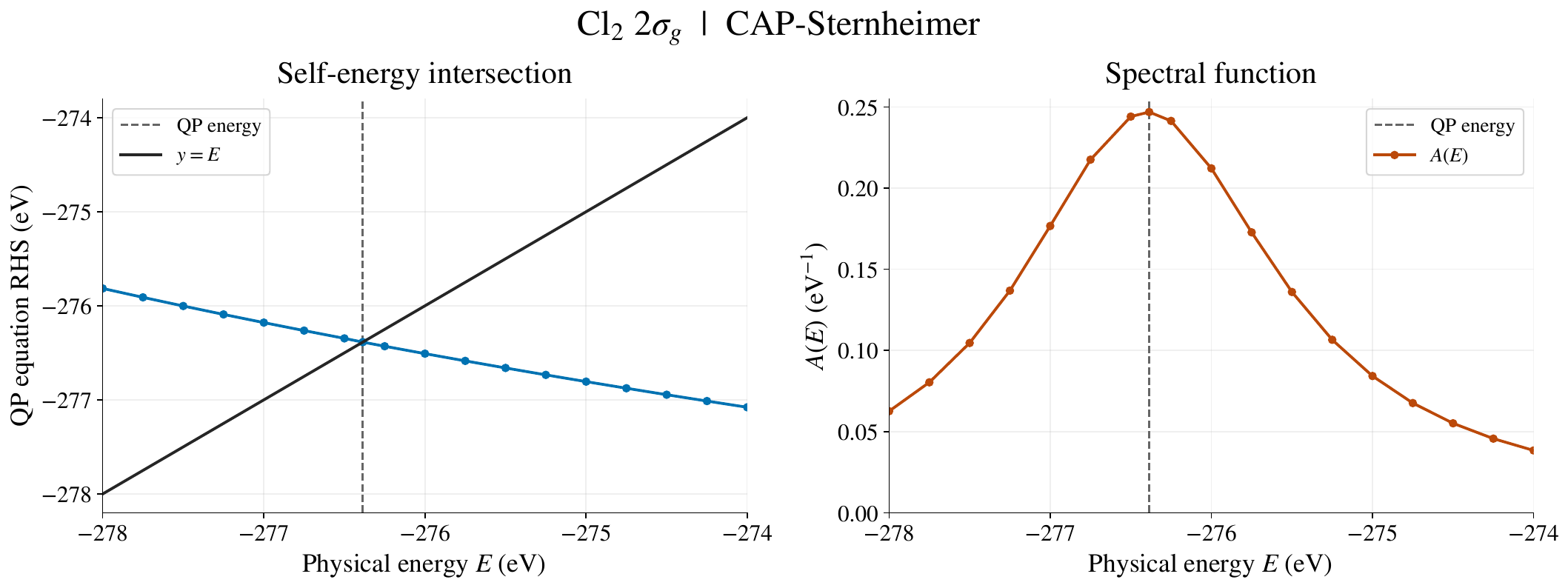}
\caption{CAP-Sternheimer self-energy intersection (left) and
spectral function (right) for Cl$_2$ $2\sigma_g$, calculated with
$G_{\Delta H}W_0@\mathrm{PBE}$ and the numerical settings of
Section~\ref{sec:complete-self-energy-qp-solutions}.
Dashed lines mark the QP energy
$-276.39~\mathrm{eV}$.
}
\label{fig:cl2-2sigmag-cap-selfenergy-spectrum}
\end{figure}

In this section, we first use Cl$_2$ to demonstrate that
CAP-Sternheimer-$GW$ can reliably determine QP energies
for electronic states that cannot be properly described
with finite AO basis sets. Taking the $2\sigma_g$ state
as an example, Figs.~S2
and S4 show that AO-based CD-$GW$
fails to provide a stable and reliable QP energy, even
with the largest NAO+a$X$Z basis sets.
In contrast, Fig.~\ref{fig:cl2-2sigmag-cap-selfenergy-spectrum}
presents the results for the same state obtained using
the CAP-Sternheimer approach.

The CAP-Sternheimer self-energy is smooth and exhibits a
well-defined intersection with $y=E$. The spectral function
calculated from Eq.~(S1)
shows a single broad peak near this intersection energy.
In contrast to the QZ and 5Z AO spectra in
Fig.~S4, the competing
multiple-peak structures are absent. Thus, for an
electronic state that exhibits multiple roots and failed
QP iterations with finite AO basis sets, the
CAP-Sternheimer approach provides a clear and
well-defined QP solution.

We next turn to the seven diatomic molecules examined with AO basis sets in
Section~\ref{sec:ao-pathologies}, using the CAP-Sternheimer
formulation to provide real-space reference QP energies. The results are listed in the last row of each panel of
Table~S2.
In Section~\ref{sec:ao-pathologies}, we used the criterion in
Eq.~\eqref{eq:continuum-exposure} to explain the irregular
convergence behavior of QP energies with respect to AO basis set.
 Here, we directly use the CAP-Sternheimer-$GW$ QP energies as references
to assess the accuracy of the AO basis sets for three classes of states
in each molecule: the $1\sigma$ orbital, the $2\sigma$ orbital  which is a core or inner-valence state depending on the molecule , and a frontier orbital (HOMO or LUMO). 
Table~\ref{tab:diatomic-core-2sigma-frontier-qp} summarizes the results.

\begin{table}[htbp]
\centering
\small
\caption{Quasiparticle energies (eV) of selected molecular orbitals in
seven diatomic molecules. Each block gives the CAP-Sternheimer reference
energies followed by the signed deviations
$E_{\mathrm{QP}}^{\mathrm{AO}}-E_{\mathrm{QP}}^{\mathrm{CAP}}$ for the
largest basis in each series. For homonuclear molecules, panels (a) and
(b) report the gerade orbitals. In panel (c), H and L denote the HOMO and
LUMO, respectively.
NC denotes an unconverged AO quasiparticle iteration.}
\label{tab:diatomic-core-2sigma-frontier-qp}
\setlength{\tabcolsep}{4pt}
\begin{tabular}{@{}lrrrrrrr@{}}
\toprule
Method or basis set & HF & N$_2$ & CO & F$_2$ & Cl$_2$ & P$_2$ & MgO \\
\midrule
\multicolumn{8}{@{}l}{\textit{(a) } $1\sigma$ or $1\sigma_g$}\\
\addlinespace[2pt]
CAP-Sternheimer & $-693.59$ & $-410.20$ & $-542.66$ & $-696.44$ & $-2820.70$ & $-2144.65$ & $-1309.56$ \\
NAO-VCC-5Z & $+0.84$ & $+0.40$ & $+0.47$ & $+0.34$ & $+0.91$ & $+1.06$ & $+1.27$ \\
cc-pV5Z & $+1.06$ & $+1.03$ & $+1.67$ & $+1.13$ & $-1.11$ & $-0.09$ & $-8.72$ \\
NAO+a$5$Z & $+0.05$ & $+0.08$ & $-0.06$ & $+0.11$ & $-2.68$ & $+2.17$ & $+0.75$ \\
\midrule
\multicolumn{8}{@{}l}{\textit{(b)} $2\sigma$ or $2\sigma_g$}\\
\addlinespace[2pt]
CAP-Sternheimer & $-38.66$ & $-35.59$ & $-296.45$ & $-41.57$ & $-276.39$ & $-193.15$ & $-533.99$ \\
NAO-VCC-5Z & $-0.80$ & $+0.57$ & $+0.33$ & $+0.05$ & NC & $+0.82$ & $-0.20$ \\
cc-pV5Z & $+0.20$ & $+0.90$ & $+1.01$ & $+0.24$ & NC & NC & $+1.11$ \\
NAO+a$5$Z & $+0.01$ & $+2.32$ & $+0.04$ & $-0.11$ & NC & NC & $+0.11$ \\
\midrule
\multicolumn{8}{@{}l}{\textit{(c) Selected frontier orbital}}\\
Orbital & $1\pi^{\mathrm{H}}$ & $1\pi_g^{\mathrm{L}}$ & $5\sigma^{\mathrm{H}}$ & $3\sigma_u^{\mathrm{L}}$ & $2\pi_g^{\mathrm{H}}$ & $2\pi_g^{\mathrm{L}}$ & $2\pi^{\mathrm{H}}$ \\
\addlinespace[2pt]
CAP-Sternheimer & $-16.56$ & $+2.59$ & $-14.39$ & $-0.34$ & $-12.12$ & $-0.63$ & $-8.61$ \\
NAO-VCC-5Z & $+0.11$ & $+0.24$ & $+0.08$ & $+0.24$ & $+0.22$ & $+0.25$ & $+0.14$ \\
cc-pV5Z & $+0.12$ & $+0.26$ & $+0.11$ & $+0.30$ & $+0.28$ & $+0.25$ & $+0.18$ \\
NAO+a$5$Z & $+0.11$ & $+0.07$ & $+0.06$ & $+0.12$ & $+0.14$ & $+0.09$ & $+0.10$ \\
\bottomrule
\end{tabular}
\end{table}

We first examine the $1\sigma$ states. For the four
molecules containing only first- and second-period
elements, the NAO+a$5$Z basis significantly
improves the QP accuracy compared with the other two
basis sets, which primarily describe valence
correlation. This demonstrates the importance of an
adequate description of core-electron correlation.

The $1\sigma$ states of third-period elements, however,
exhibit a markedly different behavior. The QP errors
obtained with NAO+a$5$Z increase dramatically
to the electronvolt scale and can even exceed those
obtained with the two basis sets designed primarily
for valence correlation. This anomalous behavior is
consistent with the pseudopole mechanism discussed in
Section~\ref{sec:ao-pathologies}: a basis-dependent
pole near the QP solution can severely distort the
real-axis self-energy, with an effect that may
overwhelm the improvements gained from increased
basis completeness.
In addition, cc-pV5Z exhibits particularly irregular
performance. It gives a QP energy in close agreement
with the reference for P$_2$, but produces an error
approaching $10~\mathrm{eV}$ for MgO.

For the $2\sigma$ states, the AO basis sets exhibit
almost no systematic behavior. In particular, for
the three molecules containing third-period elements,
the QP equations even fail to converge in several
cases. The resulting QP errors range from the
$0.1~\mathrm{eV}$ scale to the electronvolt scale.

In contrast, the AO basis sets perform much more
reliably for frontier orbitals. The QP errors remain
consistently at the 0.1--$0.3~\mathrm{eV}$
level, and the three basis-set families provide
relatively consistent descriptions. Among them,
NAO+a$5$Z provides the most reliable QP
energies.

\begin{figure}[htbp]
\centering
\includegraphics[width=0.98\linewidth]{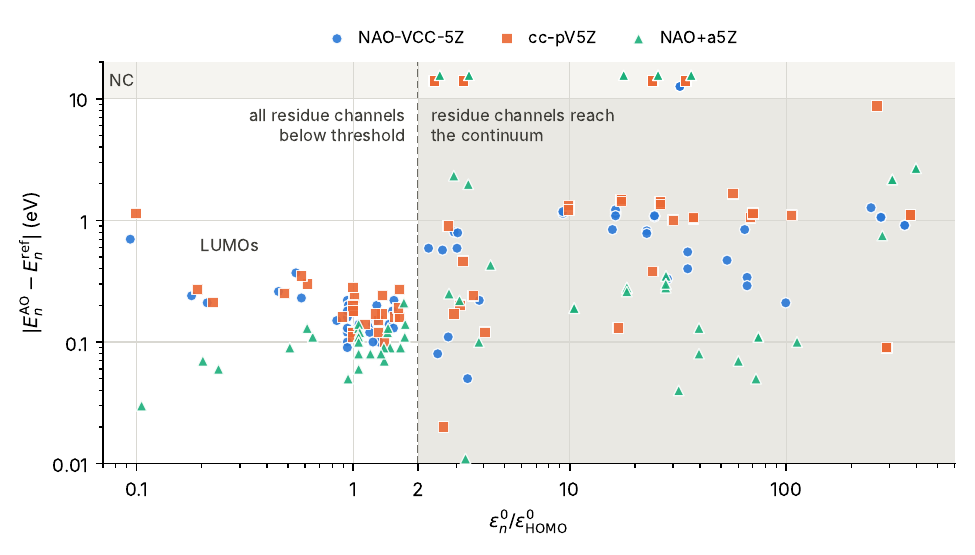}
\caption{Absolute deviations of the $G_{\Delta H}W_0@\mathrm{PBE}$ QP
energies obtained with the three quintuple-zeta basis sets from the
CAP-Sternheimer references, plotted against
$\epsilon_n^0/\epsilon_{\mathrm{HOMO}}^0$ for all states in
Table~S2. $\epsilon^0$ values are the PBE eigenvalues obtained with NAO+a$5$Z (first row of each panel of Table~S2), used for all three basis families.  States to the right
of the dashed line satisfy Eq.~\eqref{eq:continuum-exposure}, so
that at least one residue channel probes the scattering continuum.
Points with $\epsilon_n^0/\epsilon_{\mathrm{HOMO}}^0<1$ are LUMOs.
Symbols in the top band (NC) denote QP iterations that did not
converge. The three basis families are slightly offset horizontally
for clarity.}
\label{fig:ao-error-exposure}
\end{figure}

We now extend the comparison to all 63 QP energies of the seven
molecules listed in Table~S2.
Figure~\ref{fig:ao-error-exposure} shows the absolute deviations
of the QP energies obtained with the three quintuple-zeta AO basis
sets from the CAP-Sternheimer references. The horizontal axis gives
the ratio $\epsilon_n^0/\epsilon_{\mathrm{HOMO}}^0$ of the KS
eigenvalue of each state to the HOMO eigenvalue of the same molecule.
The states fall into three ranges. Points with
$\epsilon_n^0/\epsilon_{\mathrm{HOMO}}^0<1$ correspond to LUMOs.
Those with $1\leq\epsilon_n^0/\epsilon_{\mathrm{HOMO}}^0<2$
correspond to occupied states that do not satisfy the criterion in
Eq.~\eqref{eq:continuum-exposure}. Those with
$\epsilon_n^0/\epsilon_{\mathrm{HOMO}}^0>2$ correspond to occupied
states whose QP energies may be affected by continuum-induced
pseudopoles.

For the LUMOs, the QP energies are unaffected by continuum-induced
pseudopoles. However, NAO-VCC-5Z and cc-pV5Z give relatively large
QP errors because their description of diffuse unoccupied states
is incomplete. The largest deviation reaches $1.1~\mathrm{eV}$ for
HF. With the diffuse-augmented NAO+a$5$Z basis, the
absolute deviations are at most $0.13~\mathrm{eV}$ for all seven
LUMOs.

For the occupied states unaffected by  pseudopoles, the QP errors cluster in the
$0.1$--$0.3~\mathrm{eV}$ range. The more complete NAO+a$5$Z
basis substantially reduces these errors. For the occupied states
that may be affected by such
pseudopoles, the absolute
deviations of the converged QP energies span three orders of
magnitude, with most falling between $0.3$ and $2.0~\mathrm{eV}$.
Moreover, 14 of the 111 QP calculations for these states fail to
converge. In this group, NAO+a$5$Z does not consistently
reduce the QP error.

Together with the analysis in Section~\ref{sec:ao-pathologies},
these results explain why finite AO basis sets can describe
outer-valence and LUMO states relatively accurately, yet give
unreliable QP energies for some inner-valence and core states.
For outer-valence and LUMO states, the QP errors arise  from
smooth basis-incompleteness errors. Increasing the basis size or
choosing a more complete basis-set family can therefore improve
the QP accuracy. For states  affected by 
pseudopoles, the same smooth basis-incompleteness error is present,
but the pseudopole contributions vary irregularly with the basis
and can far exceed this error, leading to uncontrolled shifts in
the QP energies.

\section{Conclusions}
\label{sec:conclusions}

In this work, we have established a CAP-Sternheimer framework for
molecular $GW$ calculations and presented its first application to
diatomic molecules. Built on contour deformation, the framework uses
a CAP to impose the outgoing boundary condition on the scattering
response, enabling a physically consistent description of electronic
excitations into the continuum above the vacuum level. The real-space
Sternheimer formulation avoids explicit sums over unoccupied states
and allows spatial discretization errors to be systematically reduced
by refining the grid. On the imaginary-frequency axis, combining a
deterministic AO subspace with projected random vectors provides an
unbiased estimate of the operator trace in the chosen real-space
representation.

The numerical precision of the resulting QP energies can be
systematically controlled through the grid parameters, the number
of random vectors, and the magnetic-channel cutoff, together with
the frequency quadrature and the CAP parameters. We report reference QP energies for a set of diatomic
molecules, covering core and valence levels as well as
LUMO electron-addition energies. The numerical uncertainty of the
reported QP energies is typically about $10~\mathrm{meV}$ and may reach
about $20~\mathrm{meV}$ for the $1s$ states of third-period elements.
These results
provide a benchmark for assessing finite-AO representation errors
within the same molecular $GW$ approximation.

The comparisons show that an inadequate AO representation of the
continuum can introduce basis-dependent spurious poles into the
self-energy and obstruct the systematic convergence of QP energies.
Which states are at risk can be anticipated from the KS eigenvalues
alone: an occupied state is exposed to the AO pseudocontinuum when
$\epsilon_n^0/\epsilon_{\mathrm{HOMO}}^0>2$, which corresponds to an
Auger-type threshold in the independent-particle picture. Occupied
states below this threshold and the LUMOs converge smoothly with
the basis set, with errors governed by ordinary basis
incompleteness. For exposed core and inner-valence states, the
deviations reach several electronvolts in some cases, and some QP
iterations fail to converge. Because the criterion is a necessary
rather than a sufficient condition, it does not predict the size of
the error; instead, it identifies the states for which AO results
should be checked against a continuum-resolved treatment.
The CAP-Sternheimer framework addresses this numerical difficulty
by treating the scattering boundary condition explicitly and
providing systematic control over spatial discretization and
trace-sampling errors.

Although the present implementation is applied to diatomic
molecules, the underlying theoretical framework is not restricted
to this class of systems and can, in principle, be extended to
larger molecules using suitable real-space representations. More broadly, the use of a CAP to describe the
continuum response provides a promising strategy for improving
numerical control in molecular many-body calculations.

\begin{acknowledgement}
We thank Dorothea Golze for helpful discussions. This work was
supported by the National Key Research and Development Program of
China (Grant Nos.~2022YFA1403800 and 2023YFA1507004), the National
Natural Science Foundation of China (Grant Nos.~12134012, 12374067,
and 12188101), and the Advanced Materials--National Science and
Technology Major Project (Grant No.~2025ZD0618401).
\end{acknowledgement}

\section*{Data and Code Availability}

The data supporting the findings of this study are available within
the article and its Supporting Information. The CAP-Sternheimer $GW$
implementation developed in this work will be made available in a
future release of FHI-aims.

\begin{suppinfo}
The Supporting Information is available free of charge on the ACS
Publications website.
\begin{itemize}
\item AO computational settings, internuclear distances, and complete
AO $G_{\Delta H}W_0@\mathrm{PBE}$ QP energies of the seven diatomic
molecules (Tables~S1 and S2); AO self-energy intersections and
spectral functions of Cl$_2$ (Figures~S1--S4); prolate spheroidal
coordinates, differential operators, and integration; convergence of
the imaginary-frequency quadrature (Tables~S3 and S4); convergence of
KS eigenvalues and static matrix elements with respect to the
NAO+a$X$Z basis set (Table~S5); supplementary tests of the CAP
parameters (Tables~S6--S11); and sensitivity to the Hedin-shift
calibration offset (Table~S12) (PDF)
\end{itemize}
\end{suppinfo}

\mciteErrorOnUnknownfalse
\bibliography{references}

\end{document}


\maketitle

\setcounter{section}{0}
\setcounter{subsection}{0}
\setcounter{figure}{0}
\setcounter{table}{0}
\setcounter{equation}{0}
\renewcommand{\thesection}{S\arabic{section}}
\renewcommand{\thesubsection}{S\arabic{section}.\arabic{subsection}}
\renewcommand{\thefigure}{S\arabic{figure}}
\renewcommand{\thetable}{S\arabic{table}}
\renewcommand{\theequation}{S\arabic{equation}}
\providecommand{\theHsection}{}
\providecommand{\theHsubsection}{}
\providecommand{\theHfigure}{}
\providecommand{\theHtable}{}
\providecommand{\theHequation}{}
\renewcommand{\theHsection}{SI.\arabic{section}}
\renewcommand{\theHsubsection}{SI.\arabic{section}.\arabic{subsection}}
\renewcommand{\theHfigure}{SI.\arabic{figure}}
\renewcommand{\theHtable}{SI.\arabic{table}}
\renewcommand{\theHequation}{SI.\arabic{equation}}

\section{AO Basis-Set Dependence of Diatomic Quasiparticle Energies}
\label{sec:si-ao-basis-results}

\subsection{AO Computational Settings and Basis-Set Results}
\label{sec:si-ao-settings}

All AO calculations were performed with FHI-aims using
contour-deformation $G_{\Delta H}W_0@\mathrm{PBE}$.\cite{blum2009aims,ren2012ri,golze2018core,li2022core}
We tested two correlation-consistent basis-set families
and one family of mixed basis sets:
NAO-VCC-$n$Z,\cite{zhang2013naovcc}
cc-pV$X$Z,\cite{dunning1989ccpv,woon1993ccpv} and mixed
NAO+a$X$Z.

The auxiliary basis was generated using the default on-the-fly
procedure.\cite{ren2012ri} A 500-point Gauss--Legendre grid was
employed for the imaginary-frequency integration. For each molecule,
the QP energies of all occupied states together with the LUMO were
calculated, and their convergence with increasing basis-set size
was examined for all three basis-set families.

Table~\ref{tab:si-diatomic-bond-lengths} lists the bond lengths used
for the seven diatomic molecules studied in this work. Table~\ref{tab:nine-molecule-ao-gdhw0-eta1em3} reports the complete AO $G_{\Delta H}W_0@\mathrm{PBE}$ results discussed in Section~2.3 of the main text, and the last row of each panel lists the CAP-Sternheimer QP energies discussed in Section~4.5 of the main text.

\begin{table}[htbp]
\centering
\small
\caption{Internuclear distances $R$ used in the quasiparticle calculations
for the seven diatomic molecules.}
\label{tab:si-diatomic-bond-lengths}
\begin{tabular}{@{}lccccccc@{}}
\toprule
Molecule & HF & N$_2$ & CO & F$_2$ & Cl$_2$ & P$_2$ & MgO \\
\midrule
$R$ (bohr) & 1.73 & 2.07 & 2.14 & 2.67 & 3.76 & 3.58 & 3.31 \\
\bottomrule
\end{tabular}
\end{table}
\begingroup
\renewcommand{\baselinestretch}{1}\selectfont
\setlength{\parskip}{0pt}
\newsavebox{\AOQPTableBox}
\setlength{\LTleft}{0pt}
\setlength{\LTright}{0pt}
\setlength{\LTcapwidth}{\textwidth}
\setlength{\LTpre}{0.5\baselineskip}
\setlength{\LTpost}{0.5\baselineskip}
\begin{longtable}{@{}p{\textwidth}@{}}
\caption{ AO $G_{\Delta H}W_0@\mathrm{PBE}$ QP energies obtained with different basis sets, together with the CAP-Sternheimer reference results, for (a) HF, (b) N$_2$, (c) CO, (d) F$_2$, (e) Cl$_2$, (f) P$_2$, and (g) MgO, in eV, rounded to $0.01\,\mathrm{eV}$. The first data row of each panel gives the PBE KS eigenvalues from NAO+a5Z. All AO QP calculations use $\eta=10^{-3}\,\mathrm{Ha}$. The last row of each panel lists the CAP-Sternheimer QP energies. Columns are labeled by molecular orbitals; each doubly degenerate $\pi$ level is represented by one column, and the superscript L marks the LUMO.
NC denotes a QP iteration that did not converge.
}
\label{tab:nine-molecule-ao-gdhw0-eta1em3}
\label{tab:hf-co-n2-ao-gdhw0-eta1em3}\\
\endfirsthead
\multicolumn{1}{@{}c@{}}{\small Table~\thetable\ (continued)}\\[0.3em]
\endhead
\endfoot
\endlastfoot
\begin{minipage}[t]{\linewidth}
\centering\fontsize{9}{11}\selectfont
\setlength{\tabcolsep}{2pt}
\renewcommand{\arraystretch}{1.03}
\textbf{(a) HF}\par
\vspace{0.2em}
\sbox{\AOQPTableBox}{%
\begin{tabular}{@{}l*{5}{r}@{}}
\toprule
Basis / Orbital & \multicolumn{1}{c}{$1\sigma$} & \multicolumn{1}{c}{$2\sigma$} & \multicolumn{1}{c}{$3\sigma$} & \multicolumn{1}{c}{$1\pi$} & \multicolumn{1}{c}{$4\sigma^{\mathrm{L}}$} \\
\midrule
PBE KS & $-659.95$ & $-30.06$ & $-13.49$ & $-9.65$ & $-0.96$ \\
\midrule
NAO-VCC-2Z & $-692.84$ & $\mathrm{NC}$ & $-20.08$ & $-16.03$ & $+3.08$ \\
NAO-VCC-3Z & $-692.73$ & $-37.40$ & $-20.22$ & $-16.26$ & $+2.50$ \\
NAO-VCC-4Z & $-693.21$ & $-38.50$ & $-20.35$ & $-16.40$ & $+2.06$ \\
NAO-VCC-5Z & $-692.75$ & $-39.46$ & $-20.40$ & $-16.44$ & $+1.86$ \\
\midrule
cc-pVDZ & $-695.83$ & $-38.10$ & $-19.29$ & $-15.22$ & $+5.10$ \\
cc-pVTZ & $-692.70$ & $-37.08$ & $-20.01$ & $-16.04$ & $+3.75$ \\
cc-pVQZ & $-692.67$ & $-37.91$ & $-20.29$ & $-16.35$ & $+3.02$ \\
cc-pV5Z & $-692.54$ & $-38.46$ & $-20.40$ & $-16.44$ & $+2.30$ \\
\midrule
NAO+aDZ & $-692.63$ & $\mathrm{NC}$ & $-20.21$ & $-16.20$ & $+1.28$ \\
NAO+aTZ & $-693.22$ & $-38.53$ & $-20.29$ & $-16.31$ & $+1.24$ \\
NAO+aQZ & $-693.61$ & $-39.21$ & $-20.34$ & $-16.37$ & $+1.22$ \\
NAO+a5Z & $-693.54$ & $-38.65$ & $-20.41$ & $-16.45$ & $+1.19$ \\
\midrule
CAP-Sternheimer & $-693.59$ & $-38.66$ & $-20.50$ & $-16.56$ & $+1.16$ \\
\bottomrule
\end{tabular}
}
\ifdim\wd\AOQPTableBox>\linewidth
\resizebox{\linewidth}{!}{\usebox{\AOQPTableBox}}
\else
\usebox{\AOQPTableBox}
\fi
\end{minipage}\\[0.65em]
\begin{minipage}[t]{\linewidth}
\centering\fontsize{9}{11}\selectfont
\setlength{\tabcolsep}{2pt}
\renewcommand{\arraystretch}{1.03}
\textbf{(b) N$_2$}\par
\vspace{0.2em}
\sbox{\AOQPTableBox}{%
\begin{tabular}{@{}l*{7}{r}@{}}
\toprule
Basis / Orbital & \multicolumn{1}{c}{$1\sigma_g$} & \multicolumn{1}{c}{$1\sigma_u$} & \multicolumn{1}{c}{$2\sigma_g$} & \multicolumn{1}{c}{$2\sigma_u$} & \multicolumn{1}{c}{$1\pi_u$} & \multicolumn{1}{c}{$3\sigma_g$} & \multicolumn{1}{c}{$1\pi_g^{\mathrm{L}}$} \\
\midrule
PBE KS & $-383.22$ & $-383.18$ & $-28.25$ & $-13.49$ & $-11.64$ & $-10.27$ & $-1.96$ \\
\midrule
NAO-VCC-2Z & $-409.04$ & $-408.96$ & $-37.71$ & $-18.65$ & $-16.67$ & $-15.39$ & $+3.69$ \\
NAO-VCC-3Z & $-409.13$ & $-409.07$ & $-36.24$ & $-18.85$ & $-16.94$ & $-15.58$ & $+3.12$ \\
NAO-VCC-4Z & $-409.26$ & $-409.52$ & $-36.61$ & $-19.03$ & $-17.14$ & $-15.78$ & $+2.94$ \\
NAO-VCC-5Z & $-409.80$ & $-409.57$ & $-35.02$ & $-19.10$ & $-17.23$ & $-15.87$ & $+2.83$ \\
\midrule
cc-pVDZ & $-411.88$ & $-411.81$ & $\mathrm{NC}$ & $-18.34$ & $-16.38$ & $-14.99$ & $+4.76$ \\
cc-pVTZ & $-408.91$ & $-408.83$ & $\mathrm{NC}$ & $-18.83$ & $-16.91$ & $-15.56$ & $+3.60$ \\
cc-pVQZ & $-409.10$ & $-408.90$ & $-36.07$ & $-19.00$ & $-17.13$ & $-15.76$ & $+3.13$ \\
cc-pV5Z & $-409.17$ & $-409.07$ & $-34.69$ & $-19.08$ & $-17.23$ & $-15.85$ & $+2.86$ \\
\midrule
NAO+aDZ & $-409.89$ & $-409.80$ & $\mathrm{NC}$ & $-19.07$ & $-17.21$ & $-15.82$ & $+2.74$ \\
NAO+aTZ & $-409.86$ & $-409.57$ & $-34.79$ & $-19.09$ & $-17.23$ & $-15.84$ & $+2.72$ \\
NAO+aQZ & $-409.99$ & $-409.95$ & $-36.06$ & $-19.10$ & $-17.25$ & $-15.85$ & $+2.70$ \\
NAO+a5Z & $-410.12$ & $-409.99$ & $-33.26$ & $-19.13$ & $-17.29$ & $-15.89$ & $+2.66$ \\
\midrule
CAP-Sternheimer & $-410.20$ & $-410.12$ & $-35.59$ & $-19.20$ & $-17.37$ & $-15.97$ & $+2.59$ \\
\bottomrule
\end{tabular}
}
\ifdim\wd\AOQPTableBox>\linewidth
\resizebox{\linewidth}{!}{\usebox{\AOQPTableBox}}
\else
\usebox{\AOQPTableBox}
\fi
\end{minipage}\\[0.65em]
\begin{minipage}[t]{\linewidth}
\centering\fontsize{9}{11}\selectfont
\setlength{\tabcolsep}{2pt}
\renewcommand{\arraystretch}{1.03}
\textbf{(c) CO}\par
\vspace{0.2em}
\sbox{\AOQPTableBox}{%
\begin{tabular}{@{}l*{7}{r}@{}}
\toprule
Basis / Orbital & \multicolumn{1}{c}{$1\sigma$} & \multicolumn{1}{c}{$2\sigma$} & \multicolumn{1}{c}{$3\sigma$} & \multicolumn{1}{c}{$4\sigma$} & \multicolumn{1}{c}{$1\pi$} & \multicolumn{1}{c}{$5\sigma$} & \multicolumn{1}{c}{$2\pi^{\mathrm{L}}$} \\
\midrule
PBE KS & $-513.16$ & $-272.13$ & $-29.26$ & $-14.13$ & $-11.84$ & $-9.05$ & $-2.04$ \\
\midrule
NAO-VCC-2Z & $-541.42$ & $-295.38$ & $-35.66$ & $-19.55$ & $-16.83$ & $-13.92$ & $+3.24$ \\
NAO-VCC-3Z & $-541.55$ & $-295.58$ & $-35.71$ & $-19.76$ & $-17.10$ & $-14.12$ & $+2.81$ \\
NAO-VCC-4Z & $-541.75$ & $-296.06$ & $\mathrm{NC}$ & $-19.96$ & $-17.31$ & $-14.26$ & $+2.54$ \\
NAO-VCC-5Z & $-542.19$ & $-296.12$ & $-37.95$ & $-20.04$ & $-17.41$ & $-14.30$ & $+2.41$ \\
\midrule
cc-pVDZ & $-544.62$ & $-297.93$ & $-37.73$ & $-19.24$ & $-16.52$ & $-13.62$ & $+4.18$ \\
cc-pVTZ & $-541.47$ & $-295.11$ & $\mathrm{NC}$ & $-19.71$ & $-17.06$ & $-14.06$ & $+3.08$ \\
cc-pVQZ & $-541.56$ & $-295.34$ & $\mathrm{NC}$ & $-19.92$ & $-17.29$ & $-14.22$ & $+2.66$ \\
cc-pV5Z & $-541.00$ & $-295.45$ & $\mathrm{NC}$ & $-20.02$ & $-17.40$ & $-14.28$ & $+2.41$ \\
\midrule
NAO+aDZ & $-542.16$ & $-296.12$ & $-33.96$ & $-20.00$ & $-17.36$ & $-14.27$ & $+2.34$ \\
NAO+aTZ & $-542.57$ & $-296.18$ & $\mathrm{NC}$ & $-20.02$ & $-17.38$ & $-14.28$ & $+2.32$ \\
NAO+aQZ & $-542.43$ & $-296.30$ & $-38.30$ & $-20.05$ & $-17.41$ & $-14.29$ & $+2.30$ \\
NAO+a5Z & $-542.73$ & $-296.41$ & $\mathrm{NC}$ & $-20.09$ & $-17.46$ & $-14.33$ & $+2.26$ \\
\midrule
CAP-Sternheimer & $-542.66$ & $-296.45$ & $-37.16$ & $-20.18$ & $-17.55$ & $-14.39$ & $+2.20$ \\
\bottomrule
\end{tabular}
}
\ifdim\wd\AOQPTableBox>\linewidth
\resizebox{\linewidth}{!}{\usebox{\AOQPTableBox}}
\else
\usebox{\AOQPTableBox}
\fi
\end{minipage}\\[0.65em]
\begin{minipage}[t]{\linewidth}
\centering\fontsize{9}{11}\selectfont
\setlength{\tabcolsep}{2pt}
\renewcommand{\arraystretch}{1.03}
\textbf{(d) F$_2$}\par
\vspace{0.2em}
\sbox{\AOQPTableBox}{%
\begin{tabular}{@{}l*{8}{r}@{}}
\toprule
Basis / Orbital & \multicolumn{1}{c}{$1\sigma_g$} & \multicolumn{1}{c}{$1\sigma_u$} & \multicolumn{1}{c}{$2\sigma_g$} & \multicolumn{1}{c}{$2\sigma_u$} & \multicolumn{1}{c}{$3\sigma_g$} & \multicolumn{1}{c}{$1\pi_u$} & \multicolumn{1}{c}{$1\pi_g$} & \multicolumn{1}{c}{$3\sigma_u^{\mathrm{L}}$} \\
\midrule
PBE KS & $-662.96$ & $-662.96$ & $-33.94$ & $-27.63$ & $-15.43$ & $-12.85$ & $-9.45$ & $-5.80$ \\
\midrule
NAO-VCC-2Z & $-695.56$ & $-695.56$ & $-41.35$ & $-34.68$ & $-20.66$ & $-19.03$ & $-15.82$ & $+0.78$ \\
NAO-VCC-3Z & $-695.45$ & $-695.45$ & $-41.31$ & $-34.75$ & $-20.92$ & $-19.23$ & $-16.01$ & $+0.38$ \\
NAO-VCC-4Z & $-695.75$ & $-696.88$ & $-41.75$ & $-34.89$ & $-21.06$ & $-19.37$ & $-16.15$ & $+0.07$ \\
NAO-VCC-5Z & $-696.10$ & $-696.15$ & $-41.52$ & $-34.77$ & $-21.13$ & $-19.42$ & $-16.20$ & $-0.11$ \\
\midrule
cc-pVDZ & $-698.69$ & $-698.70$ & $-41.53$ & $-34.47$ & $-19.92$ & $-18.42$ & $-15.15$ & $+2.38$ \\
cc-pVTZ & $-695.48$ & $-695.48$ & $-41.37$ & $-34.63$ & $-20.68$ & $-19.04$ & $-15.78$ & $+1.00$ \\
cc-pVQZ & $-695.41$ & $-695.41$ & $-41.83$ & $-34.67$ & $-20.97$ & $-19.30$ & $-16.06$ & $+0.36$ \\
cc-pV5Z & $-695.32$ & $-695.30$ & $-41.33$ & $-34.71$ & $-21.10$ & $-19.40$ & $-16.18$ & $-0.04$ \\
\midrule
NAO+aDZ & $-695.53$ & $-695.52$ & $-40.90$ & $-34.27$ & $-20.62$ & $-18.87$ & $-15.56$ & $+0.40$ \\
NAO+aTZ & $-695.80$ & $-695.80$ & $-40.71$ & $-34.77$ & $-20.95$ & $-19.24$ & $-16.00$ & $-0.01$ \\
NAO+aQZ & $-696.33$ & $-696.32$ & $-41.14$ & $-34.68$ & $-21.06$ & $-19.36$ & $-16.14$ & $-0.14$ \\
NAO+a5Z & $-696.33$ & $-696.33$ & $-41.67$ & $-34.66$ & $-21.15$ & $-19.45$ & $-16.23$ & $-0.23$ \\
\midrule
CAP-Sternheimer & $-696.44$ & $-696.44$ & $-41.57$ & $-34.88$ & $-21.26$ & $-19.57$ & $-16.36$ &   $-0.34$\\
\bottomrule
\end{tabular}
}
\ifdim\wd\AOQPTableBox>\linewidth
\resizebox{\linewidth}{!}{\usebox{\AOQPTableBox}}
\else
\usebox{\AOQPTableBox}
\fi
\end{minipage}\\[0.65em]
\begin{minipage}[t]{\linewidth}
\centering\fontsize{9}{11}\selectfont
\setlength{\tabcolsep}{2pt}
\renewcommand{\arraystretch}{1.03}
\textbf{(e) Cl$_2$: Core orbitals}\par
\vspace{0.2em}
\sbox{\AOQPTableBox}{%
\begin{tabular}{@{}l*{8}{r}@{}}
\toprule
Basis / Orbital & $1\sigma_g$ & $1\sigma_u$ & $2\sigma_g$ & $2\sigma_u$ & \multicolumn{1}{c}{$3\sigma_g$} & \multicolumn{1}{c}{$3\sigma_u$} & \multicolumn{1}{c}{$1\pi_g$} & \multicolumn{1}{c}{$1\pi_u$} \\
\midrule
PBE KS & $-2740.59$ & $-2740.59$ & $-251.09$ & $-251.09$ & $-191.97$ & $-191.97$ & $-191.54$ & $-191.54$ \\
\midrule
NAO-VCC-2Z & $-2818.89$ & $-2818.89$ & $-276.39$ & $-276.39$ & $-207.82$ & $-207.81$ & $-207.53$ & $-207.53$ \\
NAO-VCC-3Z & $-2818.84$ & $-2818.83$ & $\mathrm{NC}$ & $-275.94$ & $-207.50$ & $-207.43$ & $-207.23$ & $-207.73$ \\
NAO-VCC-4Z & $-2819.52$ & $-2819.52$ & $\mathrm{NC}$ & $\mathrm{NC}$ & $-207.58$ & $-207.53$ & $-207.27$ & $-207.21$ \\
NAO-VCC-5Z & $-2819.79$ & $-2819.79$ & $\mathrm{NC}$ & $\mathrm{NC}$ & $-207.96$ & $-207.95$ & $-207.71$ & $-207.69$ \\
\midrule
cc-pVDZ & $-2836.79$ & $-2836.79$ & $-281.55$ & $-281.44$ & $-209.29$ & $-209.29$ & $-209.10$ & $-209.10$ \\
cc-pVTZ & $-2830.23$ & $-2830.23$ & $-275.64$ & $-275.64$ & $-207.99$ & $-207.99$ & $-207.77$ & $-207.77$ \\
cc-pVQZ & $-2829.12$ & $-2829.12$ & $\mathrm{NC}$ & $\mathrm{NC}$ & $-207.61$ & $-207.78$ & $-207.51$ & $-207.57$ \\
cc-pV5Z & $-2821.81$ & $-2821.81$ & $\mathrm{NC}$ & $\mathrm{NC}$ & $-207.65$ & $-207.69$ & $-207.36$ & $-207.43$ \\
\midrule
NAO+aDZ & $-2820.73$ & $-2820.73$ & $-276.58$ & $-276.57$ & $-207.59$ & $-207.58$ & $-207.33$ & $-207.33$ \\
NAO+aTZ & $-2818.90$ & $\mathrm{NC}$ & $-274.56$ & $-274.56$ & $-208.18$ & $-208.07$ & $-207.90$ & $-207.92$ \\
NAO+aQZ & $-2816.61$ & $-2816.61$ & $\mathrm{NC}$ & $-274.89$ & $-208.47$ & $-208.50$ & $-208.20$ & $-208.31$ \\
NAO+a5Z & $-2823.38$ & $-2823.38$ & $\mathrm{NC}$ & $\mathrm{NC}$ & $-208.69$ & $-208.74$ & $-208.50$ & $-208.48$ \\
\midrule
CAP-Sternheimer & $-2820.70$ &$-2820.70$  & $-276.39$ & $-276.38$ & $-209.04$ &$-209.04$  & $-208.78$ & $-208.78$ \\
\bottomrule
\end{tabular}
}
\ifdim\wd\AOQPTableBox>\linewidth
\resizebox{\linewidth}{!}{\usebox{\AOQPTableBox}}
\else
\usebox{\AOQPTableBox}
\fi
\end{minipage}\\[0.65em]
\begin{minipage}[t]{\linewidth}
\centering\fontsize{9}{11}\selectfont
\setlength{\tabcolsep}{2pt}
\renewcommand{\arraystretch}{1.03}
\textbf{(e) Cl$_2$ (continued): Valence orbitals and LUMO}\par
\vspace{0.2em}
\sbox{\AOQPTableBox}{%
\begin{tabular}{@{}l*{6}{r}@{}}
\toprule
Basis / Orbital & \multicolumn{1}{c}{$4\sigma_g$} & \multicolumn{1}{c}{$4\sigma_u$} & \multicolumn{1}{c}{$5\sigma_g$} & \multicolumn{1}{c}{$2\pi_u$} & \multicolumn{1}{c}{$2\pi_g$} & \multicolumn{1}{c}{$5\sigma_u^{\mathrm{L}}$} \\
\midrule
PBE KS & $-23.47$ & $-19.11$ & $-12.00$ & $-10.00$ & $-7.31$ & $-4.23$ \\
\midrule
NAO-VCC-2Z & $-26.73$ & $-22.73$ & $-15.51$ & $-13.96$ & $-11.16$ & $+0.37$ \\
NAO-VCC-3Z & $-27.62$ & $-23.04$ & $-15.80$ & $-14.28$ & $-11.49$ & $-0.03$ \\
NAO-VCC-4Z & $\mathrm{NC}$ & $-23.22$ & $-16.06$ & $-14.52$ & $-11.74$ & $-0.32$ \\
NAO-VCC-5Z & $-28.11$ & $-23.30$ & $-16.21$ & $-14.67$ & $-11.90$ & $-0.50$ \\
\midrule
cc-pVDZ & $-27.69$ & $-23.18$ & $-15.39$ & $-13.91$ & $-11.05$ & $+0.88$ \\
cc-pVTZ & $-26.81$ & $-23.19$ & $-15.76$ & $-14.26$ & $-11.45$ & $+0.12$ \\
cc-pVQZ & $-27.98$ & $-23.20$ & $-16.01$ & $-14.49$ & $-11.70$ & $-0.30$ \\
cc-pV5Z & $-27.98$ & $-23.24$ & $-16.16$ & $-14.63$ & $-11.84$ & $-0.52$ \\
\midrule
NAO+aDZ & $\mathrm{NC}$ & $-22.40$ & $-15.81$ & $-14.28$ & $-11.47$ & $-0.24$ \\
NAO+aTZ & $-28.11$ & $-22.74$ & $-16.04$ & $-14.51$ & $-11.73$ & $-0.50$ \\
NAO+aQZ & $\mathrm{NC}$ & $-22.95$ & $-16.18$ & $-14.63$ & $-11.87$ & $-0.63$ \\
NAO+a5Z & $-29.50$ & $-22.97$ & $-16.29$ & $-14.74$ & $-11.98$ & $-0.74$ \\
\midrule
CAP-Sternheimer & $-27.52$ &  $-23.22$& $-16.43$ & $-14.87$ & $-12.12$ & $-0.87$ \\
\bottomrule
\end{tabular}
}
\ifdim\wd\AOQPTableBox>\linewidth
\resizebox{\linewidth}{!}{\usebox{\AOQPTableBox}}
\else
\usebox{\AOQPTableBox}
\fi
\end{minipage}\\[0.65em]
\begin{minipage}[t]{\linewidth}
\centering\fontsize{9}{11}\selectfont
\setlength{\tabcolsep}{2pt}
\renewcommand{\arraystretch}{1.03}
\textbf{(f) P$_2$: Core orbitals}\par
\vspace{0.2em}
\sbox{\AOQPTableBox}{%
\begin{tabular}{@{}l*{8}{r}@{}}
\toprule
Basis / Orbital & \multicolumn{1}{c}{$1\sigma_g$}& \multicolumn{1}{c}{$1\sigma_u$} & \multicolumn{1}{c}{$2\sigma_g$}   & \multicolumn{1}{c}{$2\sigma_u$} & \multicolumn{1}{c}{$1\pi_g$}  &\multicolumn{1}{c}{$1\pi_u$}& \multicolumn{1}{c}{$3\sigma_g$}  &\multicolumn{1}{c}{$3\sigma_u$} \\
\midrule
PBE KS & $-2076.72$ & $-2076.72$ & $-172.16$ & $-172.15$ & $-123.64$ & $-123.63$ & $-123.52$ & $-123.47$ \\
\midrule
NAO-VCC-2Z & $-2143.00$ & $-2143.00$ & $\mathrm{NC}$ & $\mathrm{NC}$ & $-136.45$ & $-136.45$ & $-136.48$ & $-136.45$ \\
NAO-VCC-3Z & $-2142.82$ & $-2142.82$ & $-195.86$ & $-195.93$ & $-136.39$ & $-136.37$ & $-136.38$ & $-136.33$ \\
NAO-VCC-4Z & $-2143.57$ & $-2143.57$ & $\mathrm{NC}$ & $\mathrm{NC}$ & $-136.35$ & $-136.35$ & $-136.36$ & $-136.31$ \\
NAO-VCC-5Z & $-2143.59$ & $-2143.59$ & $-192.33$ & $-192.35$ & $-136.66$ & $-136.70$ & $-136.62$ & $-136.70$ \\
\midrule
cc-pVDZ & $-2160.22$ & $-2160.22$ & $-198.11$ & $-195.95$ & $-138.00$ & $-137.99$ & $-138.06$ & $-138.02$ \\
cc-pVTZ & $-2152.09$ & $-2152.09$ & $-195.15$ & $-195.14$ & $-136.48$ & $-136.48$ & $-136.51$ & $-136.46$ \\
cc-pVQZ & $-2154.49$ & $-2154.49$ & $\mathrm{NC}$ & $-196.84$ & $-136.64$ & $-136.64$ & $-136.64$ & $-136.61$ \\
cc-pV5Z & $-2144.74$ & $-2144.74$ & $\mathrm{NC}$ & $-193.51$ & $-136.35$ & $-136.35$ & $-136.36$ & $-136.36$ \\
\midrule
NAO+aDZ & $-2143.89$ & $-2143.89$ & $\mathrm{NC}$ & $\mathrm{NC}$ & $-136.32$ & $-136.32$ & $-136.33$ & $-136.28$ \\
NAO+aTZ & $-2142.72$ & $-2142.72$ & $-192.95$ & $-192.58$ & $-136.90$ & $-136.89$ & $-136.90$ & $-136.83$ \\
NAO+aQZ & $-2144.99$ & $-2144.99$ & $-194.23$ & $\mathrm{NC}$ & $-137.35$ & $-137.29$ & $-137.20$ & $-137.26$ \\
NAO+a5Z & $-2142.48$ & $-2142.48$ & $\mathrm{NC}$ & $\mathrm{NC}$ & $-137.55$ & $-137.55$ & $-137.56$ & $-137.53$ \\
\midrule
CAP-Sternheimer & $-2144.65$ &  $-2144.65$& $-193.15$ & $-193.13$ & $-137.83$ & $-137.83$ & $-137.84$ & $-137.79$ \\
\bottomrule
\end{tabular}
}
\ifdim\wd\AOQPTableBox>\linewidth
\resizebox{\linewidth}{!}{\usebox{\AOQPTableBox}}
\else
\usebox{\AOQPTableBox}
\fi
\end{minipage}\\[0.65em]
\begin{minipage}[t]{\linewidth}
\centering\fontsize{9}{11}\selectfont
\setlength{\tabcolsep}{2pt}
\renewcommand{\arraystretch}{1.03}
\textbf{(f) P$_2$ (continued): Valence orbitals and LUMO}\par
\vspace{0.2em}
\sbox{\AOQPTableBox}{%
\begin{tabular}{@{}l*{5}{r}@{}}
\toprule
Basis / Orbital & \multicolumn{1}{c}{$4\sigma_g$} & \multicolumn{1}{c}{$4\sigma_u$} & \multicolumn{1}{c}{$5\sigma_g$} & \multicolumn{1}{c}{$2\pi_u$} & \multicolumn{1}{c}{$2\pi_g^{\mathrm{L}}$} \\
\midrule
PBE KS & $-16.91$ & $-11.54$ & $-7.21$ & $-7.13$ & $-3.43$ \\
\midrule
NAO-VCC-2Z & $-18.75$ & $-13.99$ & $-10.44$ & $-10.19$ & $+0.41$ \\
NAO-VCC-3Z & $\mathrm{NC}$ & $-13.83$ & $-10.72$ & $-10.53$ & $-0.04$ \\
NAO-VCC-4Z & $\mathrm{NC}$ & $-14.03$ & $-10.94$ & $-10.73$ & $-0.24$ \\
NAO-VCC-5Z & $-18.71$ & $-14.13$ & $-11.08$ & $-10.87$ & $-0.37$ \\
\midrule
cc-pVDZ & $-19.86$ & $\mathrm{NC}$ & $-10.35$ & $-10.21$ & $+0.86$ \\
cc-pVTZ & $\mathrm{NC}$ & $-14.15$ & $-10.73$ & $-10.56$ & $+0.11$ \\
cc-pVQZ & $-18.43$ & $-14.11$ & $-10.93$ & $-10.74$ & $-0.22$ \\
cc-pV5Z & $\mathrm{NC}$ & $-14.14$ & $-11.05$ & $-10.85$ & $-0.38$ \\
\midrule
NAO+aDZ & $-18.53$ & $-13.82$ & $-10.80$ & $-10.62$ & $-0.22$ \\
NAO+aTZ & $\mathrm{NC}$ & $-13.97$ & $-10.96$ & $-10.76$ & $-0.37$ \\
NAO+aQZ & $\mathrm{NC}$ & $-14.08$ & $-11.08$ & $-10.86$ & $-0.46$ \\
NAO+a5Z & $\mathrm{NC}$ & $-14.16$ & $-11.16$ & $-10.94$ & $-0.54$ \\
\midrule
CAP-Sternheimer & $-19.30$ & $-13.95$ & $-11.28$ & $-11.05$ &$-0.63$  \\
\bottomrule
\end{tabular}
}
\ifdim\wd\AOQPTableBox>\linewidth
\resizebox{\linewidth}{!}{\usebox{\AOQPTableBox}}
\else
\usebox{\AOQPTableBox}
\fi
\end{minipage}\\[0.65em]
\begin{minipage}[t]{\linewidth}
\centering\fontsize{9}{11}\selectfont
\setlength{\tabcolsep}{2pt}
\renewcommand{\arraystretch}{1.03}
\textbf{(g) MgO}\par
\vspace{0.2em}
\sbox{\AOQPTableBox}{%
\begin{tabular}{@{}l*{9}{r}@{}}
\toprule
Basis / Orbital & \multicolumn{1}{c}{$1\sigma$} & \multicolumn{1}{c}{$2\sigma$} & \multicolumn{1}{c}{$3\sigma$} & \multicolumn{1}{c}{$1\pi$} & \multicolumn{1}{c}{$4\sigma$} & \multicolumn{1}{c}{$5\sigma$} & \multicolumn{1}{c}{$6\sigma$} & \multicolumn{1}{c}{$2\pi$} & \multicolumn{1}{c}{$7\sigma^{\mathrm{L}}$} \\
\midrule
PBE KS & $-1257.94$ & $-507.95$ & $-80.42$ & $-47.52$ & $-47.48$ & $-19.52$ & $-6.09$ & $-4.80$ & $-4.29$ \\
\midrule
NAO-VCC-2Z & $-1308.50$ & $-532.66$ & $-97.52$ & $-58.01$ & $-58.03$ & $-23.02$ & $-8.83$ & $-7.88$ & $-0.84$ \\
NAO-VCC-3Z & $-1307.84$ & $-532.94$ & $-96.19$ & $-57.89$ & $-57.82$ & $\mathrm{NC}$ & $-9.07$ & $-8.19$ & $-1.13$ \\
NAO-VCC-4Z & $-1307.96$ & $-533.50$ & $-95.37$ & $-57.91$ & $-57.73$ & $\mathrm{NC}$ & $-9.27$ & $-8.40$ & $-1.28$ \\
NAO-VCC-5Z & $-1308.29$ & $-534.20$ & $-95.52$ & $-58.13$ & $-58.06$ & $-23.15$ & $-9.37$ & $-8.48$ & $-1.41$ \\
\midrule
cc-pVDZ & $-1326.83$ & $-536.02$ & $-100.05$ & $-59.70$ & $-59.74$ & $-22.20$ & $-8.56$ & $-7.46$ & $-0.78$ \\
cc-pVTZ & $-1321.04$ & $-532.64$ & $-98.28$ & $-58.19$ & $-58.17$ & $-22.49$ & $-8.94$ & $-7.98$ & $-1.13$ \\
cc-pVQZ & $-1319.99$ & $-532.82$ & $\mathrm{NC}$ & $-58.11$ & $-58.11$ & $-23.45$ & $-9.19$ & $-8.29$ & $-1.30$ \\
cc-pV5Z & $-1318.28$ & $-532.89$ & $-96.23$ & $-57.95$ & $-58.02$ & $-23.25$ & $-9.32$ & $-8.43$ & $-1.40$ \\
\midrule
NAO+aDZ & $-1308.71$ & $-533.03$ & $-95.39$ & $-58.26$ & $-58.27$ & $-23.52$ & $-9.14$ & $-8.22$ & $-1.32$ \\
NAO+aTZ & $-1308.45$ & $-533.46$ & $-95.84$ & $-58.63$ & $-58.62$ & $-22.95$ & $-9.28$ & $-8.37$ & $-1.42$ \\
NAO+aQZ & $\mathrm{NC}$ & $-533.81$ & $-96.15$ & $-58.91$ & $-58.86$ & $-22.64$ & $-9.35$ & $-8.45$ & $-1.47$ \\
NAO+a5Z & $-1308.81$ & $-533.89$ & $\mathrm{NC}$ & $-59.08$ & $-59.05$ & $-22.94$ & $-9.41$ & $-8.51$ & $-1.51$ \\
\midrule
CAP-Sternheimer & $-1309.56$ & $-533.99$ & $-96.36$ & $-59.27$ & $-59.24$ & $-23.37$ & $-9.49$ & $-8.61$ &  $-1.56$\\
\bottomrule
\end{tabular}
}
\ifdim\wd\AOQPTableBox>\linewidth
\resizebox{\linewidth}{!}{\usebox{\AOQPTableBox}}
\else
\usebox{\AOQPTableBox}
\fi
\end{minipage}\\[0.65em]
\end{longtable}
\endgroup

\subsection{Cl$_2$ Self-Energy Intersections and Spectral Functions}
\label{sec:si-cl2-ao-example}

We examine the Cl$_2$ $1\sigma_g$, $2\sigma_g$, and
$5\sigma_g$ states, representing deep-core, shallower-core,
and outer-valence levels, respectively, using the
NAO+a$X$Z basis sets with
$X=\mathrm{D},\mathrm{T},\mathrm{Q},5$. All calculations use
$G_{\Delta H}W_0@\mathrm{PBE}$, a uniform broadening
$\eta=10^{-3}~\mathrm{Ha}$, and 500 Gauss--Legendre points for the
imaginary-frequency integration. 
The colored curves show the real-part QP-equation right-hand side
of Eq.~(15) of the main text, denoted by
\[
\begin{aligned}
\mathcal F_n(E)={}&\epsilon_n^0+
\operatorname{Re}\langle\psi_n|
\Sigma_x+\Sigma_c(E-\Delta H_n)\\
&-v_{\mathrm{xc}}|\psi_n\rangle.
\end{aligned}
\]
Here, $E$ is the physical trial energy and $E-\Delta H_n$ is the
internal self-energy argument.
Intersections with the black line
$y=E$ are candidate solutions of the real-part QP equation.
Filled circles identify the final energies reported by the original
FHI-aims iterations, where available; open circles indicate other
intersections.

\begin{figure}[htbp]
\centering
\includegraphics[width=0.99\linewidth,height=0.62\textheight,keepaspectratio]{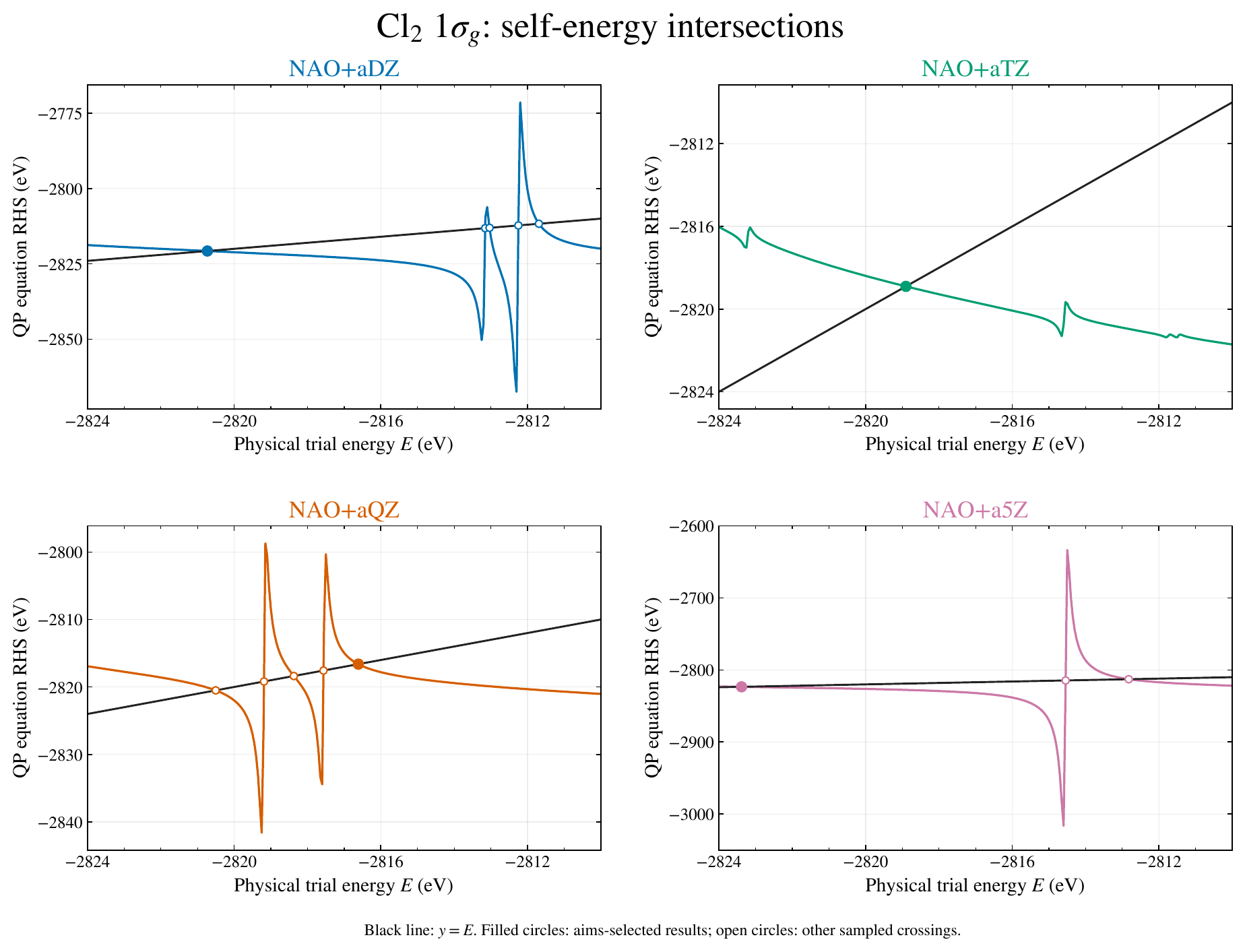}
\caption{Self-energy intersections for Cl$_2$ $1\sigma_g$ with the
NAO+a$X$Z basis sets. 
}
\label{fig:si-cl2-1sigmag-intersections}
\end{figure}

Figure~\ref{fig:si-cl2-1sigmag-intersections} illustrates the strong
basis dependence of the $1\sigma_g$ self-energy. The DZ, QZ, and 5Z
curves contain pronounced pole-like structures within the displayed
window and produce multiple intersections. Their positions and
amplitudes change substantially with the basis. The final energies
reported by FHI-aims are $-2820.73$, $-2818.90$, $-2816.61$, and
$-2823.38~\mathrm{eV}$ for DZ, TZ, QZ, and 5Z, respectively.
This nonmonotonic sequence spans $6.77~\mathrm{eV}$.

\begin{figure}[htbp]
\centering
\includegraphics[width=0.99\linewidth,height=0.62\textheight,keepaspectratio]{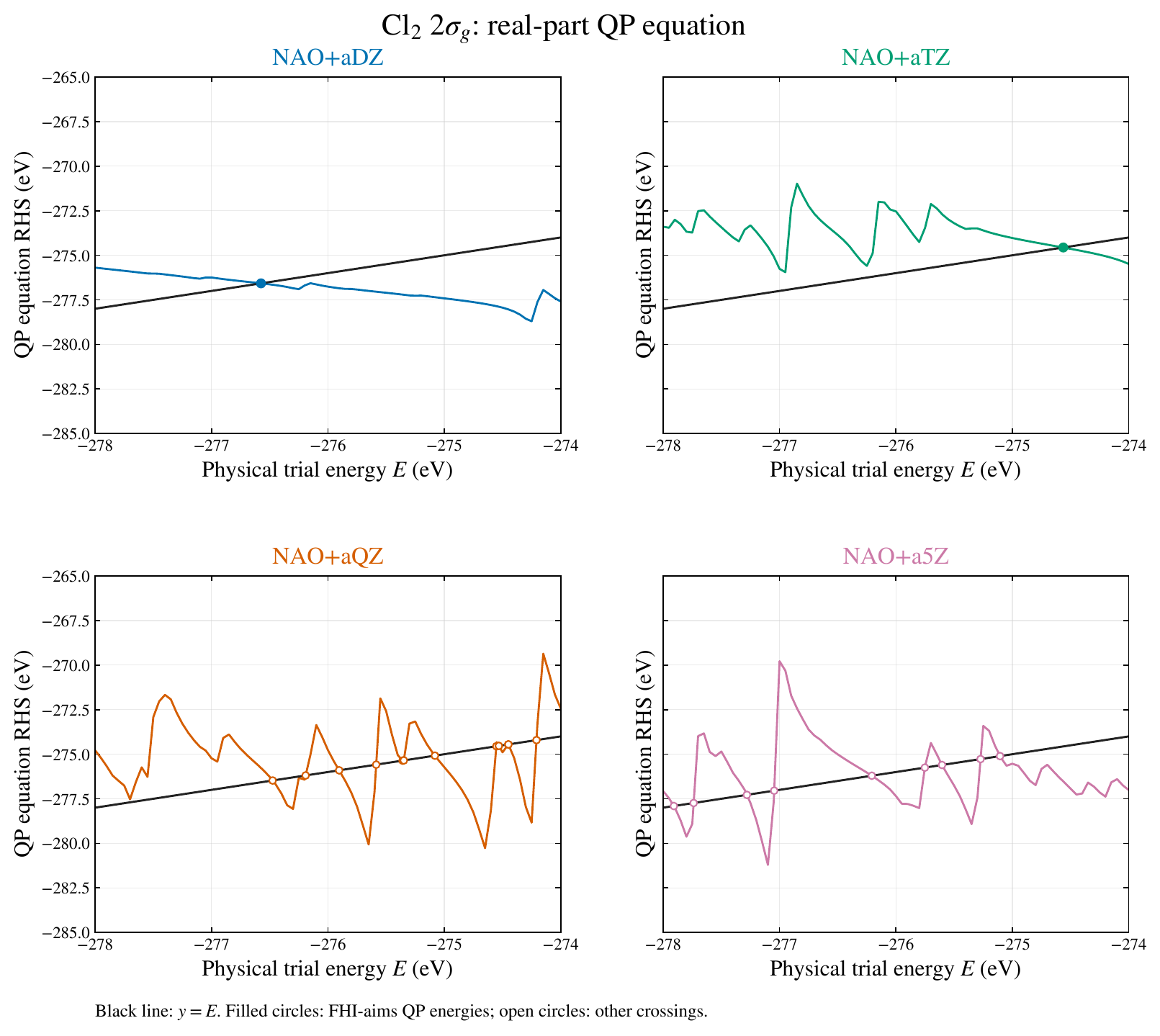}
\caption{Self-energy intersections for Cl$_2$ $2\sigma_g$ with the
NAO+a$X$Z basis sets over
$-278$ to $-274~\mathrm{eV}$. 
}
\label{fig:si-cl2-2sigmag-intersections}
\end{figure}

The $2\sigma_g$ results in
Fig.~\ref{fig:si-cl2-2sigmag-intersections} show a different form of
instability. DZ and TZ each yield one sampled intersection in the
displayed interval, but their reported QP energies differ by about
$2.01~\mathrm{eV}$. With QZ and 5Z, several pole-like features
cross the QP line, producing multiple candidate solutions within
the same $4~\mathrm{eV}$ window. The FHI-aims iterations
do not converge for these two basis sets, consistent with the NC
entries in Table~\ref{tab:nine-molecule-ao-gdhw0-eta1em3}.
Thus, even a single intersection for a smaller basis does not
establish convergence with respect to the AO representation.

\begin{figure}[htbp]
\centering
\includegraphics[width=0.99\linewidth,height=0.58\textheight,keepaspectratio]{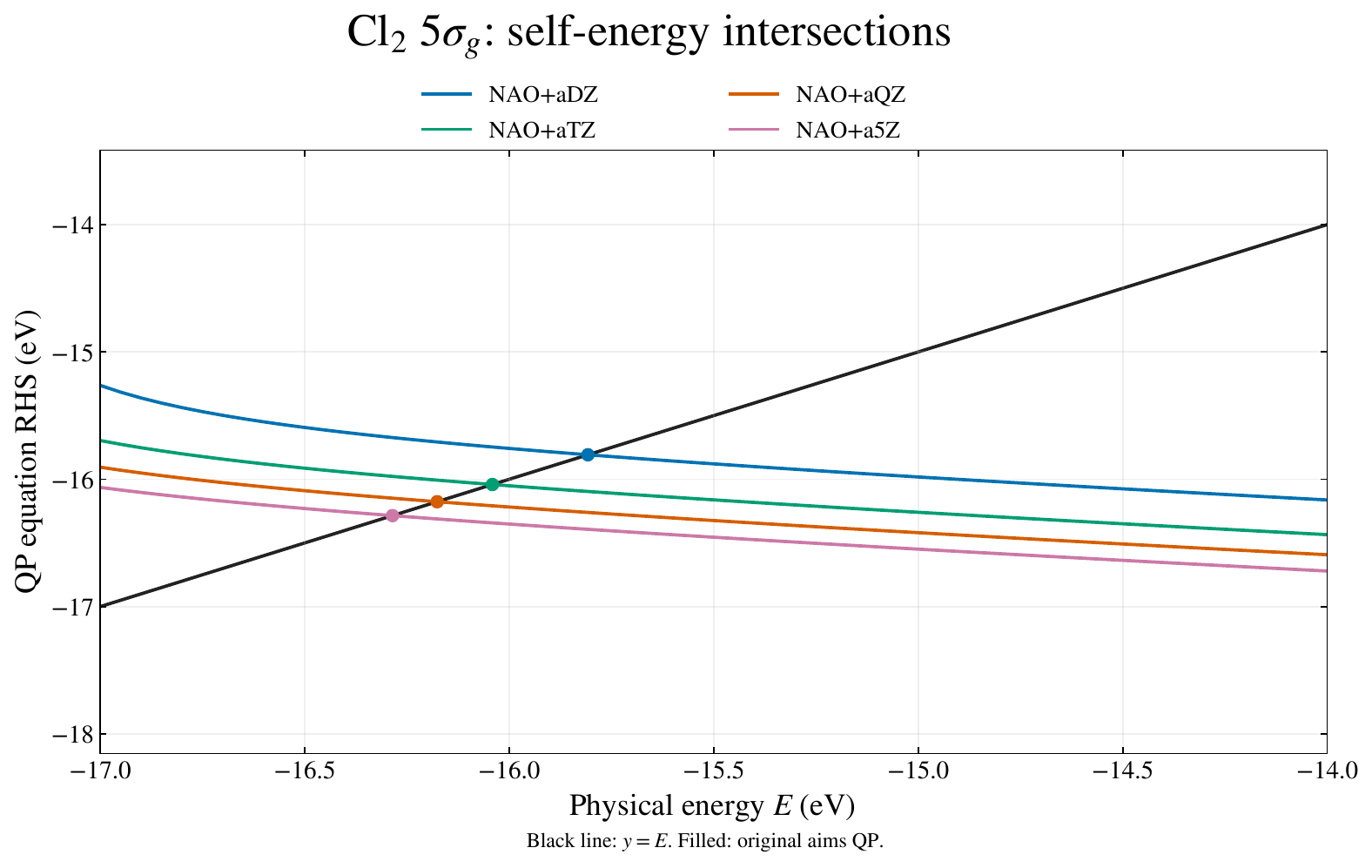}
\caption{Self-energy intersections for Cl$_2$ $5\sigma_g$ with
the four NAO+a$X$Z basis sets. All curves are shown on
the same axes over $-17$ to $-14~\mathrm{eV}$. 
}
\label{fig:si-cl2-5sigmag-intersections}
\end{figure}

In contrast, the $5\sigma_g$ curves in
Fig.~\ref{fig:si-cl2-5sigmag-intersections} are smooth around their
QP solutions. Each basis gives one intersection in the displayed
$-17$ to $-14~\mathrm{eV}$ interval, and the reported energies
change monotonically from $-15.81$ to $-16.04$, $-16.18$,
and $-16.29~\mathrm{eV}$ as the basis is enlarged from DZ to 5Z.
The progressively smaller changes contrast with the irregular
behavior of $1\sigma_g$ and $2\sigma_g$.

\begin{figure}[htbp]
\centering
\includegraphics[width=0.99\linewidth,height=0.62\textheight,keepaspectratio]{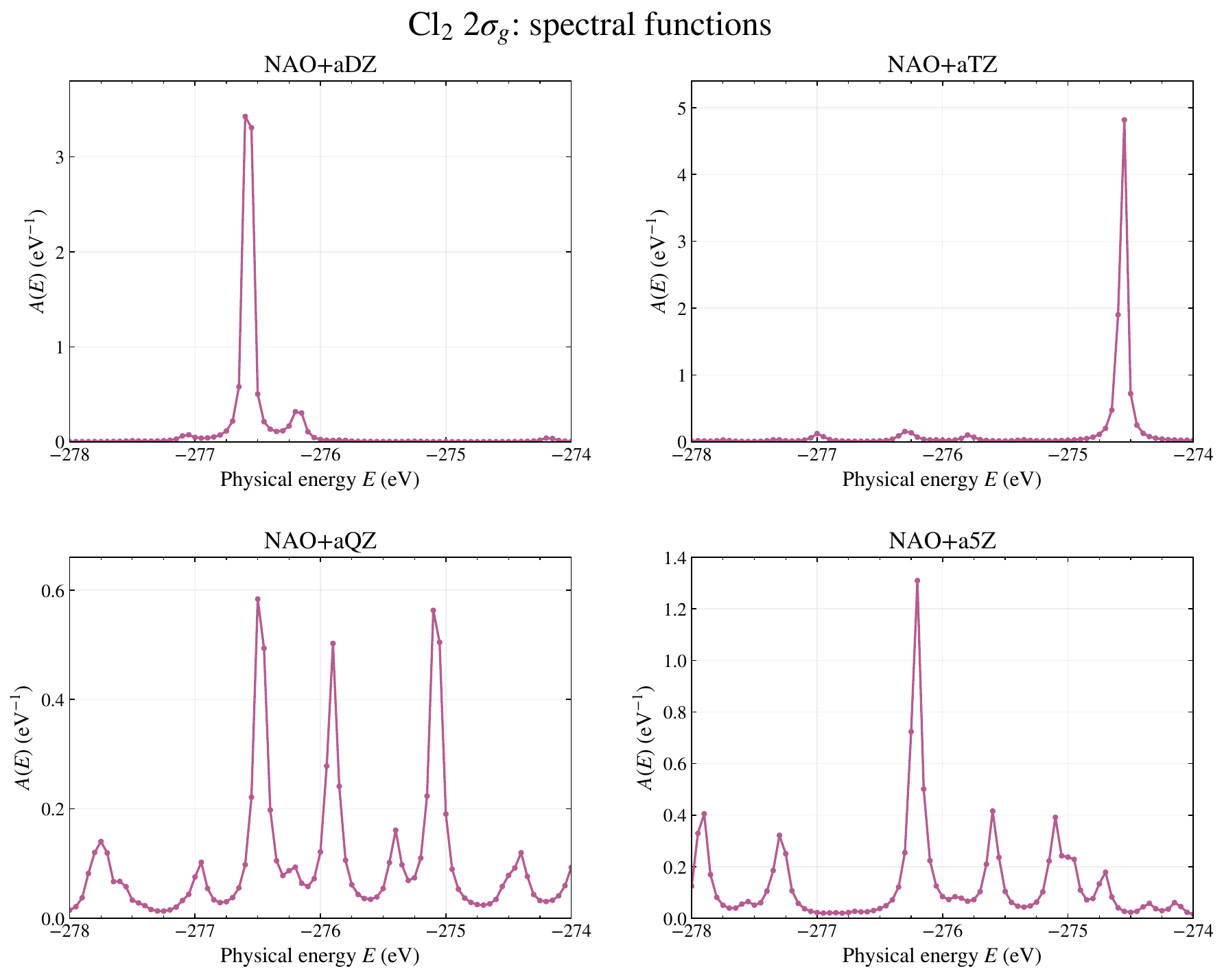}
\caption{AO spectral functions of Cl$_2$ $2\sigma_g$ obtained from
Eq.~\eqref{eq:si-cl2-spectral-function} for the four
NAO+a$X$Z basis sets. 
}
\label{fig:si-cl2-2sigmag-spectra}
\end{figure}

To examine the spectral weight associated with the $2\sigma_g$
intersections, we also evaluate the diagonal spectral function
from the complex self-energy,
\begin{equation}
A_n(E)=\frac{1}{\pi}
\frac{\Gamma_n(E)}{[E-\mathcal F_n(E)]^2+\Gamma_n(E)^2},
\qquad
\Gamma_n(E)=-\operatorname{Im}\Sigma_n^{c}(E-\Delta H_n).
\label{eq:si-cl2-spectral-function}
\end{equation}
Figure~\ref{fig:si-cl2-2sigmag-spectra} shows a dominant narrow
feature for DZ and TZ, but at substantially different energies.
For QZ and 5Z, the spectral weight is distributed among several
peaks whose positions and relative heights also change with the
basis. These spectra reinforce the conclusion from the intersection
plots: the AO sequence does not yield a stable spectral structure
for this state.

\clearpage

\section{Prolate Spheroidal Coordinates, Differential Operators, and Integration}
\label{sec:si-prolate}

We use the coordinate and orbital conventions of
Section~2.5 of the main text. The two
nuclei are located at $\mathbf R_A=(0,0,-R/2)$ and
$\mathbf R_B=(0,0,R/2)$, where $R$ is the internuclear separation.
For distances $r_A$ and $r_B$ from the two nuclei, the prolate
spheroidal coordinates $(\mu,\nu,\theta)$ are defined by
\begin{equation}
\cosh\mu=\frac{r_A+r_B}{R},
\qquad
\cos\nu=\frac{r_A-r_B}{R}.
\label{eq:prolate-coordinates}
\end{equation}
Their ranges are $0\leq\mu<\infty$, $0\leq\nu\leq\pi$, and
$0\leq\theta<2\pi$. With $q=(\mu,\nu)$, the Cartesian coordinates are
\begin{equation}
\begin{aligned}
x&=\frac{R}{2}\sinh\mu\sin\nu\cos\theta,\\
y&=\frac{R}{2}\sinh\mu\sin\nu\sin\theta,\\
z&=\frac{R}{2}\cosh\mu\cos\nu.
\end{aligned}
\end{equation}

The volume element and its Jacobian are
\begin{equation}
\begin{aligned}
d^3r&=J(q)\,d\mu\,d\nu\,d\theta,\\
J(q)&=\left(\frac{R}{2}\right)^3
(\cosh^2\mu-\cos^2\nu)\sinh\mu\sin\nu.
\end{aligned}
\label{eq:prolate-jacobian}
\end{equation}
We retain the main-text convention in which a function in azimuthal
channel $m$ is written as $\Phi_m(\mathbf r)=F_m(q)e^{im\theta}$.
After integrating over $\theta$, the corresponding two-dimensional
measure is
\begin{equation}
d\Gamma(q)=2\pi J(q)\,d\mu\,d\nu.
\label{eq:si-prolate-measure}
\end{equation}
For $\Psi_{m'}(\mathbf r)=G_{m'}(q)e^{im'\theta}$, angular
orthogonality gives
\begin{equation}
\begin{split}
\langle\Phi_m|\Psi_{m'}\rangle
&=\delta_{mm'}\int d\Gamma(q)\,F_m^*(q)G_{m'}(q),\\
\langle F|G\rangle_m
&\equiv\int d\Gamma(q)\,F^*(q)G(q).
\end{split}
\label{eq:si-prolate-inner-product}
\end{equation}
In particular, a normalized orbital
$\psi_p(\mathbf r)=f_p(q)e^{im_p\theta}$ satisfies
$\int d\Gamma(q)\,|f_p(q)|^2=1$.

The Laplacian acts independently in each azimuthal channel,
$\nabla^2[F(q)e^{im\theta}]=e^{im\theta}\nabla_m^2F(q)$, with
\begin{equation}
\begin{split}
\nabla_m^2
={}&\frac{4}{R^2(\cosh^2\mu-\cos^2\nu)}
\bigg[
\frac{\partial^2}{\partial\mu^2}
+\coth\mu\frac{\partial}{\partial\mu}\\
&+\frac{\partial^2}{\partial\nu^2}
+\cot\nu\frac{\partial}{\partial\nu}
-m^2\left(\frac{1}{\sinh^2\mu}
+\frac{1}{\sin^2\nu}\right)
\bigg].
\end{split}
\label{eq:prolate-laplacian}
\end{equation}
Thus the kinetic-energy operator is $-\nabla_m^2/2$, and the KS
Hamiltonian restricted to channel $m$ is
\begin{equation}
H_m=-\frac{1}{2}\nabla_m^2+V_{\mathrm{eff}}(q).
\label{eq:si-prolate-hamiltonian}
\end{equation}
The same differential expression with $m$ replaced by $M$ applies
to a density or potential proportional to $e^{iM\theta}$.

For numerical integration, the quadrature weights $w_g$ at grid
points $q_g$ include both $2\pi J(q_g)$ and the coordinate
quadrature weights. The channel inner product is then approximated by
\begin{equation}
\langle F|G\rangle_{m}
=\sum_g w_gF^*(q_g)G(q_g).
\label{eq:si-prolate-grid-inner-product}
\end{equation}
All orbital normalization, orthogonalization, and channel
contractions use this same weighted inner product.

\section{Convergence of the Imaginary-Frequency Quadrature}
\label{sec:state-selective-frequency-refinement}

The state-selective quadrature introduced in
Section~2.2 of the main text resolves narrow low-frequency
contributions to $I_n^c$. 
For a particular KS state $s$, Eq.~(11) of the main text gives
\begin{equation}
\begin{split}
I_{n,s}^c(\Omega)
={}&\frac{1}{2\pi}
\int_{-\infty}^{\infty}d\omega'\,
W_{ns}^c(i\omega')\\
&\times\left[
\Omega-\epsilon_s^0+i\omega'
-i\eta\,\operatorname{sgn}
(\epsilon_F-\epsilon_s^0)
\right]^{-1}.
\end{split}
\label{eq:in-refined-state}
\end{equation}
Away from exact equality and in the limit $\eta\to0^+$, the
real part of the Green-function factor is
\[
\operatorname{Re}\frac{1}{\Omega-\epsilon_s^0+i\omega'}
=\frac{\Omega-\epsilon_s^0}
{(\Omega-\epsilon_s^0)^2+\omega'^2}.
\]
Its frequency width is set by $|\Omega-\epsilon_s^0|$.
States close to the internal evaluation energy therefore
require finer resolution near $\omega'=0$, even when
$\Omega$ does not coincide exactly with a KS pole.

Let $\mathcal S_n$ contain the few KS states whose denominators
require the refined grid, including nearby partner states when
necessary. We separate their contribution as
\begin{equation}
\begin{split}
I_n^c(\Omega)
={}&I_{n,\mathcal S_n}^c
(\Omega)\\
&+I_{n,\overline{\mathcal S}_n}^c
(\Omega).
\end{split}
\label{eq:in-refined-split}
\end{equation}
The contribution $I_{n,\mathcal S_n}^c(\Omega)$ requires
a denser imaginary-frequency grid near $\omega'=0$.

In this work, we use 500 Gauss--Legendre points to evaluate
$I_{n,\mathcal S_n}^c(\Omega)$, while the remaining
contribution $I_{n,\overline{\mathcal S}_n}^c(\Omega)$
is evaluated using 48-point segmented Gauss--Legendre
quadrature, denoted SG48.
The positive frequency axis is divided into
$[0,1]$, $[1,100]$, and $[100,\infty)$~Ha, with 8, 16, and
24 points, respectively. On each segment, the Gauss--Legendre
nodes $x_i$ and weights $w_i$ on $[-1,1]$ are transformed as
$\omega'_i=f_j(x_i)$ and $W_i=w_i f_j'(x_i)$.
With frequencies expressed in Hartree, the mappings are
\begin{equation}
f_1(x)=\frac{1+x}{2(2-x)},\qquad
f_2(x)=100^{(1+x)/2},\qquad
f_3(x)=\frac{200}{1-x}.
\end{equation}
The final segment covers the infinite-frequency tail without
introducing a finite cutoff.

We next examine the convergence of the two quadrature
schemes separately: SG48 for
$I_{n,\overline{\mathcal S}_n}^c$ and 500-point modified
Gauss--Legendre quadrature for $I_{n,\mathcal S_n}^c$.
We consider three representative states of Cl$_2$:
$1\sigma_g$, $2\sigma_g$, and $5\sigma_g$.

The calculations use the $192\times100$ imaginary-axis grid,
$R_{\max}=30$ bohr, $m_{\max}=9$, and the state-dependent
sample counts specified in
Section~4.4 of the main text.

For $I_{n,\overline{\mathcal S}_n}^c$, SG24, SG48, and SG72 distribute
$(4,8,12)$, $(8,16,24)$, and $(12,24,36)$ points, respectively,
over $[0,1]$, $[1,100]$, and $[100,\infty)$ Ha.
All integrals are evaluated at
$\Omega=\epsilon_n^0+50~\mathrm{meV}$.
The results are presented in Table~\ref{tab:si-cl2-In-frequency}.
SG24 already achieves an integration accuracy within
$1~\mathrm{meV}$, while SG48 further reduces the error
to below $0.1~\mathrm{meV}$.

\begin{table}[htbp]
\caption{Convergence of
$I_{n,\overline{\mathcal S}_n}^c$ with respect to the number of frequency integration points for Cl$_2$ at
$\Omega=\epsilon_n^0+50~\mathrm{meV}$.
The differences $\Delta$ are relative to SG72.
}
\label{tab:si-cl2-In-frequency}
\centering
\setlength{\tabcolsep}{4pt}
\renewcommand{\arraystretch}{1.1}
\begin{tabular}{@{}l*{3}{rr}@{}}
\toprule
& \multicolumn{2}{c}{$1\sigma_g$}
& \multicolumn{2}{c}{$2\sigma_g$}
& \multicolumn{2}{c}{$5\sigma_g$}\\
\cmidrule(lr){2-3}
\cmidrule(lr){4-5}
\cmidrule(l){6-7}
Frequency points
& $I_{n,\overline{\mathcal S}_n}^c$ (eV) & $\Delta$ (meV)
& $I_{n,\overline{\mathcal S}_n}^c$ (eV) & $\Delta$ (meV)
& $I_{n,\overline{\mathcal S}_n}^c$ (eV) & $\Delta$ (meV)\\
\midrule
SG24 & 3.1677 & $+0.9$ & 5.7458 & $+0.1$ & 2.4524 & 0.0\\
SG48 & 3.1668 & 0.0    & 5.7458 & 0.0    & 2.4524 & 0.0\\
SG72 & 3.1668 & 0.0    & 5.7457 & 0.0    & 2.4524 & 0.0\\
\bottomrule
\end{tabular}%
\end{table}

\begin{table}[htbp]
\caption{Convergence of the state-selective contribution
$I_{n,\mathcal S_n}^c$ for Cl$_2$ with
different numbers of Gauss--Legendre points.
The differences $\Delta$ are relative to 500 points
at the same evaluation energy.}
\label{tab:si-cl2-special-frequency}
\centering
\setlength{\tabcolsep}{4pt}
\renewcommand{\arraystretch}{1.1}
\begin{tabular}{@{}l*{3}{rr}@{}}
\toprule
& \multicolumn{2}{c}{$1\sigma_g$}
& \multicolumn{2}{c}{$2\sigma_g$}
& \multicolumn{2}{c}{$5\sigma_g$}\\
\cmidrule(lr){2-3}
\cmidrule(lr){4-5}
\cmidrule(l){6-7}
Frequency points 
& $I_{n,\mathcal S_n}^c$ (eV) & $\Delta$ (meV)
& $I_{n,\mathcal S_n}^c$ (eV) & $\Delta$ (meV)
& $I_{n,\mathcal S_n}^c$ (eV) & $\Delta$ (meV)\\
\midrule
\multicolumn{7}{c}{$\Omega=\epsilon_n^0+50~\mathrm{meV}$}\\
100 & $-35.3097$ & 0.0 & $-10.8798$ & 0.0 & $-0.9547$ & 0.0\\
300 & $-35.3097$ & 0.0 & $-10.8798$ & 0.0 & $-0.9547$ & 0.0\\
500 & $-35.3097$ & 0.0 & $-10.8798$ & 0.0 & $-0.9547$ & 0.0\\
\midrule
\multicolumn{7}{c}{$\Omega=\epsilon_n^0+10~\mathrm{meV}$}\\
100 & $-35.2660$ & $+60.7$
    & $-10.8715$ & $+20.6$
    & $-0.9551$  & $+2.0$\\
300 & $-35.3267$ & 0.0 & $-10.8920$ & 0.0 & $-0.9571$ & 0.0\\
500 & $-35.3267$ & 0.0 & $-10.8920$ & 0.0 & $-0.9571$ & 0.0\\
\bottomrule
\end{tabular}%
\end{table}

For the state-selective contribution $I_{n,\mathcal S_n}^c$, we compare 100, 300, and 500 Gauss--Legendre points.
Table~\ref{tab:si-cl2-special-frequency}
reports the summed contributions at
$\Omega=\epsilon_n^0+50~\mathrm{meV}$ and, as a more
demanding low-frequency test, at
$\Omega=\epsilon_n^0+10~\mathrm{meV}$.

At the $50~\mathrm{meV}$ offset, the differences between
100 and 500 points are below $0.1~\mathrm{meV}$ for
all three targets. At the smaller $10~\mathrm{meV}$ offset,
the corresponding differences increase to $60.7$,
$20.6$, and $2.0~\mathrm{meV}$ in magnitude.
The 300- and 500-point results agree within
$0.001~\mathrm{meV}$ at both offsets.
This comparison illustrates the increasing frequency
resolution required as the evaluation energy approaches
a KS pole and supports the use of 500 points for the
selected near-pole contributions.

\FloatBarrier
\section{Convergence  of KS Eigenvalues and Static Matrix Elements With Respect to The NAO+a$X$Z Basis Set }
\label{sec:si-ks-converge}
For Cl$_2$, the largest molecule studied in this work, we examine
how the KS eigenvalues and the static matrix elements
$\langle\psi_n|v_{\mathrm{xc}}|\psi_n\rangle$ and
$\langle\psi_n|\Sigma_x|\psi_n\rangle$ converge along the
NAO+a$X$Z basis-set sequence. Table~\ref{tab:si-cl2-static-basis}
reports the results for selected occupied states and the LUMO.

\begin{table}[htbp]
\centering
\small
\setlength{\tabcolsep}{4pt}
\caption{Basis-set dependence of PBE KS eigenvalues and diagonal matrix
elements of the exchange--correlation potential and exchange self-energy
for four occupied orbitals and the bound $5\sigma_u$ LUMO of Cl$_2$.
All values are in eV and were obtained with the NAO+a$X$Z
series. For Cl$_2$, the DZ, TZ, QZ, and 5Z basis sets contain
220, 284, 406, and 552 orbital basis functions, respectively.
One component of the $1\pi_g$ pair is shown.}
\label{tab:si-cl2-static-basis}
\begin{tabular}{@{}*{6}{c}@{}}
\toprule
Orbital & Quantity & DZ & TZ & QZ & 5Z \\
\midrule
 & $\varepsilon_n^{\mathrm{KS}}$ & $-2740.5923$ & $-2740.5942$ & $-2740.5944$ & $-2740.5936$ \\
$1\sigma_g$ & $\langle v_{\mathrm{xc}}\rangle_n$ & $-187.1081$ & $-187.1078$ & $-187.1079$ & $-187.1079$ \\
 & $\langle\Sigma_x\rangle_n$ & $-300.4774$ & $-300.4770$ & $-300.4772$ & $-300.4772$ \\
\midrule[0.3pt]
 & $\varepsilon_n^{\mathrm{KS}}$ & $-251.0937$ & $-251.0948$ & $-251.0951$ & $-251.0944$ \\
$2\sigma_g$ & $\langle v_{\mathrm{xc}}\rangle_n$ & $-60.4526$ & $-60.4526$ & $-60.4527$ & $-60.4526$ \\
 & $\langle\Sigma_x\rangle_n$ & $-97.7508$ & $-97.7507$ & $-97.7507$ & $-97.7507$ \\
\midrule[0.3pt]
 & $\varepsilon_n^{\mathrm{KS}}$ & $-191.5356$ & $-191.5382$ & $-191.5399$ & $-191.5393$ \\
$1\pi_g$ & $\langle v_{\mathrm{xc}}\rangle_n$ & $-62.1256$ & $-62.1245$ & $-62.1236$ & $-62.1235$ \\
 & $\langle\Sigma_x\rangle_n$ & $-90.1746$ & $-90.1731$ & $-90.1721$ & $-90.1719$ \\
\midrule[0.3pt]
 & $\varepsilon_n^{\mathrm{KS}}$ & $-12.0030$ & $-12.0014$ & $-12.0013$ & $-12.0008$ \\
$5\sigma_g$ & $\langle v_{\mathrm{xc}}\rangle_n$ & $-16.9372$ & $-16.9378$ & $-16.9379$ & $-16.9381$ \\
 & $\langle\Sigma_x\rangle_n$ & $-20.8854$ & $-20.8859$ & $-20.8861$ & $-20.8862$ \\
\midrule[0.3pt]
 & $\varepsilon_n^{\mathrm{KS}}$ & $-4.2342$ & $-4.2328$ & $-4.2317$ & $-4.2319$ \\
$5\sigma_u$ (LUMO) & $\langle v_{\mathrm{xc}}\rangle_n$ & $-16.3014$ & $-16.2999$ & $-16.2996$ & $-16.2970$ \\
 & $\langle\Sigma_x\rangle_n$ & $-10.7752$ & $-10.7742$ & $-10.7734$ & $-10.7717$ \\
\bottomrule
\end{tabular}
\end{table}

\section{Supplementary Tests of CAP Parameters}
\label{sec:si-n2-state1-cap-numerics}

The tables below follow the order of the response tests in
Section~4.1 of the main text. 
Table~\ref{tab:si-n2-state1-cap-eta} tests removal of the uniform
broadening. Tables~\ref{tab:si-n2-state1-cap-grid}--\ref{tab:si-n2-state1-cap-rcut}
then examine the grid density, box radius, and CAP onset.
Table~\ref{tab:si-n2-state1-cap-energy} examines the
effect of the scattering energy on the CAP stability
plateau. Table~\ref{tab:si-n2-state1-plus-cap} reports the closed-channel
plus-branch response as a control at the same perturbation frequency. 
\begin{table}[htbp]
\centering
\setlength{\tabcolsep}{4.0pt}
\caption{Removal of the uniform broadening at three CAP strengths
in the CAP plateau. All calculations use the $384\times150$ grid,
$R_{\max}=50~\mathrm{bohr}$, and
$R_{\mathrm{cut}}=10~\mathrm{bohr}$.}
\label{tab:si-n2-state1-cap-eta}
\begin{tabular}{rrrr}
\toprule
$\eta_{\mathrm{CAP}}$ (Ha) & $\eta$ (Ha)
& $\operatorname{Re}\mathcal P_1^-$ (eV)
& $\operatorname{Im}\mathcal P_1^-$ (eV)\\
\midrule
$1$ & $10^{-3}$ & $-1.3390$ & $-2.3091$\\
$1$ & $10^{-5}$ & $-1.3387$ & $-2.3098$\\
$1$ & $10^{-7}$ & $-1.3387$ & $-2.3098$\\
$1$ & $0$        & $-1.3387$ & $-2.3098$\\
\midrule
$30$ & $10^{-3}$ & $-1.3391$ & $-2.3090$\\
$30$ & $10^{-5}$ & $-1.3388$ & $-2.3098$\\
$30$ & $10^{-7}$ & $-1.3388$ & $-2.3098$\\
$30$ & $0$        & $-1.3388$ & $-2.3098$\\
\midrule
$1000$ & $10^{-3}$ & $-1.3395$ & $-2.3096$\\
$1000$ & $10^{-5}$ & $-1.3391$ & $-2.3104$\\
$1000$ & $10^{-7}$ & $-1.3391$ & $-2.3104$\\
$1000$ & $0$        & $-1.3391$ & $-2.3104$\\
\bottomrule
\end{tabular}%
\end{table}

\begin{table}[htbp]
\centering
\setlength{\tabcolsep}{3.2pt}
\caption{CAP scans for different real-space grid densities at fixed $R_{\max}=50~\mathrm{bohr}$ and $R_{\mathrm{cut}}=10~\mathrm{bohr}$.  The entries are the real and imaginary parts of $\mathcal P_1^-$ in eV.  
}
\label{tab:si-n2-state1-cap-grid}
\begin{tabular}{r rr rr rr}
\toprule
& \multicolumn{2}{c}{$384\times150$}
& \multicolumn{2}{c}{$512\times150$}
& \multicolumn{2}{c}{$384\times200$}\\
\cmidrule(lr){2-3}\cmidrule(lr){4-5}\cmidrule(lr){6-7}
$\eta_{\mathrm{CAP}}$ (Ha)
& Re & Im & Re & Im & Re & Im\\
\midrule
$0$ & $-91.0922$ & $-0.3036$ & $7.4677$ & $-0.0004$ & $-91.0932$ & $-0.3036$\\
$0.1$ & $-0.1113$ & $-3.3464$ & $-0.4770$ & $-3.8176$ & $-0.1113$ & $-3.3464$\\
$0.5$ & $-1.3274$ & $-2.3201$ & $-1.3299$ & $-2.3231$ & $-1.3274$ & $-2.3201$\\
$1$ & $-1.3387$ & $-2.3098$ & $-1.3387$ & $-2.3099$ & $-1.3387$ & $-2.3098$\\
$10$ & $-1.3388$ & $-2.3098$ & $-1.3388$ & $-2.3098$ & $-1.3388$ & $-2.3098$\\
$100$ & $-1.3388$ & $-2.3098$ & $-1.3388$ & $-2.3098$ & $-1.3388$ & $-2.3098$\\
$10^{3}$ & $-1.3391$ & $-2.3104$ & $-1.3391$ & $-2.3104$ & $-1.3391$ & $-2.3104$\\
$10^{4}$ & $-1.4100$ & $-2.3399$ & $-1.4100$ & $-2.3399$ & $-1.4100$ & $-2.3399$\\
$10^{6}$ & $-1.2063$ & $-4.2717$ & $-1.2063$ & $-4.2717$ & $-1.2063$ & $-4.2717$\\
\bottomrule
\end{tabular}%
\end{table}

\begin{table}[htbp]
\centering
\setlength{\tabcolsep}{3.2pt}
\caption{CAP scans for different outer-boundary radii at fixed $R_{\mathrm{cut}}=10~\mathrm{bohr}$ and grid $384\times150$.  The entries are the real and imaginary parts of $\mathcal P_1^-$ in eV.
}
\label{tab:si-n2-state1-cap-rmax}
\begin{tabular}{r rr rr rr}
\toprule
& \multicolumn{2}{c}{$R_{\max}=30~\mathrm{bohr}$}
& \multicolumn{2}{c}{$R_{\max}=50~\mathrm{bohr}$}
& \multicolumn{2}{c}{$R_{\max}=70~\mathrm{bohr}$}\\
\cmidrule(lr){2-3}\cmidrule(lr){4-5}\cmidrule(lr){6-7}
$\eta_{\mathrm{CAP}}$ (Ha)
& Re & Im & Re & Im & Re & Im\\
\midrule
$0$ & $-3.9461$ & $0.0000$ & $-91.0922$ & $-0.3036$ & $-1.4892$ & $0.0000$\\
$0.1$ & $-3.3958$ & $-1.6561$ & $-0.1113$ & $-3.3464$ & $-1.1814$ & $-1.8169$\\
$0.5$ & $-1.5336$ & $-2.4167$ & $-1.3274$ & $-2.3201$ & $-1.3385$ & $-2.3090$\\
$1$ & $-1.3489$ & $-2.3221$ & $-1.3387$ & $-2.3098$ & $-1.3388$ & $-2.3098$\\
$10$ & $-1.3388$ & $-2.3098$ & $-1.3388$ & $-2.3098$ & $-1.3388$ & $-2.3098$\\
$100$ & $-1.3385$ & $-2.3097$ & $-1.3388$ & $-2.3098$ & $-1.3388$ & $-2.3098$\\
$10^{3}$ & $-1.3740$ & $-2.3544$ & $-1.3391$ & $-2.3104$ & $-1.3388$ & $-2.3097$\\
$10^{4}$ & $-1.0091$ & $-1.9906$ & $-1.4100$ & $-2.3399$ & $-1.3290$ & $-2.3018$\\
$10^{6}$ & $-3.4733$ & $-2.2531$ & $-1.2063$ & $-4.2717$ & $-0.3440$ & $-2.7140$\\
\bottomrule
\end{tabular}%
\end{table}

\begin{table}[htbp]
\centering
\setlength{\tabcolsep}{3.2pt}
\caption{CAP scans for different CAP onsets at fixed $R_{\max}=50~\mathrm{bohr}$ and grid $384\times150$.  The entries are the real and imaginary parts of $\mathcal P_1^-$ in eV. 
}
\label{tab:si-n2-state1-cap-rcut}
\begin{tabular}{r rr rr rr}
\toprule
& \multicolumn{2}{c}{$R_{\mathrm{cut}}=8~\mathrm{bohr}$}
& \multicolumn{2}{c}{$R_{\mathrm{cut}}=10~\mathrm{bohr}$}
& \multicolumn{2}{c}{$R_{\mathrm{cut}}=20~\mathrm{bohr}$}\\
\cmidrule(lr){2-3}\cmidrule(lr){4-5}\cmidrule(lr){6-7}
$\eta_{\mathrm{CAP}}$ (Ha)
& Re & Im & Re & Im & Re & Im\\
\midrule
$0$ & $-91.0922$ & $-0.3036$ & $-91.0922$ & $-0.3036$ & $-91.0922$ & $-0.3036$\\
$0.1$ & $-0.2097$ & $-3.2922$ & $-0.1113$ & $-3.3464$ & $0.5648$ & $-3.6279$\\
$0.5$ & $-1.3300$ & $-2.3176$ & $-1.3274$ & $-2.3201$ & $-1.2982$ & $-2.3497$\\
$1$ & $-1.3387$ & $-2.3098$ & $-1.3387$ & $-2.3098$ & $-1.3377$ & $-2.3102$\\
$10$ & $-1.3388$ & $-2.3098$ & $-1.3388$ & $-2.3098$ & $-1.3388$ & $-2.3098$\\
$100$ & $-1.3387$ & $-2.3098$ & $-1.3388$ & $-2.3098$ & $-1.3389$ & $-2.3097$\\
$10^{3}$ & $-1.3389$ & $-2.3100$ & $-1.3391$ & $-2.3104$ & $-1.3421$ & $-2.3009$\\
$10^{4}$ & $-1.3891$ & $-2.2753$ & $-1.4100$ & $-2.3399$ & $-1.4994$ & $-2.1997$\\
$10^{6}$ & $-2.4174$ & $-2.1888$ & $-1.2063$ & $-4.2717$ & $-0.6882$ & $-4.9465$\\
\bottomrule
\end{tabular}%
\end{table}

\begin{table}[htbp]
\centering
\setlength{\tabcolsep}{3.2pt}
\caption{CAP scans at three scattering energies. All calculations use $\eta=10^{-3}~\Ha$, the $384\times150$ grid, $R_{\max}=50~\mathrm{bohr}$, and $R_{\mathrm{cut}}=10~\mathrm{bohr}$.  The entries are the real and imaginary parts of $\mathcal P_1^-$ in eV.
}
\label{tab:si-n2-state1-cap-energy}
\begin{tabular}{r rr rr rr}
\toprule
& \multicolumn{2}{c}{$E_{\mathrm{scatt}}=5~\eV$}
& \multicolumn{2}{c}{$E_{\mathrm{scatt}}=50~\eV$}
& \multicolumn{2}{c}{$E_{\mathrm{scatt}}=500~\eV$}\\
\cmidrule(lr){2-3}\cmidrule(lr){4-5}\cmidrule(lr){6-7}
$\eta_{\mathrm{CAP}}$ (Ha) & Re & Im & Re & Im & Re & Im\\
\midrule
$0$ & $-3.8410$ & $-0.6489$ & $4.1597$ & $-4.0622$ & $0.5116$ & $-0.0170$\\
$0.1$ & $-3.3363$ & $-2.5873$ & $-0.2975$ & $-3.2406$ & $0.5101$ & $-0.0810$\\
$0.3$ & $-3.2394$ & $-2.6804$ & $-1.2595$ & $-2.3988$ & $0.5019$ & $-0.2026$\\
$1$ & $-3.2393$ & $-2.6802$ & $-1.3390$ & $-2.3091$ & $0.4747$ & $-0.5301$\\
$3$ & $-3.2386$ & $-2.6803$ & $-1.3391$ & $-2.3091$ & $0.5161$ & $-0.8985$\\
$10$ & $-3.2491$ & $-2.6617$ & $-1.3391$ & $-2.3091$ & $0.5465$ & $-0.9552$\\
$10^{3}$ & $-2.7031$ & $-1.6671$ & $-1.3395$ & $-2.3096$ & $0.5466$ & $-0.9551$\\
$10^{4}$ & $-0.6769$ & $-2.4633$ & $-1.4087$ & $-2.3382$ & $0.5466$ & $-0.9551$\\
$10^{5}$ & $1.5803$ & $-7.0336$ & $-0.8945$ & $-2.0315$ & $0.5467$ & $-0.9552$\\
$10^{6}$ & $-8.5365$ & $-13.8567$ & $-1.2110$ & $-4.2049$ & $0.5450$ & $-0.9634$\\
\bottomrule
\end{tabular}%
\end{table}

\begin{table}[htbp]
\centering
\setlength{\tabcolsep}{4.5pt}
\caption{CAP scan for the plus Sternheimer branch of the N$_2$ $1\sigma_g$ response to $v\rho_{11}$.
All calculations use $\eta=10^{-3}~\Ha$, the $384\times150$ grid, $R_{\max}=50~\mathrm{bohr}$, and $R_{\mathrm{cut}}=10~\mathrm{bohr}$. The last column gives the absolute difference of the complex projection from the CAP-free value.}
\label{tab:si-n2-state1-plus-cap}
\begin{tabular}{r r r r}
\toprule
$\eta_{\mathrm{CAP}}$ (Ha)
& $\operatorname{Re}\mathcal P_1^+$ (eV)
& $\operatorname{Im}\mathcal P_1^+$ (eV)
& $|\mathcal P_1^+(\eta_{\mathrm{CAP}})-\mathcal P_1^+(0)|$ (meV)\\
\midrule
$0$ & $-0.4035$ & $0.0000$ & $0.0$\\
$0.1$ & $-0.4035$ & $0.0000$ & $0.0$\\
$1$ & $-0.4035$ & $0.0000$ & $0.0$\\
$10$ & $-0.4035$ & $0.0000$ & $0.0$\\
$10^{3}$ & $-0.4035$ & $0.0000$ & $0.0$\\
$10^{4}$ & $-0.4035$ & $0.0000$ & $0.0$\\
$10^{6}$ & $-0.4035$ & $0.0000$ & $0.0$\\
\bottomrule
\end{tabular}%
\end{table}

\FloatBarrier
\section{Sensitivity to the Hedin-Shift Calibration Offset}
\label{sec:si-hedin-offset}

We examine the dependence of the converged QP energies on the
calibration offset $\delta$ for Cl$_2$ $1\sigma_g$,
$2\sigma_g$, and $5\sigma_g$.

\begin{table}[htbp]
\caption{Dependence of the Cl$_2$ QP energies on the 
Hedin-shift calibration offset $\delta$.
The differences are defined as
$\Delta E_n^{\mathrm{QP}}(\delta)=E_n^{\mathrm{QP}}(\delta)
-E_n^{\mathrm{QP}}(50~\mathrm{meV})$.}
\label{tab:si-cl2-hedin-offset}
\centering
\setlength{\tabcolsep}{3.5pt}
\renewcommand{\arraystretch}{1.08}
\newsavebox{\HedinOffsetTableBox}
\sbox{\HedinOffsetTableBox}{%
\begin{tabular}{@{}r*{6}{r}@{}}
\toprule
& \multicolumn{2}{c}{$1\sigma_g$}
& \multicolumn{2}{c}{$2\sigma_g$}
& \multicolumn{2}{c}{$5\sigma_g$}\\
\cmidrule(lr){2-3}\cmidrule(lr){4-5}\cmidrule(l){6-7}
$\delta$ (meV)
& $E_n^{\mathrm{QP}}$ (eV) & $\Delta E_n^{\mathrm{QP}}$ (meV)
& $E_n^{\mathrm{QP}}$ (eV) & $\Delta E_n^{\mathrm{QP}}$ (meV)
& $E_n^{\mathrm{QP}}$ (eV) & $\Delta E_n^{\mathrm{QP}}$ (meV)\\
\midrule
$50$ & $-2820.7044$ & $0.0$ & $-276.3862$ & $0.0$ & $-16.4310$ & $0.0$\\
$40$ & $-2820.7030$ & $+1.4$ & $-276.3852$ & $+0.9$ & $-16.4303$ & $+0.6$\\
$30$ & $-2820.7016$ & $+2.8$ & $-276.3845$ & $+1.7$ & $-16.4299$ & $+1.1$\\
$20$ & $-2820.7004$ & $+4.0$ & $-276.3837$ & $+2.5$ & $-16.4294$ & $+1.6$\\
$10$ & $-2820.6992$ & $+5.2$ & $-276.3830$ & $+3.1$ & $-16.4290$ & $+1.9$ \\
\bottomrule
\end{tabular}%
}
\ifdim\wd\HedinOffsetTableBox>\linewidth
\resizebox{\linewidth}{!}{\usebox{\HedinOffsetTableBox}}
\else
\usebox{\HedinOffsetTableBox}
\fi
\end{table}

Over $\delta=10$--$50~\mathrm{meV}$, the largest QP changes
relative to the $50~\mathrm{meV}$ reference are
$5.2~\mathrm{meV}$ for $1\sigma_g$, $3.1~\mathrm{meV}$
for $2\sigma_g$, and $1.9~\mathrm{meV}$ for $5\sigma_g$. 
The observed dependence on the calibration offset
is therefore small compared with the target numerical
precision of $10~\mathrm{meV}$.

\FloatBarrier
\mciteErrorOnUnknownfalse
\bibliography{references}